\RequirePackage{amsmath}
\documentclass[paper]{JFM-FLM_Au}
\usepackage[T1]{fontenc}
\usepackage{bm}
\useAMSsubequations
\usepackage{jfm-manuscript-compat}
\hypersetup{colorlinks=true,linkcolor=blue,citecolor=black,urlcolor=blue,
 pdftitle={Rotational invariance in lattice Boltzmann models: From kinetic symmetry to directional errors},
 pdfauthor={Xuhui Li and Xiaowen Shan},
 pdfsubject={Kinetic symmetry, discrete velocity sets, and directional errors in lattice Boltzmann methods}}
\graphicspath{{review_figures/}}
\newcommand{\tr}{\operatorname{tr}}
\newcommand{\SO}{\mathrm{SO}(3)}
\newcommand{\dd}{\mathrm{d}}
\newcommand{\cs}{c_s}
\newcommand{\ii}{\mathrm{i}}
\newcolumntype{L}[1]{>{\raggedright\arraybackslash}p{#1}}
\lefttitle{X. Li and X. Shan}
\righttitle{Rotational invariance in lattice Boltzmann models}
\title{Rotational invariance in lattice Boltzmann models: From kinetic symmetry to directional errors}
\author{Xuhui Li\aff{1} \and Xiaowen Shan\aff{2}}
\affiliation{\aff{1}College of Shipbuilding Engineering, Harbin Engineering University,
Harbin, Heilongjiang~150001,~China
\aff{2}Institute for Advanced Study, Beijing Normal-Hong Kong Baptist University,
Zhuhai, Guangdong~519000,~China}
\corresau{Xuhui Li, \email{lixuhui@hrbeu.edu.cn}}

\makeatletter
\let\@j@urnal\@empty
\makeatother

\begin{document}
\maketitle

\begin{abstract}
A lattice Boltzmann model can recover isotropic long-wave shear viscosity
while assigning distinct decay rates to the two shear-wave polarizations.
Rotational symmetry in discrete-velocity kinetic theory is not a binary
property, but a hierarchy of constraints tightening with wavenumber, thermal
coupling, and rarefaction. We analyze how collision symmetry,
velocity-moment isotropy, and transport-equation covariance constrain
distinct observables. In linearized isothermal flow at unit relaxation, one
sixth-order angular moment governs two artefacts: its traceless spherical
Hessian sets the leading quartic shear splitting, while its angular gradient
sets the leading tangential error of a same-weight planar stencil. Periodic
shear-wave tests show that reflection symmetry can forbid polarization
mixing even when basis-independent decay rates differ. Across
39--343-velocity rules, matching coordinate-plane marginals does not ensure
three-dimensional equivalence: two 107-velocity rules share planar marginals
yet yield transverse shear contractions on opposite sides of the Gaussian
value. In thermal transport at unit relaxation, tenth-order defects enter
thermal decay at order $k^6$ in wavenumber $k$, versus $k^8$ for
out-of-plane shear. Beyond leading hydrodynamics, isotropy and accuracy
decouple. For the linearized Bhatnagar--Gross--Krook model at finite
rarefaction, angular sampling separates directional variance from mean bias
in the density response; one 107-velocity rule yields a smaller
root-mean-square error than the 103-velocity rule even with larger bias.
Wall rotation likewise exposes quadrature errors in incident half-space
momentum flux prior to any scattering law or spatial discretization. Thus,
isotropy is not a pass--fail benchmark; both angular spread and mean bias
should be reported against continuous references.
\end{abstract}
\section{Introduction}\label{sec:intro}

Consider two experiments on a monatomic gas at rest. In the first,
a transverse velocity perturbation decays by viscous diffusion; in
the second, an entropy perturbation at initially uniform pressure
decays by thermal diffusion. Rotate each wave vector through the
same angle at fixed wavelength, carrying the velocity polarization
with it. In an isotropic gas, neither decay rate changes. If a
lattice Boltzmann model passes the first test, how much can we infer
about the second? As the wavelength approaches the mean free path,
this question extends beyond hydrodynamics to the full kinetic
response of the gas. The central thesis of this work is that
rotational symmetry in discrete-velocity kinetic theory is not a
single binary property, but a hierarchy of constraints that tightens
with wavenumber, thermal coupling, and rarefaction.

The theoretical origin of this hierarchy lies in the kinetic theory
of sound. In studying a monatomic gas, \citet{HistWang1952} used
rotational symmetry to classify the eigenmodes of the linearized
collision operator: collisions act equivalently on all angular
components within a given multiplet, whereas streaming couples
distinct multiplets along the propagation direction. The Hermite
tensors of \citet{HistGrad1949Hermite,HistGrad1949Kinetic,HistGrad1958}
express this structure in terms of velocity moments, and modern
spectral collision models exploit the same separation to assign
distinct relaxation times to the deviatoric stress, the heat flux,
and higher-order moments~\citep{Li2021,Shan2021,ShiShan2021}.
Discretizing the velocity space, however, truncates these angular
multiplets, restricting which moments remain linearly independent
and allowing even a lattice-symmetric collision operator to leave
continuum rotational defects unconstrained.

Early lattice gases tied momentum transport to a minimal set of
discrete directions~\citep{HPP,VelFHP}. Replacing Boolean occupation
numbers with continuous populations and weighted equilibria broadened
the design space~\citep{Mcnamara,Qian}, while \citet{Cao} clarified
the distinction between the symmetry of the velocity set and the
geometry of the spatial grid. Subsequent quadrature-based derivations
made it possible to specify precisely which velocity integrals a
lattice evaluates exactly~\citep{HeLuo,VelShanHe,VelShanYuan,VelChenShan}.
Complementarily, wave analyses and equivalent-equation expansions
trace how those integrals propagate through a full discrete time
step~\citep{HydLuo2000,HydAugier2014}.

These distinctions matter even in isothermal flow, where
axis-aligned, planar, or single-polarization diagnostics can mask
directional defects. On D3Q19, modifying the equilibrium can
eliminate a spurious transverse duct current while leaving the
discrete velocities unchanged~\citep{HydSilva2014,HydBauer2020}. On
D3Q27, rotating the polarization about a fixed wave vector can alter
shear attenuation even when the leading viscosity is isotropic. In
interfacial flow, the discrete force and the associated pressure
tensor can satisfy different isotropy conditions~\citep{Lulli}.
Table~\ref{tab:objects} organizes this hierarchy by separating the
underlying symmetry objects from the tests used to probe their
consequences and the residual uncertainties left unconstrained.
Notably, a single directional polynomial can govern three distinct
observables: its value sets a longitudinal moment, its angular
gradient controls a transverse interfacial force, and its spherical
curvature distinguishes shear polarizations. Along a face diagonal,
for instance, D3Q15, D3Q19, and D3Q27 share the same longitudinal
sixth moment and zero angular gradient, yet at unit relaxation their
leading quartic shear splittings differ. This example bridges a
calculation on the unit sphere to two physical-space diagnostics:
the decay of a periodic shear wave and the discrete gradient of a
prescribed interface.

\begin{table}
	\centering
	\setlength{\tabcolsep}{4.8pt}
	\renewcommand{\arraystretch}{1.12}
	\begin{tabular}{@{}L{.185\textwidth}L{.25\textwidth}L{.245\textwidth}L{.235\textwidth}@{}}
		Object & Transformation & Test & Residual uncertainty\\ \midrule
		Continuous collision & Rotate velocities and local state & Commutator at rest or covariance between rotated states & Radial relaxation and interaction law\\[2.7pt]
		Discrete population map & Permute channels and rotate vector inputs under a lattice symmetry & Check whether collision commutes with permutation & Arbitrary angles between lattice axes\\[2.7pt]
		Velocity quadrature & Contract a weighted tensor with arbitrary unit directions & Check harmonic coefficients and Gaussian amplitude separately & Higher ranks and propagation errors\\[2.7pt]
		Equivalent equations & Rotate wave vector and conserved fields together & Compare each homogeneous term of the symbol & Finite wavenumbers and nonlinear terms\\[2.7pt]
		Hydrodynamic spectrum & Rotate wave vector and polarization together & Compare decay, phase and transverse splitting & Other branches and finite amplitudes\\[2.7pt]
		Kinetic response & Rotate the wave at fixed rarefaction and collision law & Compare directional spread and error against a kinetic reference & Angular sampling and kinetic closure\\[2.7pt]
		Boundary treatment & Rotate wall, incident state and measurement frame & Check half-space fluxes, then slip and wall position & Accommodation and reconstruction\\
	\end{tabular}
	\caption{Statements of rotational symmetry in lattice kinetic theory. Each row identifies a transformed object, the corresponding test, and the residual uncertainty left unconstrained by that test.}
	\label{tab:objects}
\end{table}

\subsection{From shear waves to thermal and rarefied transport}

Moving beyond isothermal shear waves raises two distinct theoretical
questions: how thermal coupling amplifies sensitivity to high-order
moments, and how finite rarefaction or solid boundaries expose
velocity-quadrature errors that low-order polynomial tests cannot
capture. In a monatomic gas, the stress tensor is a second moment of
the peculiar velocity, whereas the conductive heat flux is a
contraction of a third moment. At the first step of the gradient
expansion, streaming raises the required equilibrium moment rank for
each flux by one~\citep{VelShanYuan,Nie2008Galilean}. Because energy
factors contribute higher powers of velocity than momentum factors,
a high-order moment defect can enter thermal attenuation at a lower
order in wavenumber than shear attenuation. Moreover, at finite
drift and temperature offset, terms in the fourth equilibrium moment
enter energy transport even though they vanish upon linearization
about a static reference state. Thermal acoustics and a uniformly
drifting gas therefore provide complementary probes of a compressible
model~\citep{ThNie,ThLiShan,ThChen}.

Multispeed quadratures allow moment accuracy to be varied
systematically while preserving cubic
symmetry~\citep{VelShanCartesian,Shan2016Lattices}, and reveal a
further geometric subtlety: matching every coordinate-plane marginal
does not guarantee three-dimensional equivalence. We compare D3V39,
D3V103, D3V107, D3V121, and D3V343 in common thermal units. Two of
the 107-velocity rules share identical marginals on every coordinate
plane yet differ in mixed moments involving all three velocity
components. For 343 velocities, the integer tensor product
integrates polynomials exactly through degree nine, whereas the
product of seven-node Gauss--Hermite rules reaches degree thirteen.
This comparison isolates velocity integration alone; propagation on
a spatial mesh introduces a separate source of directional
error~\citep{VelWilde,ThLatt}.

As the Knudsen number increases, streaming couples the density
response to arbitrarily high angular sectors, lifting the low-order
polynomial restrictions of leading hydrodynamics. Rayleigh--Brillouin
scattering reveals the resulting sensitivity to both the relaxation
spectrum and the velocity quadrature~\citep{ShiShan2021,VelShi}.
Near a solid boundary, a wall partitions the velocity space by the
sign of the normal component~\citep{VelHalf,ThFeuchter}, introducing
an independent directional quadrature error before any scattering law
or boundary geometry is discretized. Comparing bulk kinetic
responses and incident half-space wall fluxes against separate
continuous kinetic references thus isolates velocity-sampling errors
at their source.

\subsection{Directional spread and error in the mean}
\label{sec:errors}

Beyond leading hydrodynamics, a further conceptual issue arises:
does smaller angular variation imply higher physical accuracy? To
separate how strongly an observable varies under rotation from how
far its mean lies from the physical reference, let $q_j$ be a real
scalar measured at orientation $j$ with all physical parameters
fixed. For weights $p_j>0$ with $\sum_j p_j=1$, we define
\begin{align}
\bar q &= \sum_j p_j q_j,\qquad
\sigma_\Omega^2 = \sum_j p_j(q_j-\bar q)^2,
\label{eq:test-spread}\\
E_{\rm rms}^2 &\equiv \sum_j p_j(q_j-q_{\rm ref})^2 \nonumber\\
&=\sigma_\Omega^2+(\bar q-q_{\rm ref})^2 .
\label{eq:test-error}
\end{align}
Here $q_{\rm ref}$ denotes the common physical reference across the
rotated experiments, and the cross term vanishes because
$\sum_j p_j(q_j-\bar q)=0$. This decomposition makes explicit why
isotropy cannot be treated as a single pass--fail benchmark:
rotational isotropy and physical accuracy can decouple. A scheme may
exhibit negligible directional spread while carrying a substantial
systematic bias, or a small mean bias solely through cancellation of
opposing directional errors. Weighting three symmetry axes equally
characterizes only those directions, whereas an unbiased spherical
mean requires sampling with respect to solid angle. For vector and
tensor observables, we first rotate each output back to the reference
frame; for a shear wave, we further separate the directional
variation of the mean decay rate from the basis-independent
splitting between its two polarizations at a fixed wave vector.

The required angular sampling likewise depends on the observable.
Three symmetry directions suffice to determine the sixth-degree
cubic polynomial governing thermal attenuation in
\S\,\ref{sec:thermal}, whereas for the finite-rarefaction response
in \S\,\ref{sec:rare-scan} the same three directions miss even the
minimum revealed by adding a single oblique ray. We therefore adopt
equal solid-angle weights to compare the two contributions in
Eq.~\eqref{eq:test-error} as the wavelength decreases.

\subsection{Scope and conventions}

This work develops a systematic theoretical analysis of rotational
symmetry in classical lattice Boltzmann models for fluids, tracing
its structural consequences from foundational kinetic theory to
modern high-order and rarefied formulations. The analysis unifies
discrete velocity symmetry, equivalent equations, wave dispersion,
velocity quadrature and high-order cubature, equivariant collision
operators, force stencils and interfacial spurious currents, thermal
acoustics, and half-range boundary quadratures within a single
diagnostic hierarchy. Our scope is accordingly focused on models and
flow benchmarks that directly formulate or test a rotational symmetry
requirement, setting aside problems in which isotropic turbulence
enters solely as an initial condition.

A proper rotation $R$ satisfies $R^{\mathsf T}R=I$ and $\det R=1$,
forming the group $\SO$ in three dimensions. Under an active
rotation, a scalar field $a$ and a polar vector $\bm u$ transform as
\begin{align}
a_R(\bm x)&=a(R^{-1}\bm x),\nonumber\\
\bm u_R(\bm x)&=R\bm u(R^{-1}\bm x),
\label{eq:action}
\end{align}
with a general tensor acquiring one factor of $R$ on each index. An
isotropic constitutive law maps every rotated input to the
correspondingly rotated output. Throughout this work, we reserve
\emph{equivariance} for this covariance of a map and
\emph{invariance} for an unchanged scalar, material-coefficient
tensor, or equation form. We note explicitly whenever improper
rotations (reflections) are included. Unless stated otherwise, the
reference state is uniform, the fluid is parity symmetric, and the
rotation is time independent; a rotating reference frame introduces
inertial forces and defines a distinct problem.

Four theoretical questions organize the remainder of this paper.

\emph{How does continuum rotational invariance map onto a discrete
	kinetic model?} Sections~\ref{sec:history}--\ref{sec:collision}
establish the formal passage from molecular rotations to a finite
velocity set and a collision operator acting on its populations,
distinguishing lattice permutation symmetry from full $\SO$
covariance.

\emph{Where do directional defects first enter on standard lattices,
	and why can common diagnostics miss them?}
Sections~\ref{sec:hydro} and~\ref{sec:bridge} use the continuously
variable wave direction in Fourier space to uncover finite-wavelength
shear splitting and interfacial tangential errors that long-wave
viscosity and lattice permutations leave unconstrained.

\emph{Why do thermal coupling, finite rarefaction, and solid walls
	tighten moment requirements and decouple isotropy from accuracy?}
Sections~\ref{sec:multi}--\ref{sec:rarefied} analyze multispeed
quadratures through off-plane moments, heat transport, bulk kinetic
responses, and incident half-space wall fluxes, separating angular
spread from mean bias.

\emph{How can a rotation test cleanly isolate the source of an
	error?} Sections~\ref{sec:applications} and~\ref{sec:protocol}
extend the framework to forcing, interfaces, wall geometry,
prescribed material axes, and learned collisions; in particular,
equal-length wave-vector pairs distinguish basis-independent
polarization splitting from basis-dependent mixing between transverse
components.

To make these analyses self-contained and reproducible, we
reconstruct each quadrature from its defining moments, evaluate
directional contractions and kinetic responses directly, and advance
periodic waves in lattice space. Independent checks draw on archived
quadrature weights and the spectra of the complete linearized
evolution operators. All finite-rarefaction calculations are
performed in continuous space and time, thereby isolating velocity
quadrature from spatial interpolation.

\section{From molecular collisions to angular relaxation modes}
\label{sec:history}

A gas can attenuate a sound wave without distinguishing the laboratory
axes. How much of that attenuation is dictated by symmetry alone?
Following the spectral framework of \citet{HistWang1952}, this question
is resolved by separating three operations that reappear throughout
lattice Boltzmann theory: classifying velocity perturbations by their
angular dependence, determining how collisions act on each class, and
coupling the classes through free streaming. Whereas the first operation
is fixed by rotational symmetry and the second depends on the
interaction law, the third makes the collision spectrum observable
through wave dispersion and decay.

\subsection{The angular content of a Cartesian moment}

A Cartesian formulation begins naturally with the Hermite expansion of
\citet{HistGrad1949Hermite,HistGrad1949Kinetic}. Consider a Maxwellian
with mean velocity $\bm u_0$ and thermal variance
$\theta_0=k_{\rm B}T_0/m_{\rm mol}$ per Cartesian component, and write
$\bm v=(\bm\xi-\bm u_0)/\sqrt{\theta_0}$ for the dimensionless
peculiar velocity. The Gaussian weight and the associated Hermite
tensors are
\begin{align}
w(\bm v)&=(2\pi)^{-3/2}\exp(-v^2/2),\\
H^{(n)}_{i_1\ldots i_n}
&=\frac{(-1)^n}{w}
\frac{\partial^n w}{\partial v_{i_1}\cdots\partial v_{i_n}} .
\label{eq:hist-rodrigues}
\end{align}
Because the Gaussian depends only on $v=|\bm v|$, the chain rule
ensures that each derivative index transforms as a Cartesian vector.
This construction groups all products of one-dimensional Hermite
polynomials of total degree $n$ into a single symmetric tensor, while
also specifying how repeated entries are counted in a contraction; for
example, $xxy$, $xyx$, and $yxx$ together contribute three copies of the
same independent coefficient.

A symmetric tensor need not be irreducible under rotations. For a
symmetric third-rank coefficient $A_{ijk}$, define $q_i=A_{ipp}$
(summing over $p$). Its irreducible decomposition reads
\begin{align}
A_{ijk}&=A_{\langle ijk\rangle}
+\frac{q_i\delta_{jk}+q_j\delta_{ik}+q_k\delta_{ij}}{5},
\label{eq:hist-third}\\
A_{\langle ipp\rangle}&=0 .
\end{align}
The denominator follows from contracting two indices of the numerator,
which yields $3q_i+q_i+q_i$. The ten Cartesian components thus decompose
into a seven-dimensional traceless tensor and a three-dimensional
vector. In Grad's 13-moment closure
\citep[eqs.~(5.4)--(5.10)]{HistGrad1949Kinetic}, the vector is retained
for heat transport while the traceless third-rank part is discarded.
Together with density, velocity, temperature, and the five deviatoric
stresses, the variable count is $1+3+1+5+3=13$. When the expansion is
centered on the local mean velocity and temperature, the retained vector
is proportional to the heat flux, with corresponding polynomial
$H^{(3)}_{ipp}=v_i(v^2-5)$. Selecting a trace therefore preserves an
entire rotationally closed family with fewer variables than a full
third-order approximation.

Two structural distinctions from Grad's subsequent analyses bear
directly on moment selection. First, comparing moment closures that
share identical conservation laws in a steady plane shock shows that
closure accuracy depends on how faithfully the retained modes capture
the nonequilibrium distribution \citep{HistGrad1952Shock}. Second,
the question of which densities obey conservation laws when the
microscopic dynamics admits additional invariants is distinct from
spatial isotropy \citep{HistGrad1952Integrals}: a molecular gas with
internal angular momentum and a monatomic gas whose collision law is
invariant under spatial rotations possess different state variables.
Imposing rotational symmetry on a monatomic lattice collision does not,
by itself, introduce a spin density.

\subsection{What isotropy fixes in the sound problem}

Write $f=M(1+h)$ with $M$ a spatially uniform Maxwellian at rest and
$|h|\ll1$. Let $\mathcal L$ denote the linearized collision operator
acting on $h$, with nonpositive eigenvalues in the decay convention, and
define $(U_R h)(\bm v)=h(R^{-1}\bm v)$ for a proper rotation $R$. In an
isotropic gas, simultaneous rotation of the incoming and outgoing
velocities leaves their relative speed, scattering angle, and
integration measure unchanged. Changing integration variables in the
collision integral yields
\begin{equation}
\mathcal L U_R=U_R\mathcal L .
\label{eq:hist-commute}
\end{equation}
For a moving reference state, the analogous relation connects operators
evaluated at $\bm u_0$ and $R\bm u_0$, whereas the fixed-state
commutator~\eqref{eq:hist-commute} relies on the isotropy of the rest
frame.

Expressing the integral kernel in terms of the two speeds and the angle
between the velocities reduces the eigenvalue problem to a single radial
equation for each spherical-harmonic degree $\ell$
\citep[Sec.~II, Eqs.~(10)--(12)]{HistWang1952}. The key angular
integral, with orthonormal spherical harmonics $Y_{\ell m}$ and
Legendre polynomial $P_j$, is
\begin{align}
&\int_{S^2} P_j(\widehat{\bm v}\cdot\widehat{\bm v}')
Y_{\ell m}(\widehat{\bm v}')\,d\widehat{\bm v}'
\nonumber\\
&\hspace{12mm}=\frac{4\pi}{2\ell+1}\delta_{j\ell}
Y_{\ell m}(\widehat{\bm v}).
\label{eq:hist-angular}
\end{align}
This identity follows from the addition theorem and orthogonality, and
its right-hand side makes the degeneracy immediate: every orientation
label $m=-\ell,\ldots,\ell$ obeys the same radial equation, so each
radial eigenfunction in sector $\ell$ generates $2\ell+1$ partners. The
full multiplicity can be larger if eigenvalues from different sectors
coincide.

This block structure holds without assuming a discrete radial spectrum.
Choose any orthonormal radial basis at fixed $\ell$, labeled by $r$,
and apply the same choice for every $m$. In the resulting product basis,
the matrix elements take the form
\begin{equation}
\mathcal L_{r\ell m,r'\ell'm'}
=\delta_{\ell\ell'}\delta_{mm'}\,L^{(\ell)}_{rr'} .
\label{eq:hist-radial}
\end{equation}
To isolate what remains unconstrained by symmetry, collect the radial
copies of the same angular representation $V_\ell$ in a multiplicity
space $M_\ell$. For any rotation-invariant truncation retaining
complete multiplets, Schur's lemma gives
\begin{align}
\mathcal V&=\bigoplus_{\ell}(M_\ell\otimes V_\ell),\nonumber\\
U_R&=\bigoplus_{\ell}(I_{M_\ell}\otimes D^{(\ell)}(R)),\nonumber\\
\mathcal L&=\bigoplus_{\ell}(A_\ell\otimes I_{2\ell+1}).
\label{eq:hist-multiplicity}
\end{align}
Here $D^{(\ell)}$ rotates the angular coordinates and $A_\ell$ acts on
radial amplitudes. A block connecting two radial copies must intertwine
the two angular actions; in matched bases it is scalar on $V_\ell$, and
the scalars for all pairs assemble into the matrix $A_\ell$ with entries
$L^{(\ell)}_{rr'}$ in Eq.~\eqref{eq:hist-radial}, whereas no coupling
is permitted between inequivalent angular degrees. For general
interaction laws, coupling between distinct radial labels $r$ and $r'$
remains allowed \citep[Sec.~V, following Eq.~(36)]{HistWang1952}.
Section~\ref{sec:collision} applies this same representation-theoretic
argument to the irreducible representations of the cube.

\subsection{Why Maxwell molecules are special}

For a repulsive force proportional to the inverse fifth power of
separation (corresponding to an inverse-fourth-power potential),
\citet{HistMaxwell1867} showed that the rate of deflections within a
specified angular range is independent of relative speed. In modern
terminology, the Maxwell-molecule kernel $B(g,\cos\chi)$ depends on the
deflection angle $\chi$ alone, where $g$ is the relative speed. This
condition governs the product of relative speed and differential cross
section in the Boltzmann integral and does not require scattering to be
uniform in angle; by contrast, the Maxwellian equilibrium itself
arises for general collision laws.

Under this speed-independent kernel, the radial problem admits an exact
polynomial solution. Using the Sonine or generalized Laguerre
polynomials of the Burnett basis \citep{HistBurnett1936,HistWang1952},
define
\begin{equation}
\Phi_{r\ell m}(\bm v)=
N_{r\ell}\,v^\ell L_r^{\ell+1/2}(v^2/2)
Y_{\ell m}(\widehat{\bm v}) ,
\label{eq:hist-burnett}
\end{equation}
where $N_{r\ell}$ normalizes the functions in the Gaussian inner
product. (Note that \citet[Eq.~(23)]{HistWang1952} use $\bm c=\bm v/\sqrt{2}$
with a weight proportional to $\exp(-c^2)$, which accounts for the
rescaled argument.) Setting $x=v^2/2$ yields a radial weight
proportional to $x^{\ell+1/2}e^{-x}$, fixing the Laguerre index. For
the linearized Maxwell-molecule operator,
\begin{equation}
\mathcal L\Phi_{r\ell m}=-\nu_{r\ell}\Phi_{r\ell m},
\label{eq:hist-maxwell}
\end{equation}
a spectral structure that extends even to angularly singular Maxwell
kernels \citep{HistLerner2013}. Crucially, the diagonal form in this
specific polynomial basis encodes information about the interaction law
beyond the rotational symmetry of Eq.~\eqref{eq:hist-radial}.

This distinction is directly illustrated by the eigenvalue spectrum in
Table~I of \citet{HistWang1952}. The zero modes lie at $(r,\ell)=(0,0)$,
$(0,1)$, and $(1,0)$, with multiplicities $1$, $3$, and $1$
corresponding to mass, momentum, and energy. The stress mode $(0,2)$
and the heat-flux mode $(1,1)$ relax at distinct rates, with
$\nu_{11}/\nu_{02}=2/3$. By contrast, $\nu_{11}=\nu_{20}$ even though
the two modes transform as a vector and a scalar---an accidental
degeneracy noted in Sec.~IV of \citet{HistWang1952}. A shared decay
rate can therefore reflect either a rotational constraint or a specific
property of the molecular interaction; the spectrum alone does not
distinguish the two. In an isothermal lattice model, the conserved
energy mode is usually absent, further altering the interpretation of
scalar relaxation.

\subsection{Identifying the same modes in Hermite space}

The translation back to Cartesian coefficients follows from the tensor
decomposition of \citet[Sec.~30, pp.~282--283]{HistGrad1958}, which
constructs a symmetric tensor of rank $n$ from a traceless tensor of
rank $\ell$ and $r$ Kronecker deltas. The correspondence with the
spectral labels $(r,\ell)$ is
\begin{equation}
n=\ell+2r,\qquad
\mathrm{Sym}^n(\mathbb R^3)
\simeq\bigoplus_{r=0}^{\lfloor n/2\rfloor} V_{n-2r},
\label{eq:hist-layers}
\end{equation}
where $V_\ell$ has dimension $2\ell+1$. \citet{HistIkenberry1961,HistIkenberry1962}
subsequently constructed the associated homogeneous harmonics from
Legendre polynomials and expanded Grad's Hermite tensors in these radial
and angular factors to arbitrary degree. For a traceless tensor $T$,
the polynomial $T_{i_1\ldots i_\ell}v_{i_1}\cdots v_{i_\ell}$ is
harmonic because the Laplacian contracts two indices, so its restriction
to the unit sphere has angular degree $\ell$. Multiplying by the radial
polynomial in Eq.~\eqref{eq:hist-burnett} raises the total degree by
$2r$ while preserving that angular dependence.

The lowest nontrivial example already demonstrates why assigning a
single rate to a Cartesian entry can be misleading. With the variance
convention of Eq.~\eqref{eq:hist-rodrigues},
\begin{align}
H^{(3)}_{xxx}
&=v_x^3-3v_x \nonumber\\
&=\left(v_x^3-\frac{3}{5}v_xv^2\right)
+\frac{3}{5}v_x(v^2-5).
\label{eq:hist-cubic}
\end{align}
The Laplacian of the first parenthetical term vanishes, placing it in
$(r,\ell)=(0,3)$, whereas the second term belongs to $(1,1)$ and is
proportional to Grad's contracted heat-flux polynomial. The two terms
within this single Cartesian entry can therefore decay at different
rates even in an exactly isotropic gas. By contrast,
$H^{(3)}_{xyz}=v_xv_yv_z$ is already harmonic and lies entirely in the
$(0,3)$ sector. Relaxing every third-order Cartesian component at a
common rate preserves rotational symmetry within that degree, but
suppresses this physical distinction. Equation~\eqref{eq:hist-cubic}
also anticipates a discretization hazard: sampling $H^{(3)}_{xxx}$ on a
standard lattice may yield zero because the two terms cancel at every
discrete velocity, yet under distinct relaxation rates this cancellation
generally fails after collision.

Within a single complete Hermite degree, each $V_\ell$ appears at most
once; across different degrees, however, it recurs. For example, the
traceless stress at degree two and the traceless single trace at degree
four both transform as $V_2$. If their five-component coefficient
vectors are $a_m$ and $b_m$ in matched angular bases, the linear map
\begin{equation}
\begin{pmatrix}a'_m\\ b'_m\end{pmatrix}
=
\begin{pmatrix}\alpha&\beta\\ \gamma&\delta\end{pmatrix}
\begin{pmatrix}a_m\\ b_m\end{pmatrix},
\qquad -2\leq m\leq2,
\label{eq:hist-example}
\end{equation}
provides the two-copy realization of $A_2\otimes I_5$ in
Eq.~\eqref{eq:hist-multiplicity}. It commutes with every rotation
provided the four scalars are independent of $m$. Setting
$\beta=\gamma=0$ imposes the additional assumption of separate
relaxation by degree. The Maxwell eigenbasis supplies a kinetic
justification for this assumption in the linearized problem, a
connection exploited in spectral lattice Boltzmann modeling
\citep{Yan2024SMRT}.

In spontaneous Rayleigh--Brillouin scattering, \citet{ShiShan2021}
adopted relaxation rates derived from the Maxwell-molecule operator;
comparison with a fast spectral solution showed that higher-order rates
exert a growing influence as the Knudsen number increases. This
sensitivity to the collision spectrum complements the
velocity-quadrature test of \citet{VelShi} analyzed in
Section~\ref{sec:stencils}: an angularly covariant relaxation model can
still yield an inaccurate scattering spectrum.

Finally, even when collisions are diagonal, sound propagation couples
the angular sectors. For a plane wave directed along $z$, multiplication
by $v_z$ in the streaming term connects angular degrees $\ell-1$ and
$\ell+1$ at fixed $m$ \citep[Eq.~(25)]{HistWang1952}, while asymptotic
analysis further separates kinetic transients from the evolution of
fluid variables \citep{HistGrad1963}. A lattice calculation must
therefore resolve two distinct questions: which angular multiplets
survive velocity discretization, and how accurately does their coupling
through streaming reproduce the directional dependence of the continuum
modes?
\section{From discrete rotations to moment isotropy}
\label{sec:stencils}

\subsection{Which property of a velocity set matters?}

The hexagonal lattice used in early lattice-gas models
\citep{VelFHP,Frisch1987} admits an isotropic fourth-rank velocity
tensor, as sixfold symmetry suffices to enforce isotropy of the momentum
flux. In the lattice Boltzmann method (LBM), the freedom to assign
weights changes the design problem because velocity directions on
different speed shells can compensate for one another. This explains why
a square grid can support an isotropic viscous stress even though the
four axial links alone fail the fourth-rank test.

Consider velocities $\bm c_i$ with weights $w_i$ normalized by
$\sum_i w_i=1$, and define the rank-$r$ moment and its directional
contraction as
\begin{align}
M^{(r)}&=\sum_i w_i \bm c_i^{\otimes r}, \nonumber\\
P_r(\bm n)&=\sum_i w_i(\bm c_i\cdot\bm n)^r,
\qquad |\bm n|=1.
\label{eq:vel-contract}
\end{align}
Any transformation that permutes the velocities while preserving their
weights leaves every $M^{(r)}$ invariant. Conversely, at a given rank,
the complete symmetry of $M^{(r)}$ implies by polarization that it is
uniquely determined by the homogeneous polynomial $P_r(\bm n)$. Thus
$M^{(2m)}$ is isotropic precisely when $P_{2m}$ is constant on the unit
sphere, while opposite velocities with equal weights eliminate every odd
moment.

The value of that constant carries independent physical information. Let
$\Delta^{(2m)}$ denote the sum over all distinct products of $m$
Kronecker deltas pairing the $2m$ indices. In $d$ dimensions, repeated
contraction of an isotropic moment yields
\begin{align}
M^{(2m)}&=A_m\Delta^{(2m)},\nonumber\\
A_m&=\frac{\sum_i w_i |\bm c_i|^{2m}}
{d(d+2)\cdots(d+2m-2)}.
\label{eq:vel-amplitude}
\end{align}
While the angular test fixes the tensor structure, matching a centered
Gaussian of component variance $c_s^2$ additionally requires
$A_m=c_s^{2m}$. A single nonzero speed $c$ with unit total weight
illustrates this distinction: even a continuum of uniformly distributed
directions gives $A_1=c^2/d$ and $A_2=c^4/[d(d+2)]$, so $A_2\ne A_1^2$.
Angular refinement alone cannot supply the missing radial variance.

\subsection{An angular selection rule and its limits}

A useful sufficient criterion in two dimensions follows from the planar
analysis of \citet{VelChenGoldhirsch} and the linear-algebraic argument
of \citet{VelChenOrszag}. For nonzero velocities, let $c_i$ and $\phi_i$
denote the speed and polar angle. Expanding $\cos^{2m}(\phi_i-\theta)$
shows that the only possible nonconstant angular harmonics have orders
$2,4,\ldots,2m$, yielding the exact cancellation conditions
\begin{equation}
\sum_{i:\,c_i>0} w_i c_i^{2m}
e^{\mathrm{i}\ell\phi_i}=0,\qquad
\ell=2,4,\ldots,2m .
\label{eq:vel-selection}
\end{equation}
For a weighted set invariant under a rotation through $2\pi/B$, the sum
equals itself multiplied by $e^{2\pi\mathrm{i}\ell/B}$, so only
multiples of $B$ can survive. When $B$ is even, every even rank below
$B$ is therefore isotropic. A regular hexagon has its first allowed
angular defect at rank six, whereas an octagon shifts it to rank
eight---a property exploited by \citet{VelWatari} in a multispeed
thermal finite-difference model (where the rank-seven moment vanishes by
inversion).

This criterion is sufficient, though not necessarily sharp, for a
weighted union of shells. For four unit axial links and four diagonal
links of speed $\sqrt{2}$ with per-velocity weights $w_a$ and $w_d$, the
fourth harmonic at ranks four and six is proportional to
\begin{equation}
w_a-4w_d,\qquad w_a-8w_d,
\label{eq:vel-shell}
\end{equation}
respectively, even though the square symmetry is identical in both
tests. The D2Q9 choice ($w_a=1/9$, $w_d=1/36$, and rest weight $4/9$)
cancels the first expression, leaving the sixth directional moment
\begin{equation}
P_6(\theta)=\frac{5}{12}-\frac{1}{12}\cos(4\theta).
\label{eq:vel-d2q9}
\end{equation}
Averaging this stencil with an equally weighted copy rotated by $\pi/4$
eliminates the angular defect exactly, yet the mean remains $5/12$,
whereas the Gaussian value at $c_s^2=1/3$ is $15c_s^6=5/9$. This example
separates two distinct effects of adding a rotated copy: it can equalize
the sixth-rank moment along every direction while leaving the common
amplitude incorrect.

A related qualification concerns tensor contraction. For a single shell,
contracting $M^{(r)}$ once yields $c^2 M^{(r-2)}$, so isotropy
propagates downward across even ranks. For multiple shells, however,
the trace weights each shell by an extra factor of its squared speed,
meaning that a cancellation between shells at one rank need not persist
at the next lower rank. Indeed, setting $w_a=8w_d>0$ in
Eq.~\eqref{eq:vel-shell} produces an isotropic sixth moment alongside an
anisotropic fourth moment; every rank entering the kinetic closure must
therefore be verified independently.

In three dimensions, the analog of Eq.~\eqref{eq:vel-selection} uses
spherical harmonics $Y_{\ell q}$ evaluated at
$\widehat{\bm c}_i=\bm c_i/c_i$. At fixed rank $2m$, the sums
\begin{equation}
\sum_{i:\,c_i>0} w_i c_i^{2m}
Y_{\ell q}(\widehat{\bm c}_i),\qquad -\ell\le q\le\ell,
\label{eq:vel-harmonic}
\end{equation}
must vanish for every even $\ell$ from $2$ through $2m$. This follows by
expanding $(\widehat{\bm c}_i\cdot\bm n)^{2m}$ in Legendre polynomials
and applying the addition theorem, since every even degree in that range
carries a nonzero coefficient. Because a cubic orbit can retain the
harmonic $n_x^4+n_y^4+n_z^4-3/5$ on the unit sphere, the order of the
cubic rotation group cannot simply be substituted for $B$ in the planar
selection rule.

\subsection{Designing a quadrature for the intended moments}

The Hermite formulation of lattice kinetics
\citep{VelShanHe,VelShanYuan,Shan2016Lattices} recasts the choice of
velocities as a numerical-integration problem, which \citet{VelPhilippi}
framed in terms of preserving the inner product on the retained
polynomial space. For a Gaussian multiplied by a polynomial of total
degree $N$, a rank-$M$ moment involves polynomials of degree at most
$N+M$, so a cubature rule of precision $Q$ suffices whenever
\begin{equation}
Q\geq N+M .
\label{eq:vel-degree}
\end{equation}
In particular, preserving all inner products through degree $N$ is
guaranteed by $Q\geq 2N$. This bound assumes complete polynomial spaces
and a fixed reference Gaussian, although symmetries or restricted
observables may permit a lower degree. The sufficient conditions of
\citet{VelChenShan} illustrate how target moment accuracy constrains
both the weights and the polynomial expansion.

For example, a tensor product of three-node Gauss--Hermite rules
integrates every monomial of degree at most five \emph{in each
	coordinate}: it integrates $c_x^2c_y^2c_z^2$ exactly but fails for
$c_x^6$. Although both monomials have the same total degree, listing a
sixth-order term in a product equilibrium reveals little about the
largest \emph{complete} Hermite subspace supported by that quadrature.
Conversely, exact integration of an equilibrium moment alone does not
determine its nonequilibrium dynamics, because the streaming derivative
introduces an additional velocity factor in the moment hierarchy
\citep{VelShanYuan,VelColosqui}.

Several design strategies have emerged for attaining higher precision.
One route projects higher-dimensional symmetric sets onto three
dimensions: \citet{VelChenGoldhirsch} combined a four-dimensional
face-centered hypercubic set with its rotated dual, rescaled selected
shells, adjusted weights, and projected the resulting multispeed
construction onto 59 distinct three-dimensional velocities satisfying
the sixth-rank moment conditions. A second route builds multidimensional
rules from admissible one-dimensional lattices and prunes redundant
shells: \citet{VelEntropy,VelKarlin} derived a 41-velocity model by
pruning a 125-velocity product, and \citet{VelFactor} formalized the
associated factorization and pruning procedure. Removing a complete
symmetry orbit preserves the point group, provided the surviving
weights still satisfy the prescribed moment constraints.

A third approach solves the moment constraints directly for the weights
on Cartesian grids, as characterized by \citet{VelShanCartesian} and
automated for user-selected shells by \citet{VelSpiller}, who treated
$c_s^2$ as a free parameter and examined weight positivity. At fixed
$c_s^2$, the constraints are linear in the weights; a solution with
negative weights can still integrate the target polynomials exactly, but
forfeits the positive discrete inner product underlying many kinetic
constructions. Algebraic solvability, positivity, and the cost of long
streaming links therefore act as separate design criteria.

Changing the spatial grid also alters which velocity sets can stream
exactly. Body-centered cubic grids support a 15-velocity scheme
\citep{VelAlim}, a crystallographic formulation \citep{VelNamburi}, and
an on-lattice 81-velocity model for transonic flow \citep{VelAtif}.
Alternatively, angular and radial quadratures can be chosen separately
in spherical coordinates \citep{VelSpherical}. Once the integer-link
constraint is relaxed, more compact cubatures become available:
\citet{VelWilde} replaced a 25-point product rule in two dimensions with
a degree-nine 19-point cubature, and their three-dimensional tests
included a degree-seven 27-point rule---a distinction that cannot be
inferred from the node count alone when comparing it with the standard
degree-five D3Q27. Off-lattice propagation, however, introduces an
additional spatial approximation whose directional error requires its
own assessment. Section~\ref{sec:multi} compares the complete tensor
spaces and the first unresolved moments of five widely used multispeed
families.

\subsection{Rotating bases and finite-Knudsen-number transport}

An alternative strategy samples an ensemble of lattice orientations in
time \citep{VelChenRotate}, as implemented with volumetric propagation by
\citet{VelZhangRotate}. After advection, density, momentum, and the
nonequilibrium momentum flux $\bm\Pi^{\mathrm{neq}}$ are evaluated on
the old basis; on the newly rotated velocities $\bm c'_i$, the stress
contribution prior to relaxation is reconstructed as
\begin{equation}
f_i^{\mathrm{neq}\prime}=
\frac{w_i}{2c_s^4}
\big(\bm c'_i\bm c'_i-c_s^2\bm I\big)
\mathbin{:}\bm\Pi^{\mathrm{neq}} .
\label{eq:vel-rotation}
\end{equation}
Second- and fourth-rank Gaussian identities ensure that this
reconstruction carries zero mass and the prescribed stress, while
inversion symmetry guarantees zero momentum. Because the projection
discards independent higher-order nonequilibrium information, each step
alters both the sampled directions and the kinetic closure.

In aligned and $45^\circ$ shear-wave tests, both fixed and rotated bases
exhibited little orientation dependence at small Knudsen number, whereas
at $\mathrm{Kn}=2.8/(2\pi)$ the fixed-basis decay curves separated while
the rotated-basis curves nearly coincided; the corresponding sound-pulse
test at $\mathrm{Kn}=0.5$ likewise yielded a much more circular front
under rotation \citep{VelZhangRotate}. The interpretation depends on the
averaging operation. Although uniform sampling renders the angular
measure isotropic in expectation, identifying time sampling with
averaging the evolving distributions relies on the ergodicity assumption
invoked in those studies. In any single realization, finite sampling,
the reconstruction of discarded modes, and the spatial propagation rule
all contribute, while the radial content remains invariant under every
rotation.

Rarefied-flow studies expose a further distinction between angular
symmetry and kinetic accuracy. Separating velocity-discretization and
space--time errors for spontaneous Rayleigh--Brillouin scattering with
on-lattice rules up to degree 39, \citet{VelShi} reported errors below
$1\%$ relative to their discrete-velocity reference up to $\mathrm{Kn}=2$
for the degree-29 rule. That accuracy, however, is specific to the bulk
scattering problem. At a solid wall, the relevant integrals split across
the two signs of $\bm c\cdot\bm n_w$ (with $\bm n_w$ the wall normal),
and full-space polynomial precision does not control this half-space
discontinuity.

For instance, the parity of the one-dimensional quadrature order affects
wall-bounded flows \citep{VelMengAnalysis,VelMengWall}, because an
odd-node rule includes a zero normal velocity whose particles never
strike an aligned wall. To address this half-space structure,
\citet{VelHalf} treated incoming and outgoing velocities with half-range
quadratures, whereas \citet{VelIlyin} constrained full-space Maxwellian
moments while minimizing errors in half-moments and Abramowitz integrals
on Cartesian velocity sets. Together, these studies suggest a clean
diagnostic test: rotate the wall normal relative to a fixed velocity set
while holding the physical gas--surface law and spatial resolution
fixed, and compare the resulting slip and stress against both a
reference solution (measuring physical accuracy) and the angular mean
(isolating directional variation).
\section{What symmetry requires of a collision model}
\label{sec:collision}

\subsection{Specifying the space in which relaxation acts}

The collision model of \citet*{BGK1954}, commonly known as BGK, assigns
the same decay time to all disturbances outside the equilibrium
manifold, so its scalar relaxation commutes with every linear
transformation of those disturbances. In a lattice implementation,
however, the equilibrium map, the identification of conserved fields,
and the streaming step each impose additional symmetry requirements.
Conversely, multiple decay times can be fully consistent with rotational
invariance; the kinetic models of \citet{GrossJackson} illustrate how
selected parts of the collision spectrum can retain their own dynamics.

In the multiple-relaxation-time (MRT) construction
\citep{DHumieres,MRT3D}, a local time step in moment coordinates is
written as
\begin{equation}
\bm m^*=\bm m-S(\bm m-\bm m^{\rm eq}),\qquad
\bm m=M\bm f ,
\label{eq:coll-mrt}
\end{equation}
where the asterisk denotes post-collision values. In a fixed linear
basis, a channel permutation $\Pi_g$ is represented by
$D_g=M\Pi_g M^{-1}$. If the equilibrium is equivariant, the remaining
condition is $[D_g,S]=0$ on the attainable departures from equilibrium.
In a state-dependent frame, the basis itself must transform as well;
diagonalizing $S$ without transforming $D_g$ obscures the effect of a
change of variables. The comparison of collision formalisms by
\citet{Coreixas2019} helps separate such coordinate choices from changes
in the equilibrium or closure.

A second construction starts from full Hermite tensors
\citep{ShanChenMRT,Shan2019,Temperature,Li2021,Shan2021}. Centering
removes the local velocity from the reference Gaussian, and scaling by
the thermal speed yields the dimensionless velocity in
Eq.~\eqref{eq:hist-rodrigues}; both transformations commute with
simultaneous rotation of the molecular and fluid velocities. In a model
diagonal by Hermite degree, one can then assign a scalar relaxation
rate to each trace sector of that degree---the angular multiplets of
Eq.~\eqref{eq:hist-layers}---an assumption that discards the
off-diagonal couplings illustrated by Eq.~\eqref{eq:hist-example}.

For example, in three dimensions a symmetric second-order departure $A$
admits the unique decomposition
\begin{equation}
A=A^\circ+\tfrac13(\tr A)I,\qquad \tr A^\circ=0 .
\end{equation}
A rotation through $\pi/4$ about the $z$ axis maps
$\operatorname{diag}(1,-1,0)$ to the symmetric $xy$ shear with unit
off-diagonal entries, so an isotropic linear relaxation confined to this
rank must assign them the same rate $s_\nu$. In standard isothermal
lattice units, the resulting kinematic viscosity is
$\nu=\cs^2(1/s_\nu-1/2)$. The trace can carry an independent rate when
it is a free kinetic variable: whereas in an energy-conserving monatomic
gas the trace of the peculiar second moment already specifies the
thermal energy, in a polyatomic model a scalar exchange between internal
and translational energy can relax at fixed total energy
\citep{Li2021,Shan2021}. Conservation laws thus determine whether an
allowed scalar block is available for tuning.

More detailed kinetic information can be incorporated through spectral
MRT models, as in the comparison of nonequilibrium shock profiles and
higher moments by \citet{Yan2024SMRT} using relaxation spectra matched
to the molecular interaction. A planar shock tests both the relaxation
rates and the adequacy of the retained velocity expansion under a strong
departure from equilibrium, while comparing the same shock across
several orientations would additionally test the angular fidelity of the
discrete representation.

\subsection{What survives on a cube}

Discrete velocity sets can be classified by their point-group symmetries
\citep{Rubinstein}. On standard cubic stencils, the proper rotation
group has 24 elements, and adjoining reflections yields the 48 signed
permutations of $O_h$. For D3Q27, an independent polynomial basis at
rest consists of products of the three one-dimensional Hermite
polynomials of degrees $0,1,2$; counting by total degree gives the
coefficients of
\begin{equation}
(1+t+t^2)^3=1+3t+6t^2+7t^3+6t^4+3t^5+t^6 .
\end{equation}
Table~\ref{tab:cube} follows by permuting the axes and reversing their
signs. For instance, the sums $xyy+xzz$ transform like $x$, whereas
interchanging $y$ and $z$ reverses the corresponding difference, and the
product $xyz$ carries a separate one-dimensional character.

\begin{table}
	\centering
	\setlength{\tabcolsep}{10pt}
	\renewcommand{\arraystretch}{1.12}
	\begin{tabular}{@{}ccll@{}}
		Degree & Count & Representative & Cubic content\\ \midrule
		0 & 1 & $1$ & $A_{1g}$\\
		1 & 3 & $x$ & $T_{1u}$\\
		2 & 6 & $xx,\ xy$ & $A_{1g}+E_g+T_{2g}$\\
		3 & 7 & $xyy\pm xzz,\ xyz$ & $T_{1u}+T_{2u}+A_{2u}$\\
		4 & 6 & $xxyy,\ xxyz$ & $A_{1g}+E_g+T_{2g}$\\
		5 & 3 & $xyyzz$ & $T_{1u}$\\
		6 & 1 & $xxyyzz$ & $A_{1g}$\\
	\end{tabular}
	\caption{Independent D3Q27 Hermite products under $O_h$. Index strings
		denote tensor entries, and cyclic partners are implicit. The suffixes
		$g$ and $u$ denote even and odd inversion parity, while $A$, $E$, and
		$T$ have dimensions 1, 2, and 3.}
	\label{tab:cube}
\end{table}

Equation~\eqref{eq:hist-multiplicity} has a direct cubic analogue. The
$O_h$ representations in table~\ref{tab:cube} are of real type: if
$W_\gamma$ occurs $m_\gamma$ times, a commuting linear map acts on these
copies by an arbitrary real $m_\gamma\times m_\gamma$ matrix tensored
with the identity on $W_\gamma$. For example, the five-dimensional
traceless stress splits into $E_g$ (diagonal deviations) and $T_{2g}$
(off-diagonal shear). Whereas cubic symmetry permits separate relaxation
rates for these two subspaces, the continuous $\pi/4$ rotation
considered above ties them together.

Reading down table~\ref{tab:cube} gives four copies of $A_{1g}$, three
of $T_{1u}$, two each of $E_g$ and $T_{2g}$, and one each of $T_{2u}$
and $A_{2u}$. The dimension of the space of maps commuting with the
cubic group is therefore
\begin{align}
\sum_\gamma m_\gamma^2
&=4^2+3^2+2^2+2^2+1^2+1^2=35 .
\label{eq:coll-count}
\end{align}
An independent count considers ordered pairs of velocities. In one
coordinate, simultaneous sign reversal leaves five pair types,
represented by $(0,0),(1,0),(0,1),(1,1),(1,-1)$; permuting the three
coordinates gives $\binom{7}{3}=35$ multisets.

If the map also preserves total Hermite degree, the multiplicities must
be counted within each row. With $m_{\gamma n}$ denoting the number of
copies at degree $n$, one obtains
\begin{equation}
\sum_{n,\gamma}m_{\gamma n}^2=1+1+3+3+3+1+1=13 .
\label{eq:coll-graded}
\end{equation}
Both counts describe linear maps before imposing conservation, an
equilibrium manifold, or dissipation; the number of adjustable transport
coefficients depends on those additional constraints.

\subsection{Restriction of an isotropic collision to stored moments}

The distinction between a missing degree of freedom and a vanishing
moment is essential. With $\cs^2=1/3$, define lattice Hermite
polynomials with dimensional leading monomial $c_\alpha^n$. At each
three-speed abscissa,
\begin{equation}
H_{xxx}=c_x^3-c_x=0,\quad H_{xxxx}=-H_{xx},\quad
H_{xxxy}=0 .
\end{equation}
Even so, a shifted third-order coefficient can survive: if
$g_i=f_i-f_i^{\rm eq}$ has zero mass and momentum, its central diagonal
third moment is $-3u_x\sum_i g_i c_{ix}^2$. Assigning zero to an
unavailable coefficient in a model tensor specifies how to extend the
stored data, but need not reproduce this central moment.

Consider the construction analyzed by \citet{LiShanShear}. Let $E$
insert zeros for unavailable entries of a symmetric tensor and let $J_r$
select the stored entries, so that $J_rE=I$ on the retained space.
Denote the orthogonal continuum trace-sector projectors by
$\mathcal P_{nj}$, ordered from highest to lowest angular degree at rank
$n$. The discrete decrement then uses
\begin{equation}
S_n=J_r\left(\sum_j\omega_{nj}\mathcal P_{nj}\right)E .
\label{eq:coll-restrict}
\end{equation}
Here the $\omega_{nj}$ are already discrete-time rates: for trapezoidal
integration of a decay with continuous time $\tau_{nj}$,
$\omega_{nj}=\Delta t/(\tau_{nj}+\Delta t/2)$, and averaging the
continuous times prior to this conversion would yield a different model.

\begin{figure}
	\centering
	\includegraphics[width=\linewidth]{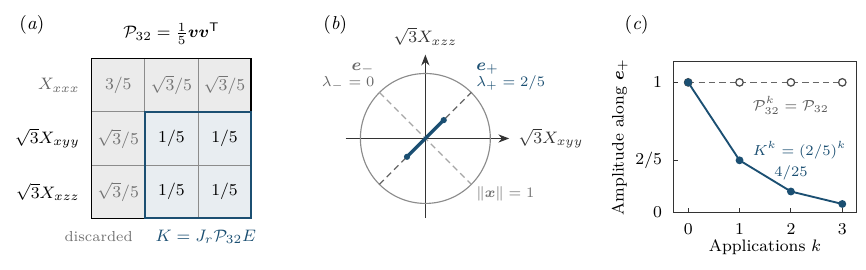}
	\caption{Loss of idempotence under zero-extension and restriction for
		the rank-three vector projector $\mathcal P_{32}$ (trace contribution
		to the decrement, prior to adding the traceless part).
		(\textit{a}) Matrix representation $\bm v\bm v^{\mathsf T}/5$ in the
		tensor-orthonormal coordinates
		$(X_{xxx},\sqrt{3}X_{xyy},\sqrt{3}X_{xzz})$, where
		$\bm v=(\sqrt{3},1,1)^{\mathsf T}$; shading marks the discarded
		$X_{xxx}$ channel and the framed $2\times 2$ submatrix defines the
		retained block $K$.
		(\textit{b}) Action of $K$ in the retained $(\sqrt{3}X_{xyy},\sqrt{3}X_{xzz})$
		plane: the unit circle is mapped onto the segment of half-length $2/5$
		along the symmetric eigenvector $\bm e_+\propto(1,1)^{\mathsf T}$ and
		annihilated along $\bm e_-\propto(1,-1)^{\mathsf T}$, compared with
		unit length for an orthogonal projector (dashed).
		(\textit{c}) Repeated application along $\bm e_+$, showing geometric
		decay $K^k\bm e_+=(2/5)^k\bm e_+$ (solid symbols) in contrast to the
		idempotent continuum projector $\mathcal P_{32}^k=\mathcal P_{32}$
		(dashed line).}
	\label{fig:projection}
\end{figure}

For rank three, take $a=X_{xyy}$ and $b=X_{xzz}$. With $X_{xxx}=0$, the
$x$ trace is $a+b$, and the vector part in Eq.~\eqref{eq:hist-third}
contributes $(a+b)/5$ to each stored component, giving the decrement
\begin{equation}
\binom{L_a}{L_b}=\omega_{31}\binom{a}{b}
+\frac{\omega_{32}-\omega_{31}}{5}(a+b)\binom{1}{1}.
\label{eq:coll-pair}
\end{equation}
The difference $a-b$ and $xyz$ are traceless, whereas the sum retains
only $2/5$ of the unit trace eigenvalue (figure~\ref{fig:projection}).
The resulting rates and multiplicities are
\begin{align}
s_{3a}&=\omega_{31} &&(4),\nonumber\\
s_{3b}&=(3\omega_{31}+2\omega_{32})/5 &&(3).
\label{eq:coll-3}
\end{align}
The four-dimensional sector combines two cubic representations whose
common rate is a restriction inherited from the chosen continuum model.

We tested this restriction in an orthonormal basis of the ten symmetric
third-order components, where each Cartesian entry carries the square
root of its permutation multiplicity. Let $D(R)$ act on all three
indices and take $L=\omega_{31}\mathcal P_{31}+\omega_{32}\mathcal P_{32}$
with $(\omega_{31},\omega_{32})=(1/2,1)$. Removing $xxx$, $yyy$, and
$zzz$ gives $S_3=J_rLE$ and $C(R)=J_rD(R)E$. Across all 48 signed
permutations, $C$ preserves the tensor norm and $CS_3-S_3C$ vanishes to
machine precision. For non-cubic rotations of $45^\circ$ and $30^\circ$
about $z$, and $\pi/7$ about $[123]$, the Frobenius norms of this
commutator were $0.3000$, $0.2598$, and $0.2318$, respectively, whereas
the full commutator $DL-LD$ remained below $3.2\times10^{-16}$ in the
same norm throughout. For these three rotations, $C$ acts as a strict
contraction and $C(R^{-1})C(R)\ne I$, because the initial restriction
discards components needed to invert the rotation. These defects
quantify the symmetry-breaking effect of zero extension and restriction
on a local decrement.

At rank four, let $Q=X_{iijj}$ and $R_{ij}=X_{ijkk}-\delta_{ij}Q/3$,
with repeated indices summed. The two trace parts
\citep{Spencer1970,Jerphagnon1978} are
\begin{equation}
\mathcal P_{42}X=\tfrac17\sum_{6}\delta R,\qquad
\mathcal P_{43}X=\tfrac{Q}{15}\sum_{3}\delta\delta ,
\end{equation}
where the sums run over all distinct index placements, and the remainder
is traceless. For $(a_1,a_2,a_3)=(X_{xxyy},X_{xxzz},X_{yyzz})$, set
$s=\sum_i a_i$ and $d_i=a_i-s/3$. Zero extension gives $Q=2s$ and
$R_{xx}+R_{yy}=2a_1+a_2+a_3-4s/3=d_1$, so the two trace contributions to
$a_1$ are $d_1/7$ and $2s/15$, while for $X_{xxyz}$ they are
$X_{xxyz}/7$ and zero. Cyclic permutation yields
\begin{align}
L_j&=s_{4a}d_j+s_{4b}s/3,\quad j=1,2,3,\\
s_{4a}&=(6\omega_{41}+\omega_{42})/7\quad (5),\nonumber\\
s_{4b}&=(3\omega_{41}+2\omega_{43})/5\quad (1).
\label{eq:coll-4}
\end{align}
The five modes comprise the two independent differences and the three
entries of type $xxyz$. Because shifting the three parent rates by any
multiple of $(2,-12,-3)$ leaves both retained rates unchanged,
recovering three parent relaxation times from measurements of these two
decays is underdetermined, even with exact data.

\citet{LiShanShear} also compare a zero fourth-order target with a
target proportional to the symmetrized product of the stress deviator
and the identity. The latter exploits the repeated angular degree two in
Eq.~\eqref{eq:hist-example} and alters the attainable shear error at
fixed viscosity. Bounds obtained for a prescribed target thus depend on
the choice of coupling as well as on the stencil.

\subsection{Cumulants, reflections, and a \texorpdfstring{$45^\circ$}{45-degree} test}

Cascaded collisions \citep{Cascade} and cumulant schemes
\citep{Geier2015,Geier2017,Geier2018Phase} reorganize the local degrees
of freedom. For a normalized distribution with moment-generating
function $F(\bm t)$, rotation replaces $\log F(\bm t)$ by
$\log F(R^{\mathsf T}\bm t)$, so its Taylor coefficients---the
cumulants---transform as symmetric tensors in the complete space;
translation adds a term linear in $\bm t$ and leaves higher cumulants
unchanged. These continuum properties, however, do not determine which
components survive restriction to a lattice.

The coordinate reversals described in terms of chirality by
\citet{Geier2015,Geier2017} provide useful selection rules. Under
independent sign reversals $\epsilon_\alpha$, $C_{pqr}$ acquires a
factor $\epsilon_x^p\epsilon_y^q\epsilon_z^r$. For instance, the parity
of $C_{211}$ admits a contribution from $\partial_y u_z+\partial_z u_y$,
and permutation symmetry relates the corresponding coefficients along
the other axes. Such a test alone, however, cannot fix the ratio between
all diagonal and off-diagonal couplings of complete tensors.

A direct comparison is possible without encountering a pure cubic entry.
Start from a symmetric tensor whose only nonzero entries are the
permutations of $X_{xyz}=a$. After a $45^\circ$ rotation about the $z$
axis, one obtains
\begin{equation}
X'_{xxz}=-a,\qquad X'_{yyz}=a,\qquad X'_{xyz}=0 .
\end{equation}
A homogeneous diagonal rule on these modes commutes with this rotation
only if the rate of the difference equals that of $xyz$. In the notation
of \citet{Geier2015,Geier2017} for the third-order rules, this test
compares $\omega_4$ with $\omega_5$. For a unit tensor ($a=1/\sqrt{6}$),
the norm of the discrepancy between the two orderings of rotation and
relaxation is exactly $|\omega_4-\omega_5|$. With the difference mode
relaxed at $1/2$, the discrepancy vanishes when the $xyz$ rate is $1/2$
and equals $1/2$ when that rate is unity. Notably, this zero residual
for a specific input coexists with the operator commutator of Frobenius
norm $0.3000$ found above. Fourth-order diffusion optimization
\citep{Geier2017} can employ unequal rates to compensate errors of the
full update; testing a local tensor rule and fitting a hydrodynamic
branch thus answer distinct questions.

\subsection{Regularization and the metric of a discrete basis}

Projection regularization filters incoming departures
\citep{Latt2006a,Mattila2017,Filtered}, whereas recursive regularization
constructs higher coefficients from lower ones
\citep{Malaspinas2015,Coreixas2017,Li2026RLB_REVIEW}. In the isothermal
stress-based recursion, the leading nonequilibrium third-order
coefficient is
\begin{equation}
T_{abc}=u_a A_{bc}+u_b A_{ca}+u_c A_{ab}.
\label{eq:coll-rr}
\end{equation}
This covariant closure on complete tensors assumes a particular
near-hydrodynamic distribution. Retaining additional independent incoming
moments, as in the MRT regularized approach applied to overset grids
\citep{Shi2026Overset}, alters the permitted kinetic transients, while
suppressing nonequilibrium central coefficients of high degree can still
leave nonzero laboratory-frame contributions through
Eq.~\eqref{eq:coll-rr} and its higher-order counterparts
\citep{DeRosisLuo2019}.

A useful example of a different role for the same sum and difference
comes from the hybrid recursive regularized BGK model on D3Q19
\citep{Jacob}. Taking $h_1=c_x(c_y^2-\cs^2)$ and
$h_2=c_x(c_z^2-\cs^2)$, the weighted inner product yields
\begin{equation}
G_{ab}=\sum_i w_i h_a(\bm c_i)h_b(\bm c_i),\qquad
G=\cs^6\begin{pmatrix}2&-1\\-1&2\end{pmatrix},
\label{eq:coll-gram}
\end{equation}
where the negative off-diagonal entry follows from $c_xc_yc_z=0$ on
every link. The squared norms of $h_1+h_2$ and $h_1-h_2$ are $2\cs^6$
and $6\cs^6$, and their reciprocals in the equilibrium and
nonequilibrium reconstructions simply invert the metric of this basis.
Yet the BGK collision still has a single relaxation time; interpreting
these two normalization factors as the two rates in Eq.~\eqref{eq:coll-3}
would conflate reconstruction with relaxation.

The inverse of the preceding $45^\circ$ rotation maps a representable
difference into the missing $xyz$ component. Equation~\eqref{eq:coll-rr}
realizes this configuration with a velocity along $z$ and opposite
normal stresses in the $xy$ plane, in which case the entire third-order
signal disappears under projection. Although this concerns a single
moment sector, its impact on the flow depends on the magnitude of that
sector, on streaming, and, in a hybrid method, on the spatial difference
scheme used to estimate the stress.
\section{Rotational properties of the hydrodynamic equations and waves}
\label{sec:hydro}

\subsection{What an isotropic equivalent equation guarantees}

An acoustic pulse can remain circular while propagating at the wrong
speed; conversely, a scheme calibrated against a plane wave along a
lattice axis can reproduce the correct speed in that direction while
distorting a circular pulse. These two observations separate the
magnitude of a discretization error from its angular variation. Early
spectral studies of lattice Boltzmann evolution characterized both the
dispersion and the damping of hydrodynamic modes as functions of the
wave vector \citep{HydLuo2000,HydMarie2009}. A complementary approach
eliminates the nonconserved moments order by order and examines the
resulting differential operators acting on the conserved
fields \citep{HydHoldych2004,HydDubois2009,HydAugier2012,HydAugier2013,HydAugier2014}.

Consider linear perturbations $W=(\delta\rho,\delta\bm j)$ about an
isothermal fluid at rest, and write the Fourier representation of the
equivalent evolution as $\partial_t\widehat W=G(\bm k)\widehat W$. Let
$G_m$ denote the term homogeneous of degree $m$ in $\bm k$ at fixed
lattice speed. For $D(R)=\operatorname{diag}(1,R)$, isotropy through
derivative order $p$ requires
\begin{equation}
G_m(R\bm k)=D(R)G_m(\bm k)D(R)^{-1},
\quad 1\le m\le p .
\label{eq:hyd-symbol}
\end{equation}
In a reflection-symmetric medium, the corresponding isotropic symbol
takes the form
\begin{equation}
G_{\mathrm{iso}}(\bm k)=
\begin{pmatrix}
A & \mathrm{i}B\bm k^{\mathsf T}\\
\mathrm{i}C\bm k & D_0\mathsf I+E\bm k\bm k^{\mathsf T}
\end{pmatrix},
\label{eq:hyd-block}
\end{equation}
where the five scalar functions depend only on $|\bm k|^2$ and are
truncated to a consistent order in $|\bm k|$, with conservation
requiring $A(0)=D_0(0)=0$. To see the origin of this structure, fix
$\bm k$ and apply rotations or reflections in the transverse subspace:
the only invariant polar vector points along $\bm k$, and the transverse
block must act identically on all transverse polarizations. Reflection
symmetry further excludes a term proportional to
$\bm k\times\delta\bm j$ in three dimensions---an assumption that
becomes relevant when the physical model itself exhibits handedness.

In real space, Eq.~\eqref{eq:hyd-block} admits both $\nabla^2\bm j$ and
$\nabla\nabla\cdot\bm j$ at second order, and both $\nabla^4\bm j$ and
$\nabla^2\nabla\nabla\cdot\bm j$ at fourth order, each with a
direction-independent coefficient. A nonzero isotropic $\nabla^4\bm j$
term alters shear decay equally at every orientation, and eliminating it
requires an additional condition. \citet{HydDubois2011} made this
distinction explicit by separately fitting isotropic and accurate shear
and acoustic dispersion relations.

The resulting parameter restrictions depend on which equations are
constrained. \citet{HydAugier2012,HydAugier2013} imposed the rotation
condition on all coefficient tensors of linear acoustic schemes. For
their D2Q9 family, Proposition~9 of \citet{HydAugier2013} establishes
isotropy conditions through fourth order and proves the incompatibility
of the fifth-order conditions. This result applies to the specified
linear moments and equilibria, leaving open the behavior of a selected
wave branch or of an algorithm incorporating additional derivatives. In
a subsequent comparison, \citet{HydAugier2014} provide fourth-order
isotropic parameter sets for D2Q13 and D3Q27 alongside two third-order
constructions for D3Q19. In their fourth-order D3Q19 solution, the
energy and one normal-stress relaxation parameter coincide, coupling the
shear and bulk viscosities. Even on D3Q27, the family in their
Eqs.~(69)--(72) requires $1<\sigma_4/\sigma_5<9/4$ for positivity of the
indicated relaxation parameters, with $\sigma_j=1/s_j-1/2$ in their
moment numbering. That interval is specific to this construction, and
positivity alone says little about the stability of modes near the grid
cutoff.

\subsection{A shear wave distinguishing fourth-rank and fourth-order isotropy}

For a spatially uniform reference state, let $J$ be the Jacobian of the
local map from incoming to outgoing populations. With collision followed
by streaming, a plane wave has the amplification matrix
\begin{align}
M(\bm k)&=\operatorname{diag}_i
\left[\exp(-\mathrm{i}\bm k\cdot\bm c_i\Delta t)\right]J ,
\label{eq:hyd-matrix}\\
z_j(\bm k)&=\log\lambda_j[M(\bm k)]/\Delta t ,
\end{align}
where the logarithm is continued smoothly from the hydrodynamic
eigenvalues at zero wave number. Its real part gives the signed growth
rate, while $-\operatorname{Im}z_j$ gives the frequency under the
convention $\exp(\mathrm{i}\bm k\cdot\bm x-\mathrm{i}\omega t)$. At
rest, the leading shear and sound branches are $-\nu k^2$ and
$\pm\mathrm{i}c_s k-\Gamma k^2$, respectively, where $k=|\bm k|$ and
$\Gamma$ is the sound attenuation coefficient. Both $z_j$ and the
polarization of the associated eigenvector matter; comparing eigenvalues
alone discards information about the coupling of the conserved fields in
Eq.~\eqref{eq:hyd-symbol}.

A short calculation illustrates how fourth-rank isotropy of the velocity
moments can coexist with anisotropic fourth derivatives. Consider the
standard D2Q9 lattice at rest in lattice units with unit BGK relaxation
rate, so that each collision produces the linearized equilibrium
$\delta f_i^*=w_i(\delta\rho+3\bm c_i\cdot\delta\bm j)$. Take a
dimensionless wave number $\kappa=k\Delta x$ at angle $\theta$ to the
$x$ axis, with propagation and transverse unit vectors
$\bm n=(\cos\theta,\sin\theta)$ and $\bm t=(-\sin\theta,\cos\theta)$.
Along an axis or a diagonal, reflection across the propagation direction
isolates the transverse mode exactly, and summing its streamed momentum
gives
\begin{align}
\lambda_s(\kappa,0)&=(2+\cos\kappa)/3,\nonumber\\
\lambda_s(\kappa,\pi/4)&=[1+2\cos(\kappa/\sqrt{2})]/3 .
\label{eq:hyd-unit-shear}
\end{align}
Along an axis, only the four diagonal velocities carry transverse
momentum with nonzero phase. Along a diagonal, the parallel diagonal
velocities carry zero transverse momentum and the perpendicular ones
have zero phase, so the axial velocities provide the entire phase
dependence.

At a general angle, the transverse entry of the conserved amplification
matrix is
\begin{equation}
3\sum_i w_i(\bm t\cdot\bm c_i)^2
\exp(-\mathrm{i}\kappa\bm n\cdot\bm c_i).
\end{equation}
Through fourth degree in $\kappa$, this entry yields the shear
eigenvalue: by fourth-rank isotropy and parity, transverse coupling to
longitudinal momentum starts at degree four and to density at degree
five, so their feedback through the sound branches---separated by
$O(\kappa)$---enters only at higher order. Because the fourth-degree
term samples a rank-six contraction, direct evaluation gives
\begin{align}
\sum_i w_i(\bm t\cdot\bm c_i)^2(\bm n\cdot\bm c_i)^4
&=\frac{1}{9}-\frac{\sin^2(2\theta)}{18},\\
-\log\lambda_s
&=\frac{\kappa^2}{6}
+\frac{\kappa^4}{144}\sin^2(2\theta)+O(\kappa^6).
\label{eq:hyd-unit-angular}
\end{align}
The long-wave shear viscosity inferred at any orientation tends to
$1/6$, whereas its leading error vanishes along an axis and reaches
$\kappa^2/144$ along a diagonal. Taking the logarithm is essential here,
since the coefficient of $\kappa^4$ in the amplification factor itself
includes the second Taylor term of ordinary viscous decay.

\begin{figure}[!tbp]
	\centering
	\includegraphics[width=\linewidth]{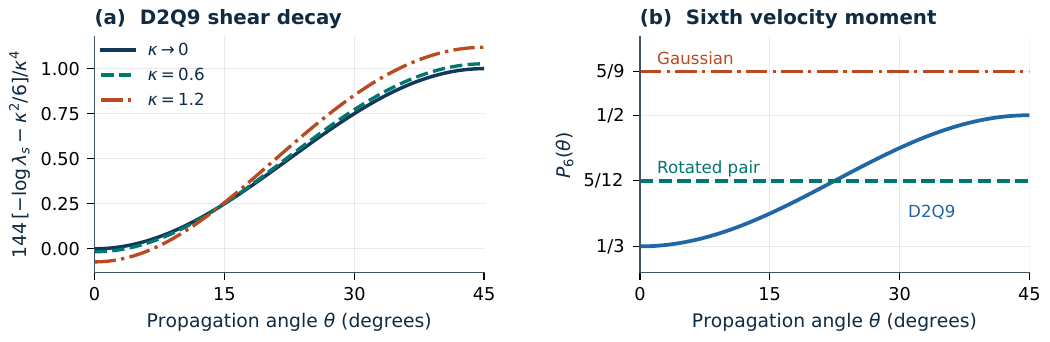}
	\caption{Two angular tests on D2Q9. (a) Excess shear decay at unit
		relaxation; the limiting curve is $\sin^2(2\theta)$ from
		Eq.~\eqref{eq:hyd-unit-angular}, and the finite-$\kappa$ curves use the
		hydrodynamic eigenvalue of Eq.~\eqref{eq:hyd-matrix}. (b) The
		contraction in Eq.~\eqref{eq:vel-d2q9}, its equal-weight average with a
		copy rotated through $45^\circ$, and the Gaussian value at the same
		sound speed. Panel~(b) compares quadrature rules only.}
	\label{fig:twod}
\end{figure}

Figure~\ref{fig:twod}(a) shows the shear eigenvalue evaluated at 121
equally spaced angles between $0$ and $\pi/4$. Along the diagonal, the
scaled excess decay $144(-\log\lambda_s-\kappa^2/6)/\kappa^4$ increases
from its long-wave limit of unity to $1.027$ at $\kappa=0.6$ and $1.119$
at $\kappa=1.2$. Along the axis it becomes negative, confirming that the
cancellation holds only through fourth order. In the separate quadrature
test of figure~\ref{fig:twod}(b), the rotated pair eliminates the
angular harmonic at every sampled angle while retaining the common error
$5/12-5/9=-5/36$.

This example also highlights a limitation of calibrating only the
long-wave viscosity. \citet{HydWissocq2020} found that regularization
can damp kinetic modes while leaving strongly direction-dependent
dissipation of under-resolved physical waves. In a recent two-rate
regularization, \citet{HydSantos2026} obtained a transverse
fourth-derivative coefficient affine in the complementary kinetic
relaxation time at fixed viscosity. Together, these results explain why
attenuation should be examined as a function of both angle and wave
number, especially when a stability gain is attributed to modifying
kinetic relaxation.

\subsection{Advection and nonlinear tests}

In the presence of a uniform background velocity $\bm U$, rotational
covariance compares $(\bm k,\bm U)$ with $(R\bm k,R\bm U)$, since
rotating only the wave alters the physical Doppler shift
$\bm k\cdot\bm U$. A separate Galilean test varies $\bm U$ and subtracts
this shift before comparing frequencies. A phase defect proportional to
$(\bm k\cdot\bm U)k^2$ passes the simultaneous rotation test yet varies
with the boost, whereas one proportional to
$\sum_\alpha U_\alpha k_\alpha^3$ can fail both. Thus, a phase error may
persist even when a rest-frame shear test exhibits isotropic damping.

\citet{HydAdvection2024} analyzed the odd spatial derivatives
responsible for advection errors in scalar transport and athermal fluid
models. Their periodic D2Q13 shear experiment uses two integer wave
vectors, $(13,0)$ and $(5,12)$, of identical norm, with the mean
velocity aligned with each wave vector; for the reported parameters, the
measured relative advection speeds are $0.9915$ and $0.9959$,
respectively. This design avoids interpolation while holding the
wavelength fixed, and it can be repeated at twice the wave number to
expose the dispersion of the directional error.

A nonlinear counterpart is the obliquely propagating vortex dipole of
\citet{HydDipole}. At Reynolds number 2500, several D2Q9 calculations
tracked integral diagnostics reasonably well while lagging in vortex
position; the closest agreement with the reference trajectories required
modifying both the energy-flux equilibrium and the free relaxation
parameters. Comparing enstrophy histories alone would miss this phase
defect. Even a successful trajectory test constrains only the specific
flow and velocity range sampled, so a general covariance claim still
requires simultaneous rotation and boost tests.

\subsection{Revising the interpretation of D3Q19}

The three-dimensional literature offers an instructive revision of how
an observed directional error is explained. Following evidence from rod
arrays \citep{HydMayer2006}, \citet{HydWhite2011} examined an
axisymmetric nozzle with a sudden expansion. At Reynolds numbers of 250
and above, D3Q15 and D3Q19 exhibited different downstream patterns in
different lattice planes, a discrepancy absent at Reynolds number 50 and
in their D3Q27 calculations; they accordingly attributed the error to
sparsely populated lattice planes. \citet{HydKang2013} subsequently
compared long-time statistics in a turbulent pipe and in a square duct
before and after a $45^\circ$ rotation, finding that the D3Q27
implementation preserved the expected symmetries more faithfully in
those tests.

\citet{HydSilva2014} traced directional errors in conventional reduced
models to nonlinear terms in the discrete momentum balance. In a weakly
rotating duct, small errors in transverse forcing can compete with the
physical secondary circulation. \citet{HydKuwata2015} extended this
analysis to Reynolds-averaged truncation terms in cylindrical
coordinates and found circumferential modulation involving Reynolds
stresses even for D3Q27, albeit with much smaller amplitudes in their
comparison. Hence, the absence of an observable secondary flow in a
single laminar test provides limited assurance for a turbulent flow.

A decisive control experiment holds the velocity stencil fixed.
\citet{HydBauer2018} modified the D3Q19 equilibrium by matching
additional representable Maxwellian moments through quadratic order in
velocity, and \citet{HydBauer2020} subsequently corrected the earlier
truncation analysis. For a fully developed axial flow
$\bm u=(U(y,z),0,0)$, the transverse part of the nonlinear error vector
in their Eq.~(9), prior to multiplication by the common prefactor of the
momentum equation, reduces to
\begin{equation}
(E_y,E_z)_{\mathrm{19S}}=
-\tfrac12\left(\partial_y\partial_z^2 U^2,\,
\partial_y^2\partial_z U^2\right).
\label{eq:hyd-duct}
\end{equation}
The transverse curl of this vector is generally nonzero, so a pressure
correction alone cannot balance it. In the same calculation, both
entries vanish for the improved D3Q19 equilibrium and for D3Q27, and in
the aligned square duct the authors observed transverse currents reduced
to roundoff for both schemes. This identifies an equilibrium-dependent
mechanism for that artifact. Nonetheless, D3Q19 still satisfies
$c_{ix}c_{iy}c_{iz}=0$ for every discrete velocity, precluding
independent control of the corresponding mixed moment in a more general
flow.

This distinction has practical consequences for curved and moving
boundaries. \citet{HydFruhwirth2026} compared a pipe and three stirred
tanks and found that the effect of changing the velocity stencil
depended on whether nearby surfaces were planar or stair-stepped. A
systematic diagnostic sequence therefore modifies the equilibrium on a
fixed stencil first, then changes the stencil under identical physical
conditions, and finally varies the geometric resolution; otherwise, an
observed improvement in wall shear or power input cannot be attributed
uniquely to greater bulk isotropy.
\section{Shear-wave splitting induced by the sixth moment}
\label{sec:bridge}

The pipe and duct flow comparisons in \S\,\ref{sec:hydro} involve
finite velocities, nonlinear equilibria, and boundaries. How much
directional information survives when all three effects are removed?
Here we present a calculation that links the quadrature test of
\S\,\ref{sec:stencils} to the spectral test of \S\,\ref{sec:hydro}.
Holding the collision fixed at complete relaxation to the linearized
isothermal equilibrium isolates the role of the velocity quadrature and
permits a direct comparison with the parameter-dependent wave analyses
of \citet{HydLuo2000}, \citet{HydDubois2011}, and \citet{LiShanShear}.

\subsection{The spherical Hessian and the two shear polarizations}

We use the standard weights in table~\ref{tab:weights}, with
$\Delta x=\Delta t=1$ and $\cs^2=1/3$. Let $\bm n$ be a unit wave
normal, $\kappa$ the wave number, and $\bm e_1,\bm e_2$ any orthonormal
basis perpendicular to $\bm n$. For the two shear modes, the relevant
real symmetric matrix is
\begin{equation}
H_{ab}(\bm n)=\sum_i w_i
(\bm e_a\cdot\bm c_i)(\bm e_b\cdot\bm c_i)
(\bm n\cdot\bm c_i)^4 .
\label{eq:wave-H}
\end{equation}
At unit relaxation rate, the nonzero eigenvalues can be evaluated
directly in the conserved subspace. With
$C_i=(1,\bm c_i^{\mathsf T})^{\mathsf T}$ and
$F_i=(1,3\bm c_i^{\mathsf T})^{\mathsf T}$, the exact matrix advancing
density and momentum is
\begin{equation}
\mathcal A(\kappa,\bm n)=
\sum_i w_i e^{-\ii\kappa\bm n\cdot\bm c_i} C_i F_i^{\mathsf T}.
\label{eq:wave-full}
\end{equation}
\begin{table}
	\centering
	\setlength{\tabcolsep}{10pt}
	\renewcommand{\arraystretch}{1.12}
	\begin{tabular}{lccccc}
		Lattice & $w_0$ & $w_1$ & $w_2$ & $w_3$ & $d$\\ \midrule
		D3Q15 & $2/9$ & $1/9$ & $0$ & $1/72$ & $1/9$\\
		D3Q19 & $1/3$ & $1/18$ & $1/36$ & $0$ & $0$\\
		D3Q27 & $8/27$ & $2/27$ & $1/54$ & $1/216$ & $1/27$\\
	\end{tabular}
	\caption{Weights per discrete velocity for the three-speed cubic
		lattices, where $w_m$ is the weight on $|\bm c|^2=m$ and the last
		column lists $d=\langle c_x^2 c_y^2 c_z^2\rangle$.}
	\label{tab:weights}
\end{table}

The transverse block of $\mathcal A$ is
$I-\kappa^2 I/6+\kappa^4 H/8+O(\kappa^6)$. As in the planar example,
its coupling to the acoustic branches contributes only beyond fourth
order. The leading transverse correction requires degenerate
perturbation theory within the transverse plane. Denoting the
eigenvalues of $H$ by $h_j$, this yields
\begin{align}
-\log\lambda_{s,j}&=\kappa^2/6+B_j\kappa^4+O(\kappa^6),\nonumber\\
B_j&=1/72-h_j/8 ,
\label{eq:wave-decay}
\end{align}
where the common $1/72$ term originates from the logarithm. For general
$\bm n$, a prescribed transverse velocity can excite both eigenmodes,
in which case its contraction with $H$ gives a Rayleigh quotient
governing the initial superposition of the two decaying modes.

For a unit transverse vector $\bm e$, consider the great circle
$\bm n(t)=\bm n\cos t+\bm e\sin t$. Differentiating
Eq.~\eqref{eq:vel-contract} twice yields
\begin{equation}
\left.\frac{\dd^2 P_6(\bm n(t))}{\dd t^2}\right|_0
=30 H(\bm e,\bm e)-6P_6(\bm n),
\label{eq:wave-curve}
\end{equation}
where $H(\bm e,\bm e)$ is the quadratic form in Eq.~\eqref{eq:wave-H}.
The second derivative on the left is the intrinsic spherical Hessian
$\nabla_S^2P_6$ evaluated on $(\bm e,\bm e)$. The term $-6P_6$ arises
because the tangent to the great circle turns as $\bm n(t)$ moves on
the sphere, with $\bm n''(0)=-\bm n$.

This geometry gives a matrix identity for every integer $m\ge2$.
Let $P_T=I-\bm n\bm n^{\mathsf T}$ project onto the tangent plane,
and write $\bm c_{iT}=P_T\bm c_i$. Repeating the differentiation
for $P_m$ and polarizing the resulting quadratic form yields
\begin{align}
\mathsf H_{m-2}
&=\sum_i w_i\bm c_{iT}\bm c_{iT}^{\mathsf T}
(\bm n\cdot\bm c_i)^{m-2}\nonumber\\
&=\frac{\nabla_S^2P_m+mP_mP_T}{m(m-1)} .
\label{eq:wave-hessian}
\end{align}
Here and below, tangent operators are extended by zero in the normal
direction. The components of $\mathsf H_4$ in the transverse basis
are precisely $H_{ab}$ in Eq.~\eqref{eq:wave-H}. Its trace is
$(\Delta_S P_6+12P_6)/30$, where the spherical Laplacian
$\Delta_S$ is the trace of the intrinsic Hessian, which fixes the
mean of the two quartic coefficients in Eq.~\eqref{eq:wave-decay}.

For a tangent operator $D$, define
$\operatorname{dev}_T D=D-\tfrac12(\tr D)P_T$, and let $\mu_1,\mu_2$
be the two eigenvalues of $\nabla_S^2P_6$ on the tangent plane.
In the lattice units and at the unit relaxation rate used here,
the quartic decay matrix $\mathsf B$ satisfies
\begin{align}
\mathsf B&=\tfrac1{72}P_T-\tfrac18\mathsf H_4,\nonumber\\
\operatorname{dev}_T\mathsf B
&=-\tfrac1{240}\operatorname{dev}_T\nabla_S^2P_6,\nonumber\\
|B_1-B_2|&=\frac{|\mu_1-\mu_2|}{240}.
\label{eq:wave-split}
\end{align}
Only the traceless part of the Hessian splits the two decay rates at
this order. For example, a constant $P_6=P$ gives
$\mathsf H_4=(P/5)P_T$ and hence zero splitting for any $P$, while the
common quartic error vanishes only at the Gaussian amplitude $P=5/9$.
Whereas the geometric identity~\eqref{eq:wave-hessian} holds for any
velocity rule, the dynamical relation~\eqref{eq:wave-split} relies on
complete relaxation to the linearized isothermal equilibrium at rest;
other collision rates can propagate kinetic moments across time steps
and alter the quartic decay matrix.

\subsection{Three contractions and two cubic harmonics}

Under cubic symmetry, the independent rank-six entries are
$a=\langle c_x^6\rangle$, $b=\langle c_x^4c_y^2\rangle$, and $d$ from
table~\ref{tab:weights}. Reflection symmetry ensures that the two
polarizations for a face diagonal---one lying in the face and the other
normal to it---are eigenvectors of $H$. Evaluating Eq.~\eqref{eq:wave-H}
gives
\begin{align}
H_{[100],[010]}&=b,\nonumber\\
H_{[110],[1\bar{1}0]}&=(a-b)/4,\nonumber\\
H_{[110],[001]}&=(b+3d)/2 ,
\label{eq:wave-cubic}
\end{align}
where the subscripts denote normalized propagation and polarization
directions. Equality of all three entries requires $a=5b$ and $b=3d$,
which is also sufficient, as these ratios reconstruct the fully
isotropic sixth-rank tensor. Thus, the two directions and three tests
in Eq.~\eqref{eq:wave-cubic} determine the isotropy of this
coefficient under the stated hypotheses.

The same two conditions have a direct interpretation in terms of the
spherical harmonics of \S\S\,\ref{sec:history} and~\ref{sec:stencils}.
On the unit sphere, a sixth-degree cubic invariant has the form
\begin{align}
P_6&=A_0+A_4Y_4+A_6Y_6,\nonumber\\
Y_4&=\sum_\alpha n_\alpha^4-\frac35,\nonumber\\
Y_6&=\sum_\alpha n_\alpha^6-\frac{15}{11}
\sum_\alpha n_\alpha^4+\frac{30}{77}.
\label{eq:wave-harmonics}
\end{align}
Here $Y_4$ and $Y_6$ are unnormalized cubic harmonics satisfying
$\Delta_S Y_\ell=-\ell(\ell+1)Y_\ell$. By orthogonality,
$A_\ell=\langle P_6Y_\ell\rangle_\Omega/
\langle Y_\ell^2\rangle_\Omega$ for $\ell=4,6$, where
$\langle\cdot\rangle_\Omega$ denotes the uniform spherical average,
and the remaining coefficient $A_0$ is the spherical mean. The
conditions $a=5b$ and $b=3d$ set both angular coefficients to zero,
while matching the Gaussian requires the separate amplitude condition
$A_0=5/9$.

For all three rules, $a=1/3$ and $b=1/9$ because $c_\alpha^3=c_\alpha$.
Expanding the sixth power gives
\begin{align}
P_6(\bm n)={}&\frac{5}{9}-\frac{2}{9}\sum_\alpha n_\alpha^6
\nonumber\\
&+90(d-1/27)n_x^2 n_y^2 n_z^2 .
\label{eq:wave-inv}
\end{align}
Every cross-section in a coordinate plane therefore yields the same
$P_6(\bm n)$ for all three stencils. For
$\bm n=(\cos\theta,\sin\theta,0)$, however, the curvature normal to the
plane still samples the last term, giving
\begin{align}
144B_{\parallel}&=\sin^2(2\theta),\nonumber\\
144B_{\perp}&=(1-27d)\sin^2(2\theta).
\label{eq:wave-planar}
\end{align}
Consequently, a test confined to in-plane velocities finds identical
fourth-order errors, whereas a normal polarization distinguishes all
three stencils.

\begin{table}
	\centering
	\setlength{\tabcolsep}{10pt}
	\renewcommand{\arraystretch}{1.12}
	\begin{tabular}{lcccc}
		Normal & Quantity & D3Q15 & D3Q19 & D3Q27\\ \midrule
		$[100]$ & $P_6$ & $1/3$ & $1/3$ & $1/3$\\
		& $144B$ & $0$ & $0$ & $0$\\
		$[110]$ & $P_6$ & $1/2$ & $1/2$ & $1/2$\\
		& $144B_{\parallel}$ & $1$ & $1$ & $1$\\
		& $144B_{\perp}$ & $-2$ & $1$ & $0$\\
		$[111]$ & $P_6$ & $7/9$ & $11/27$ & $43/81$\\
		& $144B$ & $4/3$ & $0$ & $4/9$\\
	\end{tabular}
	\caption{Exact contractions and decay errors from
		Eqs.~\eqref{eq:wave-H}--\eqref{eq:wave-decay}. At $[110]$, the
		polarizations are $[1\bar{1}0]$ and $[001]$, in that order; at $[100]$
		and $[111]$, either transverse direction gives the stated value.}
	\label{tab:wave-errors}
\end{table}

\begin{figure}[!tbp]
	\centering
	\includegraphics[width=\linewidth]{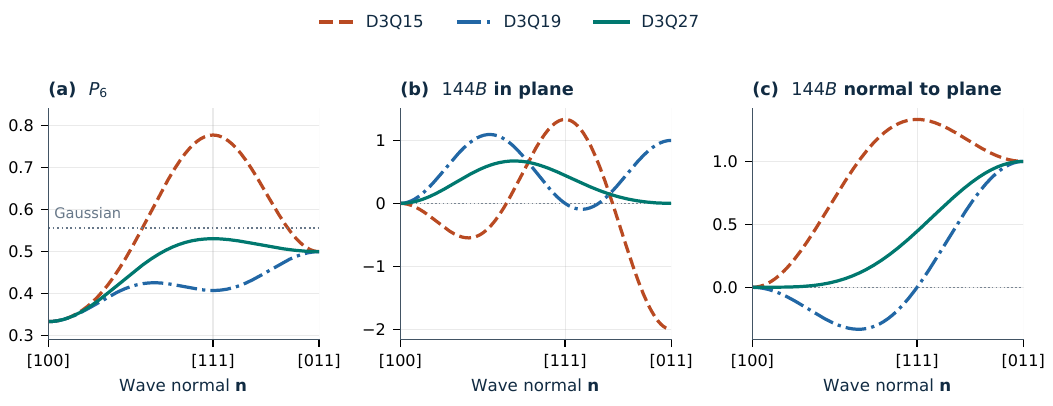}
	\caption{Angular variation along the great circle
		$\bm n=(\cos\alpha,\sin\alpha/\sqrt{2},\sin\alpha/\sqrt{2})$ for
		$0\leq\alpha\leq\pi/2$. (a) Sixth moment. (b) Quartic decay error for
		polarization $\dd\bm n/\dd\alpha$. (c) The same error for polarization
		$(0,1,-1)/\sqrt{2}$. Reflection exchanging $y$ and $z$ separates these
		polarizations. At $[011]$, the plane of this scan differs from the
		coordinate face of propagation, so the polarization in (b) corresponds
		to the perpendicular entry for the equivalent face diagonal in
		table~\ref{tab:wave-errors}.}
	\label{fig:cubic}
\end{figure}

D3Q19 exhibits a particularly instructive cancellation. In a coordinate
plane, the two errors match at every angle through fourth order; at
$[110]$, the exact eigenvalues even coincide for all $\kappa$, both
equaling $[1+2\cos(\kappa/\sqrt{2})]/3$. Yet this common quartic
coefficient still differs from the axial value. On D3Q27, by contrast,
the out-of-plane error at $[110]$ vanishes while the in-plane error
survives. Thus, a ranking based on the splitting between the two
polarizations would favor D3Q19, whereas one based on the error of the
out-of-plane wave would favor D3Q27. For D3Q15, the negative
coefficient indicates reduced attenuation relative to the leading-order
law, although the positive quadratic term still dominates at long
wavelengths.

Figure~\ref{fig:cubic} and table~\ref{tab:wave-errors} report
additional orientations. The symmetry of the body diagonal forces the
two transverse errors to be equal, while their common value depends
strongly on the lattice. To verify the expansion independently, we
diagonalized Eq.~\eqref{eq:wave-full} at 51 equally spaced angles along
the plotted arc for each stencil. The maximum absolute residual of
Eq.~\eqref{eq:wave-decay} over both branches, all angles, and all three
stencils was $2.35\times10^{-7}$, $3.68\times10^{-9}$, and
$5.76\times10^{-11}$ at $\kappa=0.24$, $0.12$, and $0.06$,
respectively; the reduction factors of approximately 64 confirm a
sixth-order remainder. Because these checks concern a fluid at rest
under a prescribed collision, they do not predict the ordering of
errors at other viscosities or in the nonlinear duct problem.

\subsection{Shear splitting over the sphere}
\label{subsec:wave-maps}

The cancellation on D3Q19 in Eq.~\eqref{eq:wave-planar} raises the
question of how large the splitting can become outside a coordinate
plane. We sampled equal solid-angle elements at the midpoints of a
uniform grid in longitude $\phi\in[0,2\pi)$ and $z=n_z\in[-1,1]$, using
\begin{equation}
\bm n=(\sqrt{1-z^2}\cos\phi,\sqrt{1-z^2}\sin\phi,z).
\label{eq:wave-sampling}
\end{equation}
For the weights in table~\ref{tab:weights} and unit relaxation at
rest, we evaluated $|B_1-B_2|$ from the two eigenvalues of
Eq.~\eqref{eq:wave-H}. An independent evaluation using the spherical
Hessian of Eq.~\eqref{eq:wave-inv} agreed to within $2.8\times10^{-17}$,
and the high-symmetry directions in table~\ref{tab:wave-errors} were
verified separately.

\begin{figure}[!tbp]
	\centering
	\includegraphics[width=\linewidth]{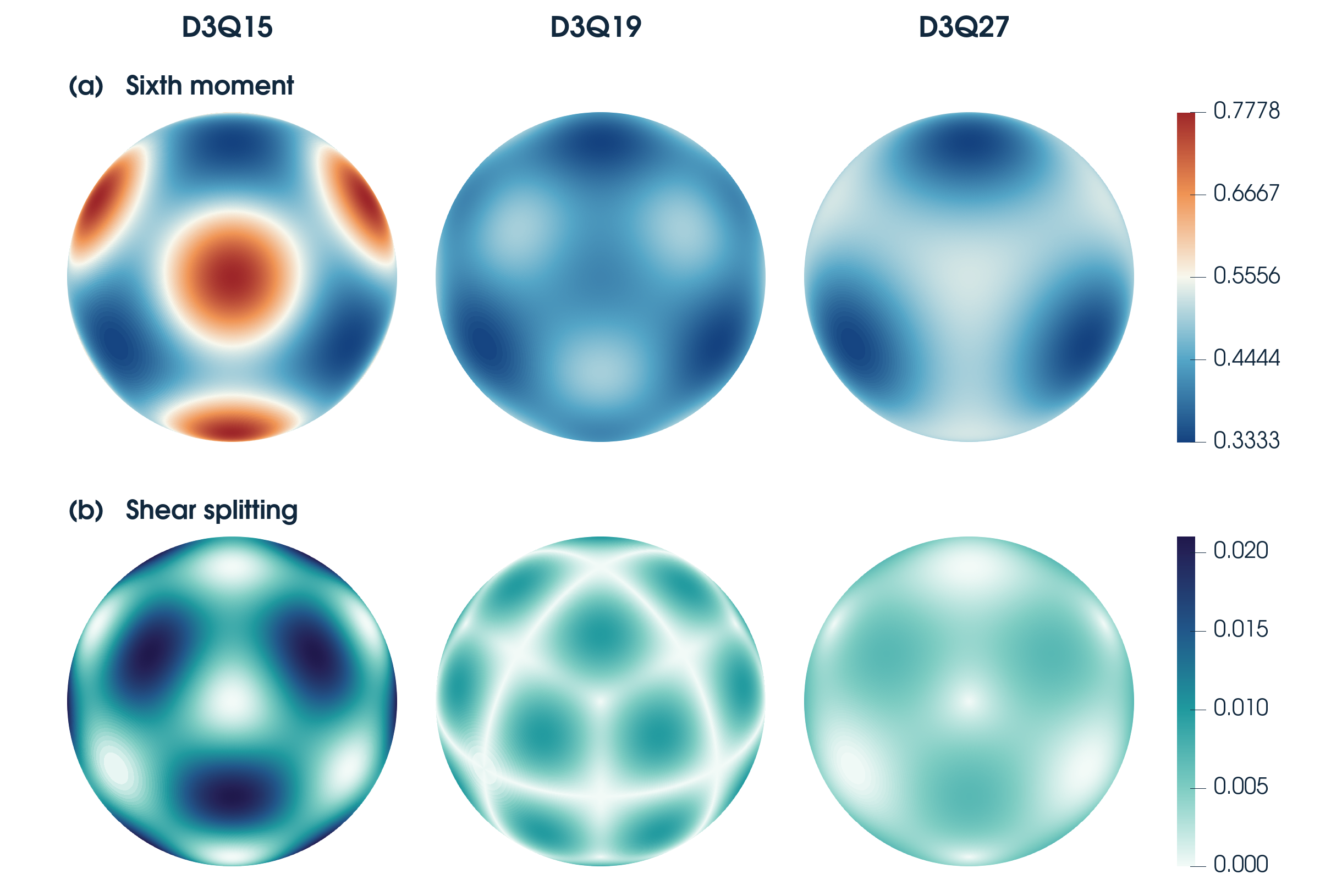}
	\caption{Directional dependence of (a) the longitudinal moment
		$P_6$ and (b) the splitting $|B_1-B_2|$ of the quartic shear
		coefficients. Each sphere shows the $720\times360$ grid viewed
		along $[111]$. The color scale in (a) is centered on the
		Gaussian value $5/9$.}
	\label{fig:wave-sphere}
\end{figure}

Refining the grid from $360\times180$ to $720\times360$ changed the
sampled extrema of $P_6$ by at most $1.24\times10^{-4}$ and those of
$|B_1-B_2|$ by at most $6.7\times10^{-6}$. The largest sampled
splittings on D3Q15, D3Q19, and D3Q27 were $0.020832$, $0.009780$, and
$0.006944$, respectively. D3Q19 thus exhibits a larger peak splitting
than D3Q27 despite exact cancellation in each coordinate plane. At the
center of each sphere in figure~\ref{fig:wave-sphere}, threefold
symmetry enforces equal shear coefficients even though $P_6$ ranges
from $11/27$ to $7/9$ across the three lattices.
\section{What higher-order velocity sets preserve}
\label{sec:multi}

A thermal calculation can recover isotropic stress transport and still
yield a direction-dependent heat flux. To identify the additional
requirement, we first ask which \emph{complete} tensor spaces survive
discretization and then examine the lowest-order moments left
unconstrained. We use D3V$q$ to denote $q$ velocities in three
dimensions, reserving $Q$ for polynomial precision. Because the same
node count appears in the literature with different orbit choices, the
letters A, B, and C below distinguish the specific orbits listed in
table~\ref{tab:multi}.

\subsection{A common normalization and a reproducible set of rules}

For integer links $\bm c_i$, we write $\bm v_i=r\bm c_i$ with
$r=1/\sqrt{\theta_0}$, where $\theta_0$ is the reference variance in
lattice units. Throughout the next three sections,
$\langle g\rangle=\sum_i w_i g(\bm v_i)$ approximates the
unit-variance Gaussian average of \S\,\ref{sec:history}. We define
$X=\bm n\cdot\bm v$, $P_m=\langle X^m\rangle$, and
$M_{abc}=\langle v_x^a v_y^b v_z^c\rangle$. A wave written as
$\exp(-\ii k X)$ therefore has lattice wave number $\kappa=kr$;
evaluating equal values of $\kappa$ on lattices with different
$\theta_0$ would correspond to different thermal streaming distances.

\begin{table}
	\centering
	\setlength{\tabcolsep}{3pt}
	\renewcommand{\arraystretch}{1.12}
	\begin{tabular}{@{}llccccr@{}}
		Rule & Orbit seeds or product & $\theta_0$ & $Q$ & $N_*$ & $d_*$ &
		Computed\,/\,Gaussian\\ \midrule
		D3Q19 & $000\;100\;110$ & $1/3$ & 5 & 2 & 10 & $9\,/\,15$\\
		D3Q27 & $000\;100\;110\;111$ & $1/3$ & 5 & 2 & 10 & $9\,/\,15$\\
		D3V39A & $000\;100\;111\;200\;220\;300$ & $2/3$ & 7 & 3 & 20 & $105.750\,/\,105$\\
		D3V39B & $000\;100\;110\;200\;222\;300$ & $4/9$ & 7 & 3 & 20 & $138.375\,/\,105$\\
		D3V103 & $000\;100\;111\;200\;210\;220\;222\;300\;311\;333$ &
		$\theta_*$ & 9 & 4 & 35 & $914.995\,/\,945$\\
		D3V107A & $000\;100\;110\;111\;200\;210\;220\;222\;300\;311$ &
		$\theta_*$ & 9 & 4 & 35 & $914.995\,/\,945$\\
		D3V107B & $000\;100\;110\;111\;200\;220\;211\;300\;311\;333$ &
		$\theta_*$ & 9 & 4 & 35 & $914.995\,/\,945$\\
		D3V107C & $000\;100\;110\;111\;200\;220\;211\;222\;300\;311$ &
		$\theta_*$ & 9 & 4 & 35 & $914.995\,/\,945$\\
		D3V121 & $000\;100\;111\;210\;220\;300\;320\;222\;311\;333$ &
		$\theta_*$ & 9 & 4 & 35 & $914.995\,/\,945$\\
		D3V343 & $\{0,\pm1,\pm2,\pm3\}^{3}$ &
		$\theta_*$ & 9 & 4 & 35 & $914.995\,/\,945$\\
		D3V343-GH & Zeros of $He_7$ in each dimension &
		--- & 13 & 6 & 84 & $130095\,/\,135135$\\
	\end{tabular}
	\caption{Cubic rules examined in this section. Each seed $abc$ stands
		for all distinct signed permutations of the integer triple $(a,b,c)$,
		and the standardized nodes are obtained by multiplying by $r$. Here
		$\theta_* = 0.697953322019683\ldots$. The column $N_*$ gives the highest
		degree of a complete Hermite space that preserves the Gaussian inner
		product, and $d_*$ is its total dimension, including all lower degrees.
		The last column compares the first inexact axial moment
		$P_{Q+1}([100])$ with its Gaussian target. The rules are drawn from
		earlier work \citep{VelShanYuan,VelShanCartesian,Shan2016Lattices,ThNie,ThLatt},
		whereas the verification checks and letter labels are ours.}
	\label{tab:multi}
\end{table}

Let $O_j$ denote an orbit and $w_j$ its weight \emph{per velocity}. For
$a\ge b\ge c\ge0$ with $2(a+b+c)\le Q$, the entire moment test reduces
to
\begin{align}
\sum_j w_j \sum_{\bm u\in O_j}u_x^{2a}u_y^{2b}u_z^{2c}
&=\theta_0^{a+b+c}G_aG_bG_c,\nonumber\\
G_a&=(2a-1)!!,\quad G_0=1 .
\label{eq:multi-mom}
\end{align}
Coordinate reflections annihilate any monomial that is odd in one or
more components. For example, the successive weights of D3V39A and
D3V39B, in the order listed in table~\ref{tab:multi}, are
\begin{align}
\bm w_A&=\left(\tfrac1{12},\tfrac1{12},\tfrac1{27},
\tfrac2{135},\tfrac1{432},\tfrac1{1620}\right),\nonumber\\
\bm w_B&=\left(\tfrac8{27},\tfrac2{81},\tfrac{32}{729},
\tfrac{16}{3645},\tfrac1{5832},\tfrac2{10935}\right).
\label{eq:multi-39}
\end{align}
Both restore the norm $\langle (v_x^3-3v_x)^2\rangle=6$, which vanishes
on the two standard lattices. More generally, the positive Gaussian Gram
matrix is reproduced on the space of polynomials of degree at most
$N_*=\lfloor Q/2\rfloor$, which has dimension
$d_*=\binom{N_*+3}{3}$. Thus, both the seven traceless and three trace
components of the third Hermite tensor are available. At degree four,
the nine-, five-, and one-component sectors of the next layer also
retain their continuum inner products. This structure allows complete
angular sectors to be relaxed independently, although determining the
physical values of their relaxation rates still requires a kinetic
model; additional sampled polynomials may also remain linearly
independent even after exact orthogonality is lost.

All degree-nine entries in table~\ref{tab:multi} share the
one-dimensional support $0,\pm1,\pm2,\pm3$ before scaling. Every axial
velocity $u$ therefore satisfies $u^2(u^2-1)(u^2-4)(u^2-9)=0$. Taking
its Gaussian average at variance $\theta_0$ and dividing by $3\theta_0$
yields
\begin{equation}
35\theta_0^3-70\theta_0^2+49\theta_0-12=0 ,
\label{eq:multi-theta}
\end{equation}
whose unique real root is $\theta_*$. Each of the five sparse
degree-nine rules comprises ten orbits. Solving Eq.~\eqref{eq:multi-mom}
through rank eight with the axial eighth moment omitted fixes their ten
weights, while Eq.~\eqref{eq:multi-theta} automatically satisfies the
omitted equation.

For D3V343, we used the tensor product of three integer D1V7
rules \citep{Shan2016Lattices,Frapolli2017}. If $b_j$ is the
one-dimensional weight at link $j$, the weight at $(i,j,k)$ is
$b_i b_j b_k$, with $b_{-j}=b_j$. The normalization and the second,
fourth, and sixth moments give, at $\theta_*$,
\[
(b_0,b_1,b_2,b_3)\simeq
(0.476669887,\,0.233914738,\,0.026938189,\,0.000812130).
\]
We retained the unrounded weights. Recovering the one-dimensional
marginal from the 343 nodes and forming its product again reproduced
every weight to within $7\times10^{-18}$.

For all rules in table~\ref{tab:multi}, we checked positivity and
every monomial $g$ of total degree at most $Q$, including odd
powers. The maximum of
$|\langle g\rangle-\langle g\rangle_{\rm G}|/
\max(1,|\langle g\rangle_{\rm G}|)$ was below $1.5\times10^{-15}$.
The independently reconstructed nodes agreed with the archived
nodes in thermal units, and the weights differed by at most
$2.8\times10^{-16}$.

Such an orbit check is particularly useful for D3V121. We adopt
$(3,1,1)$ from Table~I of \citet{ThNie}. Replacing it
with $(3,1,0)$, as printed in Table~1 of \citet{Nie2008Galilean},
preserves the multiplicity of 24 but reduces $M_{200}$ by
$8r^2 w_{311}$, yielding $0.99877546$ with the tabulated weight. This
discrepancy can thus be detected before any collision operator is
implemented.

\subsection{Which errors persist at higher degree?}

Multiplying the axial identity by $u^2$ gives the tenth moment
$M_{10,0,0}=914.99484062\ldots$ for every degree-nine rule in
table~\ref{tab:multi}. For the integer product rule, coordinate
independence makes all other tenth-order monomials exact, giving
\begin{equation}
P_{10}(\bm n)=945+(M_{10,0,0}-945)\sum_\alpha n_\alpha^{10}.
\label{eq:multi-product}
\end{equation}
The deficit along a body diagonal is therefore $1/81$ of that along a
coordinate axis. By contrast, the seven-node Gauss--Hermite rule in each
dimension uses noninteger abscissae and achieves precision
13 \citep{VelShanYuan}. The monic polynomial $He_7$ vanishes at those
nodes, whereas its squared Gaussian norm is $7!$. Subtracting $He_7^2$
from $v_x^{14}$ leaves a lower-degree polynomial that is integrated
exactly, so the corresponding product rule has
$P_{14}=135135-7!\sum_\alpha n_\alpha^{14}$. Raising the precision from
degree nine to thirteen at the same node count carries a cost in spatial
propagation: only the integer product permits exact link streaming. On
these integer nodes, numerical equilibria such as those of
\citet{ThLatt} impose their own moment constraints at finite velocity
and temperature.

A second distinction emerges even within the sparse degree-nine family.
Along the great circle $\bm n(t)=\bm n\cos t+\bm e\sin t$, with
$\bm e\perp\bm n$ and $|\bm e|=1$, differentiation yields
\begin{align}
H_{m-2}&=\langle(\bm e\cdot\bm v)^2X^{m-2}\rangle,\nonumber\\
m(m-1)H_{m-2}&=P_m''(0)+mP_m(\bm n).
\label{eq:multi-hessian}
\end{align}
Here $H_{m-2}$ denotes the quadratic form
$\bm e^{\mathsf T}\mathsf H_{m-2}\bm e$ of
Eq.~\eqref{eq:wave-hessian} in unit-variance variables.
When $\bm n$ lies in the $xy$ plane, reflection across that plane
decouples the $z$ shear polarization. At unit relaxation in the
isothermal model, its exact amplification factor is
$\langle v_z^2\cos(kX)\rangle$, so each even coefficient of order $k^j$
samples rank $j+2$. In this test, rules of degree seven, nine, and
thirteen consequently reproduce the Gaussian shear decay through $k^4$,
$k^6$, and $k^{10}$, respectively.

\begin{figure}[!tbp]
	\centering
	\includegraphics[width=\linewidth]{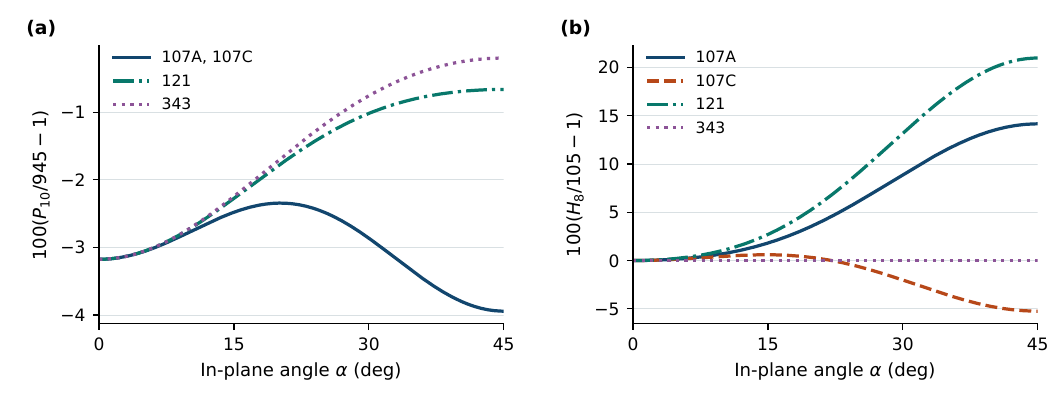}
	\caption{A planar measurement that leaves a transverse error undetected.
		For $\bm n=(\cos\alpha,\sin\alpha,0)$, the two D3V107 rules A and C
		produce identical $P_{10}$ in (a). The shear contraction in (b) uses
		$\bm e=(0,0,1)$ and samples the out-of-plane curvature. Ordinates
		denote signed percentage errors relative to the unit Gaussian. D3V343 is
		the integer product rule, whose $H_8$ is exact throughout this plane.}
	\label{fig:multi}
\end{figure}

To illustrate this, consider the planar marginal obtained by summing
$w_i$ over all $v_{iz}$ at each fixed pair $(v_{ix},v_{iy})$. For the
orbits in table~\ref{tab:multi}, the resulting distributions coincide
on D3V107A and D3V107C; numerically, the largest difference among the
37 marginal weights was $2.8\times10^{-17}$. Cubic symmetry yields the
same agreement in the other two coordinate planes. Thus, even complete
knowledge of the marginal distribution in each coordinate plane leaves
a three-dimensional ambiguity. To see where the full rules differ, we
subtract C from A. Among the independent tenth moments, only $M_{442}$
changes, increasing from $7.14769944$ on C to $11.80175772$ on A. The
multinomial coefficient $10!/(4!4!2!)$ then gives
\begin{equation}
\Delta P_{10}=3150\,\Delta M_{442}\,
n_x^2n_y^2n_z^2\sum_{\alpha<\beta}n_\alpha^2 n_\beta^2 .
\label{eq:multi-difference}
\end{equation}
At $[110]$ this difference vanishes, whereas a tilt toward $[001]$
yields $\Delta H_8=(35/8)\Delta M_{442}$ by
Eq.~\eqref{eq:multi-hessian}. Indeed, $H_8$ equals $119.863$ on A and
$99.501$ on C, straddling the Gaussian value of $105$
(figure~\ref{fig:multi}). Their difference in $-\log\lambda_s$ first
appears at order $k^8$ as $-\Delta H_8 k^8/8!$. The sixth-order
mechanism of \S\,\ref{sec:bridge} therefore persists at higher order
even between two quadratures with identical planar projections.
\section{Rotations in compressible thermal flow}
\label{sec:thermal}

\subsection{Why the heat flux raises the required rank}

Rotating a compressible experiment carries the mean velocity, wave
normal, and temperature gradient to their rotated counterparts. For an
isotropic gas, the nonequilibrium stress and heat flux must then
transform as $R\bm\Pi R^{\mathsf T}$ and $R\bm q$. Even the simplest
Fourier law imposes two checks: at a fixed state, a temperature
gradient along $\bm n$ must yield the same longitudinal conductivity
for all $\bm n$, while the transverse heat flux must vanish. At rest,
cubic symmetry already forces any constant second-rank conductivity
tensor to be isotropic; stronger tests therefore require a moving
state, a finite wave number, or higher spatial derivatives.

Consider a monatomic gas described by a single distribution in a fixed
unit Gaussian basis. Write $a_p^{(m)}$ for its rank-$m$ Hermite
coefficient at Chapman--Enskog order $p$, with $a_0$ denoting the
Maxwellian coefficient. The recurrence for multiplication by $v_j$
gives the first-order, unforced continuous-time BGK result
\citep{VelShanYuan,Nie2008Galilean,Coreixas2017}
\begin{align}
-\frac{a^{(m)}_{1,I}}{\tau}
={}&\partial_{t_0}a^{(m)}_{0,I}
+\partial_j a^{(m+1)}_{0,Ij}\nonumber\\
&+\sum_{s=1}^{m}\partial_{i_s}a^{(m-1)}_{0,I\setminus i_s}.
\label{eq:therm-ce}
\end{align}
Here $I=(i_1,\ldots,i_m)$, $I\setminus i_s$ denotes omission of the
$s$th index, and $\partial_{t_0}$ is the Euler time derivative; each
spatial gradient therefore couples to one rank higher. At first order,
the central energy flux has components
\begin{equation}
q_i^{(1)}=\tfrac12 a^{(3)}_{1,ijj}-u_j\Pi^{(1)}_{ij},
\qquad \Pi^{(1)}_{ij}=a^{(2)}_{1,ij}.
\label{eq:therm-heat}
\end{equation}
The trace of $\bm\Pi^{(1)}$ vanishes by monatomic energy conservation,
and the second term in $q_i^{(1)}$ subtracts the convective transport
of nonequilibrium stress by the mean flow. Because the three components
of the conductive heat flux belong to the vector sector at rank three,
their relaxation time may differ from that of the rank-two deviator
without singling out a preferred axis \citep{Li2021,Shan2021}.

Recovering the full stress at Navier--Stokes order from
Eq.~\eqref{eq:therm-ce} requires the third equilibrium moment, whereas
the corresponding Fourier heat flux requires the fourth. To see what
this extra term contains, let $\vartheta=T/T_0$ and $\chi_T=\vartheta-1$,
with $\bm u$ measured in units of the reference thermal speed. The
Maxwellian gives
\begin{align}
a^{(4)}_{0,ijkl}/\rho={}&u_i u_j u_k u_l+
\chi_T\sum_{6}u_i u_j\delta_{kl}
+\chi_T^2\sum_{3}\delta_{ij}\delta_{kl},\nonumber\\
a^{(4)}_{0,ijll}/\rho={}&u_i u_j u^2+
\chi_T(7u_i u_j+u^2\delta_{ij})
+5\chi_T^2\delta_{ij}.
\label{eq:therm-four}
\end{align}
Here the sums run over all distinct index permutations, and taking the
divergence of the second line supplies part of the trace in
Eq.~\eqref{eq:therm-heat}. Because every term is at least quadratic in
departures from the reference state, a small-amplitude wave about rest
can miss the error incurred by omitting the entire fourth coefficient;
a complementary test at nonzero drift and temperature offset is
therefore essential.

Table~\ref{tab:thermal-hierarchy} summarizes the degree count for the
complete polynomial projection of Eq.~\eqref{eq:vel-degree}.
\begin{table}
	\centering
	\setlength{\tabcolsep}{11pt}
	\renewcommand{\arraystretch}{1.12}
	\begin{tabular}{@{}lccc@{}}
		Target & Highest rank & $N$ & $Q$\\ \midrule
		Euler momentum flux & 2 & 2 & 5\\
		Euler energy flux & 3 & 3 & 7\\
		Navier--Stokes stress & 3 & 3 & 7\\
		Fourier heat flux & 4 & 4 & 9\\
		Burnett stress & 4 & 4 & 9\\
		Burnett heat flux & 5 & 5 & 11\\
	\end{tabular}
	\caption{Sufficient equilibrium degree $N$ and odd quadrature precision
		$Q$ for the full moments of an unforced, fixed-weight BGK expansion.
		Each order of the gradient expansion raises the highest required
		equilibrium rank by one, although a contracted observable or an
		alternative closure may require less.}
	\label{tab:thermal-hierarchy}
\end{table}

The entry for the Burnett heat flux follows from applying the streaming
recurrence twice to a rank-three observable. This hierarchy specifies
only the highest equilibrium input; recovering the exact constitutive
coefficients also requires an appropriate collision spectrum and time
discretization at that order. In particular, degree seven on D3V39
suffices for the full third equilibrium tensor, whereas D3V103, the
three D3V107 rules, D3V121, and integer D3V343 integrate the complete
fourth-order projection. By contrast, any method that solves directly
for selected moments, evolves an auxiliary energy distribution, or
shifts the reference frame must be assessed against its own
constraints \citep{VelPhilippi,ThNie,ThLatt};
table~\ref{tab:thermal-hierarchy} places no universal lower bound on
the population count for such schemes.

\subsection{A finite-temperature test before collision}

Consider the local Maxwellian at unit density with mean velocity
$\bm u=U\bm n$ and temperature ratio $\vartheta$. Let $g_4$ be its
Hermite expansion through rank four divided by the reference Gaussian,
and set $Y=\bm v^2$. For a gradient along $\bm n$, the fourth raw
moment entering the longitudinal energy-flux equation is
$\mathcal R=\langle g_4 YX^2\rangle$. Its continuum value follows by
writing $X=U+\sqrt{\vartheta}\,Z$, where $Z$ is a standard normal
variable; since the transverse kinetic energy is independent of $X$ and
has mean $2\vartheta$, we obtain
\begin{equation}
\mathcal R_{\rm G}=U^4+8\vartheta U^2+5\vartheta^2.
\label{eq:therm-drift}
\end{equation}
This expression is invariant when the mean flow and the contraction
direction rotate together.

For $Q\ge7$, the only possible error comes from multiplying $YX^2$ by
the homogeneous quartic part of $g_4$. Contracting the first line of
Eq.~\eqref{eq:therm-four} with four factors of $\bm v$ and dividing by
$4!$ gives
\begin{align}
\mathcal R-\mathcal R_{\rm G}
={}&\frac{U^4}{24}\big(\langle YX^6\rangle-135\big)\nonumber\\
&+\frac{\chi_T U^2}{4}\big(\langle Y^2X^4\rangle-189\big)\nonumber\\
&+\frac{\chi_T^2}{8}\big(\langle Y^3X^2\rangle-315\big).
\label{eq:therm-drift-error}
\end{align}
By cubic symmetry, the last contraction is independent of direction,
though its amplitude may still be inexact, whereas the first two terms
can vary as the flow rotates. In particular, changing the temperature
offset at fixed speed alters the angular error through the mixed term.

At $U=0.6$ and $\vartheta=1.2$ (Mach number $0.424$), the target
is $10.7856$. Along $[100]$, $[110]$, and $[111]$, respectively, we
obtained $10.77570$, $10.76794$, and $10.66950$ on D3V39A, and
$12.42225$, $13.01811$, and $13.47795$ on D3V39B. Although both rules
integrate the third equilibrium tensor exactly, sampling this
fourth-degree equilibrium exposes the missing eighth-rank integrals
before any spatial differentiation or time integration. Every rule
with $Q\ge9$ in table~\ref{tab:multi} integrates the polynomial in
Eq.~\eqref{eq:therm-drift} exactly for any orientation; on the
three rays, the largest discrepancy for these rules was below
$2.5\times10^{-14}$.

\subsection{An entropy wave as a directional test}

We can isolate the leading directional error in thermal diffusion by
the same method used for shear in \S\,\ref{sec:bridge}. Consider full
relaxation to the linearized local Maxwellian of a monatomic gas at
rest, which conserves energy in addition to mass and momentum. An
orthonormal basis for the five collision invariants is
\begin{align}
\bm p&=(Y/\sqrt{15},\,\bm v^{\mathsf T},\,(Y-5)/\sqrt{10})^{\mathsf T},
\nonumber\\
A(k,\bm n)&=\langle\bm p\bm p^{\mathsf T} e^{-\ii kX}\rangle .
\label{eq:therm-matrix}
\end{align}
The first and last entries are orthogonal combinations of mass and
energy, and the last carries zero pressure perturbation because
$\langle Y(Y-5)\rangle=0$. Along $[100]$, $[110]$, and $[111]$,
symmetry decouples transverse momentum from the three longitudinal
coordinates $P=Y/\sqrt{15}$, $J=X$, and $T=(Y-5)/\sqrt{10}$, where $T$
represents an entropy coordinate.

For $Q\ge7$, expanding this longitudinal block yields
\begin{align}
A_{PP}&=1-7k^2/6+O(k^4),\nonumber\\
A_{JJ}&=1-3k^2/2+O(k^4),\nonumber\\
A_{PJ}&=-\ii\sqrt{5/3}\,k+O(k^3),\nonumber\\
A_{PT}&=-k^2/\sqrt{6}+O(k^4),\nonumber\\
A_{JT}&=\ii k^3/\sqrt{10}+O(k^5),\nonumber\\
A_{TT}&=1-k^2/2+\tfrac{k^4}{240}
\langle(Y-5)^2X^4\rangle+O(k^6).
\label{eq:therm-block}
\end{align}
The thermal eigenvalue $\lambda_T$ also couples to the acoustic modes.
Setting $a=(P,J)$ and eliminating those two coordinates yields
\begin{equation}
\lambda_T=A_{TT}+A_{Ta}(\lambda_T I-A_{aa})^{-1}A_{aT}.
\label{eq:therm-eliminate}
\end{equation}
The determinant in this inverse begins at $5k^2/3$. Substituting
$\lambda_T=1-k^2/2+O(k^4)$ yields a numerator of
$k^6(1/6-1/3)+O(k^8)$, so the acoustic feedback contributes $-k^4/10$.
Taking the logarithm adds $1/8$ to the quartic decay coefficient,
giving
\begin{align}
-\log\lambda_T&=k^2/2+B_T k^4+C_T k^6+O(k^8),\nonumber\\
B_T(\bm n)&=\frac{9}{40}-\frac{\langle(Y-5)^2X^4\rangle}{240}.
\label{eq:therm-decay}
\end{align}
The eighth-rank contraction in $B_T$ has Gaussian value $54$.
On the rays $[100]$, $[110]$, and $[111]$, in that order, the two
degree-seven rules give
\begin{align*}
B_T^{\rm 39A}&=(-1/320,\ 1/128,\ 11/960),\\
B_T^{\rm 39B}&=(-129/640,\ -417/1280,\ -47/128).
\end{align*}
Both rules yield a diffusivity of $1/2$; for D3V39A, even the sign of
the first finite-wave-number correction depends on direction. For the
higher-degree rules, $B_T=0$ on all three rays.

For $Q\ge9$, all terms through rank eight in the acoustic feedback are
exact. At order $k^6$, the feedback involves $A_{PT}$ through $k^4$,
$A_{JT}$ through $k^5$, and lower-order acoustic entries, so the sole
tenth-rank contribution enters directly through $A_{TT}$. With
$\Delta_{\bm n}g=g(\bm n)-g([100])$, this yields
\begin{equation}
\Delta_{\bm n}C_T=
\frac{\langle(Y-5)^2[X^6-v_x^6]\rangle}{7200}.
\label{eq:therm-six}
\end{equation}
The differing orders of the shear and thermal errors have a simple
origin: the two momentum factors in Eq.~\eqref{eq:multi-hessian}
consume two powers of velocity, whereas the two energy factors in
Eq.~\eqref{eq:therm-matrix} consume four. Consequently, the same
tenth-rank defect can produce an angular error two powers of $k$
earlier on the thermal branch.

We checked both coefficients by diagonalizing the longitudinal
block of Eq.~\eqref{eq:therm-matrix} and tracking the real thermal
eigenvalue. Across all nine rules with $Q\ge7$ and all three rays,
the largest absolute remainders beyond the quartic term were
$1.15\times10^{-5}$, $1.84\times10^{-7}$, and $2.89\times10^{-9}$
at $k=0.24$, $0.12$, and $0.06$, respectively. For $Q\ge9$, dividing
the directional decay difference by $k^6$ and extrapolating linearly in
$k^2$ from $k=0.20$ and $0.10$ reproduced Eq.~\eqref{eq:therm-six} to
within $8\times10^{-7}$ in the unscaled coefficient.

\subsection{Separating thermal anisotropy from a common offset}

Subtracting the axial result removes any error common to all
directions. To retain that information, let $C_{T,\rm G}$ denote the
coefficient for continuous Gaussian velocities with the same
linearized equilibrium, time step, and unit relaxation rate.
For $T_6(\bm n)=\langle(Y-5)^2X^6\rangle$, Gaussian integration by
parts gives $\langle Y^{p+1}X^6\rangle_{\rm G}=(9+2p)
\langle Y^p X^6\rangle_{\rm G}$ for $p=0,1$. Since
$\langle X^6\rangle_{\rm G}=15$,
\begin{equation}
T_{6,\rm G}=15(9\cdot11-10\cdot9+25)=510 .
\label{eq:therm-gaussian}
\end{equation}
The $k^6$ term in $A_{TT}$ is $-T_6 k^6/(10\cdot6!)$.
For $Q\ge9$, the acoustic feedback and all lower-order terms in
the logarithm agree with their Gaussian counterparts on the three
longitudinal rays. Hence
\begin{equation}
C_T(\bm n)-C_{T,\rm G}=\frac{T_6(\bm n)-510}{7200}.
\label{eq:therm-offset}
\end{equation}
For D3V107B, all three values of $C_T$ lie about
$4.27\times10^{-3}$ below the Gaussian prediction
(table~\ref{tab:therm-results}), whereas the largest difference between
any two of them is only $3.26\times10^{-5}$. A measurement relative to
the axis thus obscures most of the error.

Why is the variation so small? The radial factor $W_T=(Y-5)^2$
raises the velocity degree to ten while leaving only six powers
of $\bm n$. Define
\begin{align}
a_T&=\langle W_T v_x^6\rangle,\qquad
b_T=\langle W_T v_x^4v_y^2\rangle,\nonumber\\
d_T&=\langle W_T v_x^2v_y^2v_z^2\rangle .
\end{align}
Signed permutations give
\begin{align}
T_6(\bm n)={}&a_T\sum_i n_i^6+
15b_T\sum_{i\ne j} n_i^4 n_j^2\nonumber\\
&+90d_T n_x^2n_y^2n_z^2 .
\label{eq:therm-cubic}
\end{align}
The same argument as in Eq.~\eqref{eq:wave-cubic} gives the two
conditions for isotropy, $a_T=5b_T$ and $b_T=3d_T$. In that case,
$T_6=a_T$ on the unit sphere; correct Gaussian amplitude further
requires $a_T=510$.

Let $t_{hkl}=T_6([hkl])$ with each ray normalized. Then
\begin{align}
t_{100}&=a_T,\qquad 4t_{110}=a_T+15b_T,\nonumber\\
9t_{111}&=a_T+30b_T+30d_T .
\label{eq:therm-rays}
\end{align}
The three rays therefore determine the entire angular polynomial.
Writing $u=\Delta_{[110]}C_T$ and $v=\Delta_{[111]}C_T$, inversion
gives the residuals in units of the decay coefficient,
\begin{align}
r_1\equiv\frac{a_T-5b_T}{7200}&=-\frac{4u}{3},\nonumber\\
r_2\equiv\frac{b_T-3d_T}{7200}&=\frac{32u-27v}{30}.
\label{eq:therm-residuals}
\end{align}

\begin{table}
	\centering
	\setlength{\tabcolsep}{3.3pt}
	\renewcommand{\arraystretch}{1.16}
	\begin{tabular}{@{}lrrrrrrr@{}}
		& \multicolumn{2}{c}{Axial differences}
		& \multicolumn{2}{c}{Isotropy residuals}
		& \multicolumn{3}{c}{Gaussian offsets}\\
		Rule & $u$ & $v$ & $r_1$ & $r_2$ & $[100]$ & $[110]$ & $[111]$\\ \midrule
		D3V103  & 10.69487 & 26.41198 & $-14.25983$ & $-12.36292$ & $-3.859$ & $6.836$ & $22.553$\\
		D3V107A & 4.47356 & 13.83938 & $-5.96475$ & $-7.68364$ & $-4.709$ & $-0.236$ & $9.130$\\
		D3V107B & 0.03256 & 0.01620 & $-0.04341$ & $0.02015$ & $-4.290$ & $-4.257$ & $-4.274$\\
		D3V107C & $-2.79841$ & $-5.55253$ & $3.73121$ & $2.01231$ & $-4.709$ & $-7.508$ & $-10.262$\\
		D3V121  & 10.07243 & 22.88223 & $-13.42990$ & $-9.85008$ & $-3.951$ & $6.122$ & $18.931$\\
		D3V343  & 3.12554 & 3.70434 & $-4.16738$ & 0 & $-4.167$ & $-1.042$ & $-0.463$\\
		D3V343-GH & 0 & 0 & 0 & 0 & 0 & 0 & 0\\
	\end{tabular}
	\caption{Sixth-order thermal decay at unit relaxation for $Q\ge9$.
		All entries are multiplied by $10^3$. The differences $u$ and $v$
		compare $[110]$ and $[111]$ with $[100]$. The residuals in
		Eq.~\eqref{eq:therm-residuals} test the two independent conditions
		for isotropy. The last three columns give $C_T-C_{T,\rm G}$ from
		Eq.~\eqref{eq:therm-offset}. Each column is rounded independently.}
	\label{tab:therm-results}
\end{table}

We evaluated $r_1$ and $r_2$ directly from the archived velocities
and weights, then reconstructed the rules from their orbits and
computed the residuals from the unrounded ray differences. The two
routes agreed to within $3.4\times10^{-16}$ in the unscaled coefficients.
For D3V107B, the residuals are $-4.34\times10^{-5}$ and
$+2.02\times10^{-5}$, both small compared with the axial offset of
$-4.29\times10^{-3}$.

For integer D3V343, coordinate independence provides a useful check.
All mixed tenth moments are exact, so only the pure powers of
$v_\alpha$ in $Y^2X^6$ contribute to the defect. Thus
\[
T_6(\bm n)-510=(M_{10,0,0}-945)\sum_\alpha n_\alpha^6 .
\]
The offsets along $[110]$ and $[111]$ are one quarter and one ninth
of the axial offset. The same axial defect enters $P_{10}$ with
a different angular dependence in Eq.~\eqref{eq:multi-product}.
Here $r_2=0$, whereas $r_1$ equals the axial offset. Only the
Gauss--Hermite product in table~\ref{tab:therm-results} satisfies
both isotropy conditions and attains $a_T=510$.

At fixed nodes and reference variance, these three requirements
are linear in the weights. For each sparse ten-orbit rule,
Eq.~\eqref{eq:multi-mom} already fixes every weight; meeting
additional constraints would require a different choice of orbits
or further free parameters. The sufficiency of three rays here
relies on the polynomial form of $T_6$. At finite $k$, a general
wave direction can also couple the thermal mode to transverse
momenta in Eq.~\eqref{eq:therm-matrix}.

\subsection{From the rest state to a compressible experiment}

\citet{ThLiShan} measured thermal diffusivity as a
function of propagation angle. Their Fig.~4(a)
includes 39- and 121-velocity models and reveals weak angular variation
alongside a systematic offset from the theoretical value. Although
their relaxation parameters and Prandtl number differ from those in
Eq.~\eqref{eq:therm-decay}, the comparison illustrates why both the
mean value and the angular spread matter. \citet{ThNie} also used axial
and diagonal propagation to test the specific heat ratio with internal
degrees of freedom. Sound speed, sound damping, and entropy diffusion
sample different combinations of the kinetic moments.

At finite drift $\bm U$, one should compare $(\bm U,\bm n)$ with
$(R\bm U,R\bm n)$ at fixed Mach number, temperature ratio $\vartheta$,
Prandtl number, and wavelength, subtracting the convective phase
$k\bm U\cdot\bm n$ in thermal units. A complementary scan that varies
$\bm U$ at fixed relative wave geometry tests Galilean invariance. For
instance, relaxing laboratory-frame third moments independently of the
stress can introduce spurious velocity dependence when the Prandtl
number differs from unity \citep{ThChen}, with Eq.~\eqref{eq:therm-heat}
identifying the coupled term. Thermal regularization must likewise
retain the conductive contribution when reconstructing the third moment
from lower moments \citep{Coreixas2017}, and an external force
introduces an additional third-moment contribution to the heat
flux \citep{LiShan2023Force}.

Nonlinear stability limits address a separate question. \citet{VelWilde}
compared D3Q103 with a 107-velocity construction proposed by
\citet{ThSurmas} (which employs longer links than the three D3V107 rules
in table~\ref{tab:multi}) in compressible Taylor--Green flow; however,
stability in a single orientation cannot establish rotational covariance.
For a compressible vortex, a direct covariance test rotates the vortex
and background flow together, rotates the computed velocity field back,
and evaluates the residual temperature, pressure, and kinetic-energy
fields. For a planar shock, one should additionally resolve the heat
flux and normal stress profiles across the layer, as these observables
become especially sensitive to the collision spectrum when the local
gradient length approaches the mean free path.
\section{Rotational accuracy at finite Knudsen number}
\label{sec:rarefied}

\subsection{Streaming connects successive angular sectors}

In the hydrodynamic limit, the leading response is governed by a few
transport coefficients. At finite Knudsen number, however, the
distribution function itself carries directional information over an
appreciable fraction of the experimental length scale. For a linear
perturbation with wave vector $\bm K=K\bm n$, let $\tau_c$ be a
reference collision time and set $\eta=K\sqrt{\theta_0}\tau_c$. The
precise conversion to $\mathrm{Kn}$ depends on the chosen definitions
of mean free path and characteristic length. In collision-time units,
the Fourier generator is
\begin{equation}
\mathcal G_{\bm n}=\tau_c\mathcal L-\ii\eta X .
\label{eq:rare-generator}
\end{equation}
For an isotropic reference gas, the continuum identity
$\mathcal G_{R\bm n}=U_R\mathcal G_{\bm n}U_R^{-1}$ implies invariance
of the entire density response under rotation of the wave vector, while
still allowing strong dependence on frequency, wavelength, and the
molecular interaction law.

To see why the rotational test becomes more demanding, let
$D=(z-\tau_c\mathcal L)^{-1}$ with $\Re z>0$. The formal expansion of
the resolvent begins as
\begin{equation}
(z-\mathcal G_{\bm n})^{-1}
= D-\ii\eta DXD-\eta^2 DXDXD+\cdots .
\label{eq:rare-resolvent}
\end{equation}
Each factor of $X$ couples angular sector $\ell$ to $\ell\pm1$, while
each $D$ acts on their radial components. A disturbance initially in
the scalar sector can thus reach angular rank $j$ after $j$ streaming
steps and return to the density after another $j$. Whereas small $\eta$
suppresses these higher-rank paths, an $\eta$ of order unity
invalidates truncations justified solely by viscosity or thermal
conductivity. Equation~\eqref{eq:rare-resolvent} serves purely as a
rank-counting argument, and the conclusion holds independently of
convergence at arbitrary $\eta$.

These two mechanisms motivate independent convergence tests in
spontaneous Rayleigh--Brillouin scattering. First, one can hold the
collision model fixed while increasing velocity-space precision, as in
the discretization study of \citet{VelShi}. Second,
one can fix the velocity representation while varying the spectrum of
higher collision modes, following \citet{ShiShan2021}. For
a rotational test, each scan should be repeated at fixed $\eta$ under
rotations of $\bm K$, comparing the position and width of each
Brillouin peak and the central Rayleigh line separately. At stronger
rarefaction, where the peaks merge, one should compare the entire
normalized spectrum $S_{\bm n}(\omega)$, for example via
\begin{equation}
E_{\rm rot}^2=
\frac{\sum_j p_j\int |S_{\bm n_j}-\bar S|^2\dd\omega}
{\int|\bar S|^2\dd\omega},\quad
\bar S=\sum_j p_j S_{\bm n_j},
\label{eq:rare-spectrum}
\end{equation}
with positive normalized angular weights $p_j$. The mean spectrum
$\bar S$ must also be compared separately against a converged kinetic
reference for the same collision law, since a small $E_{\rm rot}$ does
not rule out a uniform bias shared across all directions.

Direct evidence for angular sensitivity already exists in transient
shear. \citet{ThZhang} compared axial and diagonal
waves at $\mathrm{Kn}=0.2$ on D2Q9 and D2Q21 (the latter associated
with a projection of the 39-velocity rule). Although their
regularization reduced the directional discrepancy, the regularized
nine-speed response still exhibited oscillations. A distinct
sensitivity appears in the shock calculations of \citet{Yan2024SMRT},
where the treatment of fourth-order relaxation alters the fourth-order
moment profile. A rotational extension of that experiment would compare
profiles as functions of signed distance along the rotated shock normal,
including both normal and tangential projections in the local shock
frame, since the thermodynamic jump alone places little constraint on
the kinetic structure inside the layer.

\subsection{A finite-collision-frequency comparison}

To compare the five velocity families between the long-wave and
free-streaming limits, we evaluate a scalar response at a fixed Laplace
frequency. Measuring time in units of $\tau_c$ and initializing a unit
density wave in continuous-time linearized BGK, we write $h$ for the
perturbation divided by the reference Maxwellian and define the
orthonormal invariants
$\bm b=(1,\bm v^{\mathsf T},(Y-3)/\sqrt{6})^{\mathsf T}$. Then
\begin{align}
\partial_t h+(1+\ii\eta X)h&=\bm b^{\mathsf T}\langle\bm b h\rangle,
\quad h(0)=1,\nonumber\\
F(\eta,\bm n)&=\int_0^\infty e^{-t}\langle h(t)\rangle\,\dd t,
\label{eq:rare-bgk}
\end{align}
so $F$ probes the density signal over roughly one collision time.
Integrating the first line with the same exponential weight yields
$(2+\ii\eta X)\widehat h=1+\bm b^{\mathsf T}\bm u$, where
$\bm u=\langle\bm b\widehat h\rangle$ and $\widehat h$ is the Laplace
transform at $z=1$. Letting $\bm e_\rho$ denote the first coordinate
vector, this reduces to a five-dimensional linear solve,
\begin{align}
B&=\left\langle\frac{\bm b\bm b^{\mathsf T}}{2+\ii\eta X}\right\rangle,
\nonumber\\
F&=\bm e_\rho^{\mathsf T}(I-B)^{-1}B\bm e_\rho .
\label{eq:rare-solve}
\end{align}
By inversion symmetry, the density response is real, and at $\eta=0$
one recovers $B=I/2$ and $F=1$. The rational denominator makes clear
why matching moments through any fixed polynomial degree provides only
limited control at finite $\eta$.

\begin{figure}[!tbp]
	\centering
	\includegraphics[width=\linewidth]{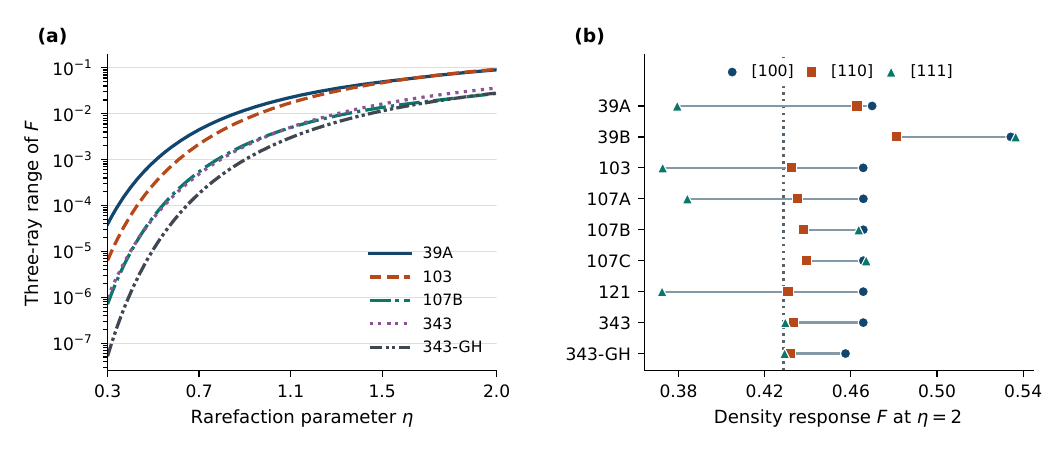}
	\caption{Directional variation of a density perturbation at finite
		collision frequency, computed from Eq.~\eqref{eq:rare-solve}.
		(a) Peak-to-peak spread (maximum minus minimum) of $F$ across the three
		indicated rays, shown on a logarithmic scale. (b) Individual values at
		$\eta=2$ for all nine multispeed rules. The dotted vertical line marks
		the continuous-velocity BGK solution. Each horizontal segment spans
		the three sampled values, so its length bounds the full directional
		range from below.}
	\label{fig:rare-bgk}
\end{figure}

For the continuum reference, we integrate out the two transverse
Gaussian components analytically. At fixed $X$, the energy coordinate
has conditional mean $(X^2-1)/\sqrt6$ and variance $2/3$. The
longitudinal block of $B$ is therefore obtained by forming the outer
product of $(1,X,(X^2-1)/\sqrt6)$, adding $2/3$ to its final diagonal
entry, dividing by $2+\ii\eta X$, and integrating against the
one-dimensional Gaussian. Increasing the Gauss--Legendre order on
$[-12,12]$ from 256 to 512 changed $F_{\rm G}$ by at most
$1.34\times10^{-15}$ over the sampled interval. We retained the
full double-precision result at order 512 in all comparisons.

At $\eta=2$, the continuous-velocity solution gives
$F_{\rm G}=0.4286984902181\ldots$. On the three symmetry rays
$[100]$, $[110]$, and $[111]$ in figure~\ref{fig:rare-bgk}, D3V103
yields $0.46575$, $0.43245$, and $0.37266$, respectively.
Their arithmetic mean lies close to the reference despite a range
of $0.09309$. D3V107B has a smaller range of $0.02775$, yet all
three values exceed the reference. D3V343-GH exhibits a comparable
range of $0.02825$ and comes within $0.0006$ of the reference along
the body diagonal. These results concern a single scalar response of
linearized BGK in continuous space and time.

\subsection{Angular variation and mean bias at finite rarefaction}
\label{sec:rare-scan}

The three symmetry rays determine $T_6$ in Eq.~\eqref{eq:therm-cubic}
because cubic symmetry leaves three independent coefficients.
By contrast, the rational dependence on direction in
Eq.~\eqref{eq:rare-solve} allows extrema between these rays. On D3V107B
at $\eta=2$, the direction $(5,3,0)/\sqrt{34}$ gives
$F(2,[530])=0.43553144$, below the three-ray minimum
$F(2,[110])=0.43803387$. Together with $F(2,[100])=0.46577992$, this
raises the sampled range---a lower bound on the full directional
range---from $0.02775$ to approximately $0.03025$.

We evaluated Eq.~\eqref{eq:rare-solve} by pairing opposite velocities
and eliminating the three odd momentum components. At $\eta=2$,
independent complex solves of the full five-dimensional system
agreed to within $1.12\times10^{-15}$ on all four rays for all nine rules.
We then sampled the five sparse degree-nine rules at
$\eta=0.30,0.31,\ldots,2.00$ with $z=1$. Since
$F(\eta,-\bm n)=F(\eta,\bm n)$, one hemisphere suffices for a
spherical average. For $j=0,\ldots,N-1$, we used
\begin{align}
\mu_j&=(j+1/2)/N,\qquad s_j=\sqrt{1-\mu_j^2},\nonumber\\
\varphi_j&=j\pi(3-\sqrt{5}),\nonumber\\
\bm n_j&=(s_j\cos\varphi_j,s_j\sin\varphi_j,\mu_j).
\label{eq:rare-directions}
\end{align}
Uniform midpoint spacing in $\mu=\cos\theta$ and the golden-angle
azimuthal increment give equal quadrature weights $1/N$ for the
normalized measure $\dd\mu\,\dd\varphi/(2\pi)$. The four ray tests
were separate from this sample.

\begin{figure}[!tbp]
	\centering
	\includegraphics[width=\linewidth]{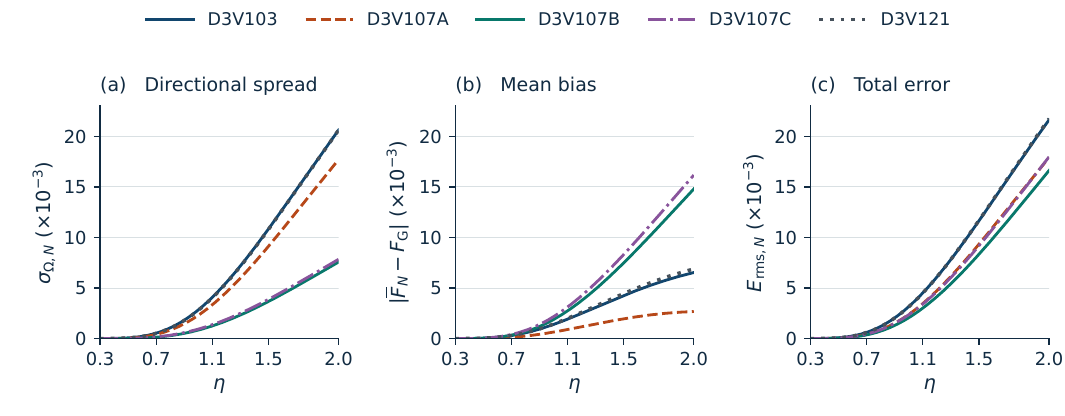}
	\caption{Density response at $z=1$ for five sparse degree-nine
		rules with $N=32000$ directions from Eq.~\eqref{eq:rare-directions}.
		(a) Directional standard deviation $\sigma_{\Omega,N}$.
		(b) Absolute mean bias $|\bar F_N-F_{\rm G}|$.
		(c) Root-mean-square error $E_{{\rm rms},N}$ relative to the
		continuous-velocity BGK solution.}
	\label{fig:rare-statistics}
\end{figure}

With $F_j=F(\eta,\bm n_j)$, Eq.~\eqref{eq:test-error} gives
\begin{align}
\bar F_N&=N^{-1}\sum_j F_j,\nonumber\\
\sigma_{\Omega,N}^2&=N^{-1}\sum_j(F_j-\bar F_N)^2,\nonumber\\
E_{{\rm rms},N}^2&=N^{-1}\sum_j(F_j-F_{\rm G})^2\nonumber\\
&=\sigma_{\Omega,N}^2+(\bar F_N-F_{\rm G})^2 .
\label{eq:rare-rms}
\end{align}
As a consistency check, the largest absolute residual in
Eq.~\eqref{eq:rare-rms} was $7.4\times10^{-18}$ when we computed
the mean-square error and the variance by separate sums.
We evaluated the three quantities in figure~\ref{fig:rare-statistics}
at $N=8000$, $16000$, and $32000$, then repeated each calculation
after rotating the directions by $\pi/7$ about $[123]$. Over all rules
and sampled $\eta$, doubling $N$ from $16000$ to $32000$ changed the
standard deviation, absolute bias, and rms error by at most
$(5.11,3.66,4.65)\times10^{-7}$, respectively, across both alignments.
At $N=32000$, the corresponding maximum changes under rotation were
$(7.76,5.69,6.48)\times10^{-7}$.

\begin{table}
	\centering
	\setlength{\tabcolsep}{8pt}
	\renewcommand{\arraystretch}{1.12}
	\begin{tabular}{@{}lrrrr@{}}
		Rule & $\bar F_N$ & $\sigma_{\Omega,N}$ & $\bar F_N-F_{\rm G}$ & $E_{{\rm rms},N}$\\ \midrule
		D3V103  & 0.422167 & 0.020610 & $-0.006532$ & 0.021620\\
		D3V107A & 0.426019 & 0.017693 & $-0.002679$ & 0.017895\\
		D3V107B & 0.443490 & 0.007569 & $+0.014791$ & 0.016615\\
		D3V107C & 0.444862 & 0.007841 & $+0.016164$ & 0.017965\\
		D3V121  & 0.421816 & 0.020603 & $-0.006882$ & 0.021722\\
	\end{tabular}
	\caption{Spherical estimates at $\eta=2$ and $z=1$ using the
		unrotated $N=32000$ sample. The signed bias measures the
		displacement of the angular mean from $F_{\rm G}$.}
	\label{tab:rare-statistics}
\end{table}

On the unrotated $N=32000$ sample, D3V107B had a smaller directional
standard deviation and a smaller rms error than D3V103 at all 171
sampled values of $\eta$.
At the 146 points from $0.55$ to $2.00$, however, D3V107B also had a
larger absolute bias; its reduction in angular variance outweighed the
increase in squared bias in Eq.~\eqref{eq:rare-rms}. At $\eta=2$, the
arithmetic mean over the three rays gives a bias of $+0.02713$ for
D3V107B, nearly twice the spherical estimate of $+0.01479$ in
table~\ref{tab:rare-statistics}. The three-ray mean assigns equal
weight to three special orientations regardless of the solid angle
occupied by nearby responses.

\subsection{A bulk test with collisions switched off}

A limiting test removes all adjustable relaxation rates. Initializing a
Maxwellian density modulation and letting it stream freely for a time
$t$ gives, in terms of $s=Kt\sqrt{\theta_0}$, the normalized density
amplitude
\begin{align}
D_{\bm n}(s)&=\langle\cos(sX)\rangle
=\sum_{m=0}^{\infty}\frac{(-1)^m s^{2m}}{(2m)!}P_{2m}(\bm n),
\nonumber\\
D_{\rm G}(s)&=\exp(-s^2/2).
\label{eq:rare-stream}
\end{align}
This continuous-space calculation on discrete velocities involves
neither interpolation nor boundaries. Because a degree-nine rule
matches the Gaussian through $s^8$, the initial departure is governed
by the same $P_{10}$ measured in figure~\ref{fig:multi}. At larger $s$,
the projected discrete velocity frequencies themselves become
observable.

\begin{figure}[!tbp]
	\centering
	\includegraphics[width=\linewidth]{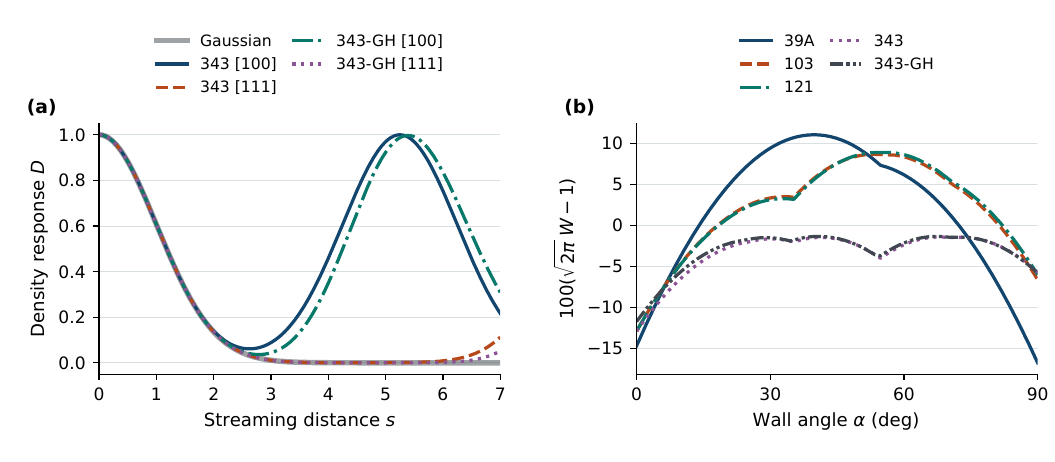}
	\caption{(a) Free streaming. The density amplitude in
		Eq.~\eqref{eq:rare-stream} depends on cancellation of the phases
		$s\bm n\cdot\bm v_i$ along $[100]$ and $[111]$. The integer
		343-point product recovers unit amplitude on the axis at $s=2\pi/r$,
		whereas the continuous Gaussian decays monotonically.
		(b) Incident wall flux. The signed percentage error
		$100(W/W_{\rm G}-1)$ in Eq.~\eqref{eq:rare-wall} is shown as
		the normal rotates from $[100]$ to $[011]$. Changes in slope
		occur when weighted velocities cross the grazing plane.
		The accompanying data resolve the closely spaced curves for
		D3V103 and D3V121, as well as for the two 343-point products.}
	\label{fig:rare}
\end{figure}

For an integer rule, all axial phases become multiples of $2\pi$ at
$s=2\pi/r$, causing the density to return to its initial value. On
D3V343, the first return along $[111]$ occurs a factor of $\sqrt3$
later than the axial return. At the sampled distance $s=5.25$,
the respective amplitudes along $[100]$ and $[111]$ were $0.99999968$
and $8.11\times10^{-4}$, compared with $1.03\times10^{-6}$ for
continuous velocities. Even D3V343-GH reached $0.98718$ along the
axis at that distance (figure~\ref{fig:rare}$(a)$). The noninteger
abscissae preclude a common integer period but still allow a close
alignment of the phases carrying most of the weight. Recall
that $s$ measures elapsed streaming in a collisionless problem and
cannot be identified with $\mathrm{Kn}$ in a collisional experiment.

\subsection{A wall selects half of velocity space}

A plane wall probes yet another velocity-space property. Let $\bm n_w$
be a wall normal and $\bm e$ a unit tangent. When the incident
Maxwellian is perturbed by a small tangential drift $U\bm e$, the
derivative of the incoming tangential momentum flux with respect to $U$
at rest (at unit density and in thermal units) is
\begin{align}
W(\bm n_w,\bm e)
&=\sum_{\bm v_i\cdot\bm n_w<0}w_i
|\bm v_i\cdot\bm n_w|(\bm v_i\cdot\bm e)^2\nonumber\\
&=\tfrac12\langle|\bm v\cdot\bm n_w|(\bm v\cdot\bm e)^2\rangle ,
\label{eq:rare-wall}
\end{align}
where the second equality follows from inversion symmetry. In the
continuum, the independent normal and tangential Gaussians give
$W_{\rm G}=1/\sqrt{2\pi}$. For an axis-aligned wall and a product rule,
the tangential second moment is exact, so the entire error originates
from $\langle|v_x|\rangle$. The nonanalytic absolute value explains why
a full-space polynomial degree provides no exactness guarantee for this
observable.

In figure~\ref{fig:rare}$(b)$, we take
$\bm n_w=(\cos\alpha,\sin\alpha/\sqrt{2},\sin\alpha/\sqrt{2})$ and
$\bm e=(0,1,-1)/\sqrt{2}$. At $\alpha=0$, the shared marginal and mixed
moments through degree eight enforce the same $-12.92\%$ error across
all six integer degree-nine rules; specifically, the four shell sums of
$w_i v_{iy}^2$ grouped by $|v_{ix}|$ are uniquely fixed by
$\langle v_x^{2j}v_y^2\rangle$ for $j=0,1,2,3$. The corresponding
D3V343-GH error is $-11.75\%$. Along $[111]$, the errors for D3V103 and
D3V121 reach $+8.63\%$ and $+8.89\%$, whereas integer D3V343 gives
$-4.03\%$. Whenever $\bm v_i\cdot\bm n_w$ changes sign for a discrete
velocity during rotation, the curve exhibits a change in slope provided
its tangential weight is nonzero. No discretization of the wall
position enters these values.

The coefficient $W$ characterizes only one incident flux, whereas a
slip length also depends on the outgoing distribution, surface
accommodation, and the Knudsen layer. \citet{ThFeuchter} compared wall
moments and pressure-driven flow for D3Q121 and other quadratures. Their
107-velocity rule with a selected exact wall moment has degree seven
and is distinct from the degree-nine rules examined here; they also
found that improving the mass-flow minimum and predicting slip impose
different requirements. Half-range quadratures \citep{VelHalf} and
explicit wall-moment constraints \citep{VelIlyin} address the velocity
split for a specified normal. For a curved or inclined wall, one must
also examine how a local normal basis couples to the bulk discrete
velocities. A systematic protocol is to rotate the incident
distribution and wall together in velocity space, then introduce the
scattering law, and only afterward add spatial reconstruction. This
sequence separates the velocity-space error in
figure~\ref{fig:rare}$(b)$ from the boundary-placement effects considered
next.
\section{Forcing, interfaces, walls, and material axes}
\label{sec:applications}

\subsection{Uniform motion and external forcing}

An isotropic stress relaxation can coexist with a viscosity that depends
on the velocity of the observer. For a three-speed lattice, the diagonal
raw third moment is constrained to be $j_x=\rho u_x$ in lattice units,
whereas the corresponding Maxwellian moment is
$\rho u_x^3+3\rho\cs^2u_x$. At $\cs^2=1/3$, the missing term is
precisely $\rho u_x^3$. Because the vector of componentwise cubes
transforms differently from $|\bm u|^2\bm u$, a boost error often
depends on direction as well \citep{Hazi,Nie2008Galilean,Prasianakis2009}.

Several remedies target different terms of the momentum equation.
\citet{Dellar2014} used the freedom in the off-diagonal moments
together with a velocity-dependent relaxation of the diagonal stresses;
related analyses treat preconditioning \citep{Cubic}, extended
equilibria \citep{Saadat2021}, and unequal grid
spacings \citep{Yahia2021}. Corrections to the equivalent stress can
remain effective even while the exact alias $c_x^3=c_x$ persists. A
useful test reports both the rest viscosity and its change upon a boost
along an axis, a face diagonal, and an oblique direction, since equal
changes under all rotations still leave a possible frame-dependent bias.

A force introduces a new polar vector. If $\Phi_i$ is the source term,
its zeroth, first, and second moments enter different balance equations.
In a continuous isothermal convention, integrating
$-\bm a\cdot\nabla_{\bm c} f$ yields zero mass source, momentum source
$\bm F=\rho\bm a$, and raw second-moment source
$\bm u\bm F^{\mathsf T}+\bm F\bm u^{\mathsf T}$. A discrete
implementation must specify both its time centering and the velocity
used in the equilibrium; for example, in the familiar
transformed-population convention, the physical momentum includes
$\Delta t\,\bm F/2$ \citep{Guo2002}. For thermal and spectral models,
higher source moments and the relaxation of the corresponding sectors
enter together \citep{LiShan2023Force,Li2024}. A rotation test must
therefore transform the acceleration and apply identical definitions of
the physical fields in each run.

\subsection{Spatial derivatives and interfacial stress}

The same tensor identities used to construct velocity quadratures also
generate useful spatial differences \citep{Thampi,MattilaFD,FDopt2,OptFD}.
For a smooth scalar on a mesh of spacing $h$, consider
\begin{equation}
G_\alpha\phi=\frac{1}{h\cs^2}\sum_i w_i c_{i\alpha}
\phi(\bm x+h\bm c_i).
\end{equation}
With inversion symmetry and Gaussian second and fourth moments, Taylor
expansion gives
\begin{align}
G_\alpha\phi={}&\partial_\alpha\phi
+\frac{h^2\cs^2}{2}\partial_\alpha\nabla^2\phi \nonumber\\
&+\frac{h^4}{120\cs^2}M^{(6)}_{\alpha bcdef}
\partial_b\partial_c\partial_d\partial_e\partial_f\phi
+O(h^6).
\label{eq:app-grad}
\end{align}
Consider a planar interface with $\phi(\bm x)=\Phi(s)$,
$s=\bm n\cdot\bm x$, and unit normal $\bm n$. The first two terms
in Eq.~\eqref{eq:app-grad} give
$\bm n[\Phi'+h^2\cs^2\Phi^{(3)}/2]$. Projecting with
$P_T=I-\bm n\bm n^{\mathsf T}$ removes both. For the homogeneous
extension of $P_6$ in Eq.~\eqref{eq:vel-contract},
\begin{align}
\nabla_S P_6(\bm n)
&=P_T\nabla_{\bm n}P_6(\bm n)\nonumber\\
&=6P_T\sum_iw_i\bm c_i(\bm n\cdot\bm c_i)^5 .
\label{eq:app-surface}
\end{align}
Consequently, the spurious tangential gradient is
\begin{equation}
P_T\bm G\phi
=\frac{h^4}{720\cs^2}\nabla_S P_6(\bm n)\,\Phi^{(5)}(s)
+O(h^6).
\label{eq:app-tangent}
\end{equation}
The denominator combines the Taylor factorial $5!$ with the six
equivalent indices of the moment. Here $w_i$, $\bm c_i$, and the
second-moment normalization $\cs^2$ belong to the derivative stencil.
For a link force, one must use its own weights and normalization.
The comparison with shear concerns the same polynomial only when
the two sixth moments coincide.

The value, gradient, and Hessian of $P_6$ answer different questions.
At $[110]$, exchange of $x$ and $y$ and reflection of $z$ force
both components of the angular gradient to vanish, while still allowing
different principal curvatures. With the D3Q27 weights, the leading
tangential term in Eq.~\eqref{eq:app-tangent} vanishes there, whereas
Eq.~\eqref{eq:wave-planar} predicts distinct quartic shear errors
at unit relaxation. A planar test along this direction can
therefore conceal a polarization error.

We tested Eq.~\eqref{eq:app-tangent} at the center of the prescribed
profile $\Phi(s)=\tanh(s/\xi)$, evaluating each link directly with
the weights in table~\ref{tab:weights}. We rotated the normal from
$[100]$ to $[110]$ in $5^\circ$ steps and included $[221]$ and
$[632]$ outside that plane. In units with $\xi=1$,
$\Phi^{(5)}(0)=16$ and $\cs^2=1/3$, so the predicted limit of
$h^{-4}P_T\bm G\phi$ is $\nabla_S P_6/15$.

\begin{figure}[!tbp]
	\centering
	\includegraphics[width=\linewidth]{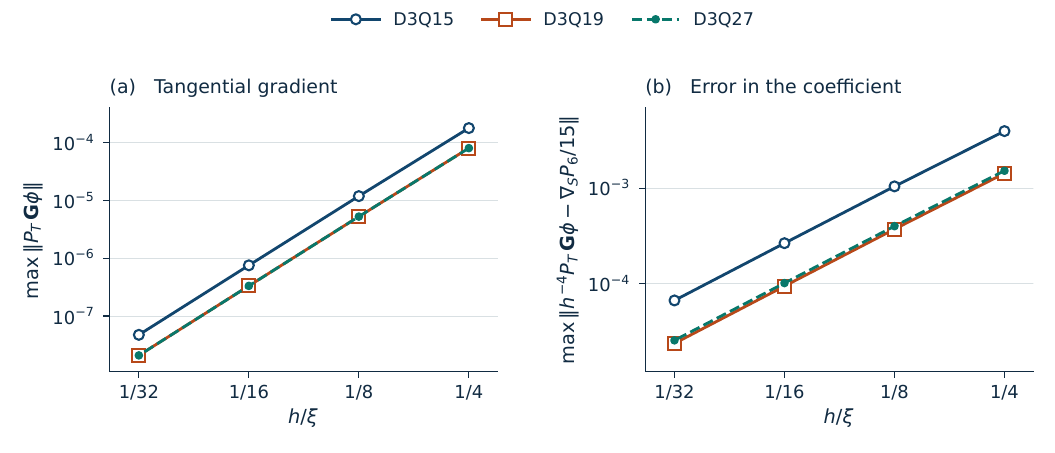}
	\caption{Planar profile test for $h/\xi=1/4,1/8,1/16,1/32$.
		(a) Maximum tangential gradient over the twelve normals.
		The D3Q19 and D3Q27 curves overlap. (b) Maximum absolute
		error in the leading coefficient, excluding the symmetry
		zeros at $[100]$ and $[110]$.}
	\label{fig:interface-convergence}
\end{figure}

Between the two finest grids, the observed orders across the three
stencils were $3.994$--$3.996$ for the tangential gradient and
$1.995$--$1.996$ for the error in its scaled coefficient
(figure~\ref{fig:interface-convergence}). At the two symmetry
zeros, the scaled residual stayed below $1.3\times10^{-11}$.
The fourth-order signal therefore follows the angular gradient
of the sixth moment. This test isolates the derivative stencil
on a fixed profile; predicting a residual velocity also requires
the force and stress balance in the coupled flow.

By comparison, a centered difference along a single coordinate gives
$D_\alpha=\partial_\alpha+h^2\partial_\alpha^3/6+O(h^4)$ without
summation. Consider the hybrid stress construction of \citet{Jacob}
at constant viscosity. For divergence-free motion, the divergence of the
extra symmetric derivative term contains $\sum_\alpha\partial_\alpha^4\bm u$,
whose normalized Fourier symbol is
\begin{equation}
\eta(\bm n)=n_x^4+n_y^4+n_z^4 .
\label{eq:app-eta}
\end{equation}
The axial, face-diagonal, and body-diagonal values are $1$, $1/2$, and
$1/3$, whereas a biharmonic term would give unity throughout. This
calculation isolates the derivative used in one stress estimate;
measuring the overall damping also requires the kinetic part and the
hybridization weight.

In pseudopotential models \citep{ShanChen}, a nonlocal force typically
consists of a scalar factor at $\bm x$ multiplying a weighted link sum
of a neighboring scalar, where the weights and even the velocities can
differ from those used to stream populations. \citet{ShanSpur}
connected insufficient isotropy of this sum to parasitic motion near a
curved interface, and increasing its angular order by adding interaction
ranges \citep{Sbragaglia} can reduce such currents. Comparisons of force
stencils and collisions \citep{Restrepo,Loffredo}, together with recent
sixth- and eighth-order force designs \citep{ZhangForce}, establish the
interaction rule as an independent component of a multiphase model.

However, the formal rank of that stencil alone can give a misleading
prediction for three reasons.

\emph{The update changes the force.} \citet{HuangWu}
identified both an isotropic contribution and a direction-dependent one
at third order in a Chapman--Enskog analysis of an MRT pseudopotential
model. Because parameters in the collision and equilibrium affect the
recovered force, matching a set of link moments constrains only the
nominal input to that calculation.

\emph{The link stress has its own symmetry.} Counting the links that
transfer momentum across a surface defines a discrete pressure
tensor \citep{ShanPressure}, and in a multirange model the geometry of
those crossings matters. \citet{Lulli} showed that
improving the isotropy of the force expansion can still leave
anisotropic terms in the pressure tensor; their comparisons of stencils
with different pressure isotropy demonstrate why the residual
circulation can change even when a scalar equation of state is held
fixed.

\emph{Mechanical balance is a separate condition.} \citet{Peng}
identified a residual imbalance that can persist even after increasing
force isotropy, and \citet{GuoWB} constructed a well-balanced two-phase
update admitting a discrete equilibrium with uniform chemical potential
and zero velocity. Hydrostatic balance tests whether two discretized
terms cancel on a specified profile, whereas rotational covariance
tests how each residual transforms when that profile is rotated;
notably, a nonzero radial residual can pass the second test.

The same distinction guides comparisons beyond pseudopotentials.
Free-energy formulations are sensitive to how derivatives in the stress
are combined \citep{Pooley,SpuriousFD}, while color-gradient models rely
on directional weights in the interface normal and capillary
term \citep{CG2011,Mora}. In either case, a maximum spurious speed---often
used for comparisons \citep{SpurReview}---conflates mean discretization
error, angular error, and incomplete equilibration. A circular drop
provides a more selective test: at fixed radius and interface thickness,
record the normal stress jump and tangential velocity as functions of
polar angle, extract their fourth and eighth Fourier harmonics along
with the mean pressure jump, and repeat the measurement after shifting
the center by a fraction of a mesh spacing. An orientation signal that
varies with the center position is sensitive to grid sampling as well
as to the force law.

\subsection{Geometry and prescribed anisotropy}

A wall supplies a distinguished normal $\bm n_w$. A no-slip condition on
an inclined wall and one on a horizontal wall represent rotated
experiments only if the position of the effective boundary is also
controlled. Link interpolation uses the fractional distance to the
surface \citep{Bouzidi}, while multireflection conditions have been
developed and analyzed for flows including inclined Couette and
Poiseuille configurations \citep{Ginzburg}. Rotating a stair-step mask
generally changes both the channel width and the distribution of cut
links, so the resulting variation in flow rate includes the ordinary
dependence on hydraulic resistance. Reporting the inferred wall position
and the residual slip separately therefore helps interpret curved-wall
studies such as that of \citet{HydFruhwirth2026}.

For intersecting grids, one should first transfer uniform and affine
fields and then propagate an oblique wave through the overlap. Comparing
that wave against periodic propagation on each constituent grid
separates interpolation error from the bulk decay discussed in
\S\,\ref{sec:bridge}. The overset implementation of
\citet{Shi2026Overset} illustrates a setting where both effects
operate, with the relative angle of the grids and the angle of incidence
acting as independent variables.

In an anisotropic material, the continuum solution itself can depend on
orientation. A diffusivity tensor $D$ in
$\partial_t\phi=\nabla\cdot(D\nabla\phi)$ predicts attenuation
$\bm k^{\mathsf T}D\bm k$. The covariant experiment transforms $D$ to
$RDR^{\mathsf T}$ together with $\bm k$, whereas holding $D$ fixed while
rotating the wave probes a physical response. Anisotropic collision
rules for transport \citep{GinzburgAD} and anisotropic equilibria for
momentum transport \citep{Kellers} exploit precisely this distinction. In
crystal growth, \citet{Crystal} examined how a prescribed anisotropy
function interacts with the gradient discretization; turning the crystal
axes relative to the grid can reveal a small extraneous grid preference
that a test of dendrite shape along a principal axis would conceal.
\section{Validation and open questions}
\label{sec:protocol}

\subsection{Tests with a defined symmetry group}

A reproducible statement of isotropy specifies the state being
perturbed, the transformation, the observable and the order of
approximation. Table~\ref{tab:tests} summarizes representative tests
across physical regimes. The preceding sections give results for local
tensor relaxation, thermal modes, bulk density response, incident wall
flux and planar gradients. In \S\,\ref{sec:polarization-protocol},
we examine two pairs of periodic shear waves. The vortex, drop, channel
and material-diffusion tests suggest extensions to more complex fields
and boundaries.

When a finite-dimensional linear model carries a continuous
representation $D(R)$, let $J_\alpha$ denote its three infinitesimal
rotation generators. Testing $[S,J_\alpha]=0$ is sufficient for
commutation with all proper rotations because their exponentials
generate $\SO$; this provides an exact algebraic test on full tensor
spaces. By contrast, a permutation representation of the discrete
velocities supports only finitely many rotations and therefore lacks
infinitesimal generators for arbitrary angles. On D3Q27, the local test
in \S\,\ref{sec:collision} uses all 48 signed permutations, including
reflections. One should test the actual nonlinear map on admissible
states as well as its Jacobian at equilibrium, because a limiter acting
on individual coordinates can pass the linear test while altering
finite-amplitude transients.

\begin{table}
	\centering
	\setlength{\tabcolsep}{4.8pt}
	\renewcommand{\arraystretch}{1.12}
	\begin{tabular}{@{}L{.164\textwidth}L{.255\textwidth}L{.245\textwidth}L{.25\textwidth}@{}}
		Experiment & Hold fixed & Measure & Optional extension\\ \midrule
		Local tensor relaxation & Tensor norm, trace sector and local state & Commutator on full and stored moments & Test a nonlinear collision at finite amplitude\\[2.7pt]
		Periodic shear waves & Viscosity, amplitude and wavelength within each pair & Mean decay, splitting and cross response on $[221]$ and $[632]$ & Repeat at finite drift\\[2.7pt]
		Entropy wave & Rest state, relaxation and scaled wavenumber & Directional decay and offset from the Gaussian value & Add drift and resolve transverse heat flux\\[2.7pt]
		Density response & Collision law, rarefaction and Laplace variable & Directional spread and signed bias of $F$ & Resolve the scattering spectrum\\[2.7pt]
		Planar gradient & Interface profile, thickness and stencil & Tangential error and convergence with spacing & Couple the force to the flow\\[2.7pt]
		Incident wall flux & Maxwellian and orientation of drift relative to wall & Half-space moments before reconstruction & Add a wall law and resolve slip and the Knudsen layer\\[2.7pt] \midrule
		Oblique vortex pair & Separation, circulation, Mach number and time scale & Core positions and mapped velocity fields & Compare integral enstrophy and refine the mesh\\[2.7pt]
		Static drop & Density ratio, radius, thickness and pressure law & Angular stress harmonics and residual current & Change sub-cell location and test planar balance\\[2.7pt]
		Inclined channel & Physical aperture, forcing per mass and wall law & Slip, flux and fitted wall position & Repeat with a different link treatment\\[2.7pt]
		Anisotropic diffusion & Eigenvalues of the diffusivity and physical wave orientation & Decay after rotating tensor and wave together & Rotate the wave alone to recover the material response\\
	\end{tabular}
	\caption{Rotation tests and their extensions. The first six rows refer to
		observables examined here; the last four suggest further benchmarks.}
	\label{tab:tests}
\end{table}

The second part of the test is a comparison outside a single
symmetry orbit. For instance, two equally long wave vectors can
have the same continuum decay rate even if no signed permutation
relates them. Equations~\eqref{eq:test-spread} and~\eqref{eq:test-error}
then separate directional variation from the error in the mean.
For vector waves, the choice of polarization supplies another
independent check.

\subsection{Periodic shear waves, polarization splitting and mixing}
\label{sec:polarization-protocol}

Two shear waves can decay at different rates without transferring
amplitude between the measured polarizations. We examined this
distinction in periodic cubes of side $L=64,128,256$, with
$\bm k=2\pi\bm m/L$ and $\kappa=|\bm k|$. Each oblique wave had an
axial control of the same wavelength, polarized along $y$ or $z$.

For $\bm m=(2,2,1)$, paired with $(3,0,0)$, we used
\begin{equation}
\bm e_1=\frac{(1,-1,0)}{\sqrt{2}},\qquad
\bm e_2=\frac{(1,1,-4)}{\sqrt{18}} .
\label{eq:test-221}
\end{equation}
Exchanging $x$ and $y$ preserves $\bm m$ and $\bm e_2$ and reverses
$\bm e_1$. The linear response at rest must therefore commute with
$\operatorname{diag}(-1,1)$ in this basis, so both off-diagonal entries
vanish at every time, irrespective of the two decay rates.
For $\bm m=(6,3,2)$, paired with $(7,0,0)$, we used
\begin{equation}
\bm e_1=\frac{(1,-2,0)}{\sqrt{5}},\qquad
\bm e_2=\frac{(4,2,-15)}{7\sqrt{5}} .
\label{eq:test-632}
\end{equation}
Among the signed permutations, only the identity fixes $(6,3,2)$;
mixing in this basis is therefore permitted by symmetry.

On each lattice in table~\ref{tab:weights}, we initialized the
linearized isothermal equilibrium at $\rho_0=1$ with each
polarization $b=1,2$ separately,
\begin{equation}
\delta\bm u^{(b)}(\bm x,0)
=\epsilon\bm e_b\cos(\bm k\cdot\bm x).
\label{eq:test-pulse}
\end{equation}
We used unit relaxation, no forcing and $\epsilon/\cs=10^{-4}$.
Since initialization affects the transient \citep{Mei2006Init},
we retained the response from $t=0$.
With $\widehat{\bm u}(\bm k,t)=L^{-3}\sum_{\bm x}
\delta\bm u(\bm x,t)e^{-\ii\bm k\cdot\bm x}$, the response is
\begin{equation}
R_{ab}(t)=\frac{2}{\epsilon}\bm e_a\cdot
\widehat{\bm u}^{(b)}(\bm k,t),\qquad R(0)=I_2.
\label{eq:test-response}
\end{equation}
For these initial data, the state depends on position only through
$s=\bm m\cdot\bm x\bmod L$. Each phase occurs $L^2$ times because
$L$ is a power of two and at least one component of $\bm m$ is odd.
We therefore advanced the $L$ distinct states by streaming each
post-collision population from $s-\bm m\cdot\bm c_i$ modulo $L$.
This reduction preserves the full lattice update for the prescribed wave.

\begin{figure}[!tbp]
	\centering
	\includegraphics[width=.94\linewidth]{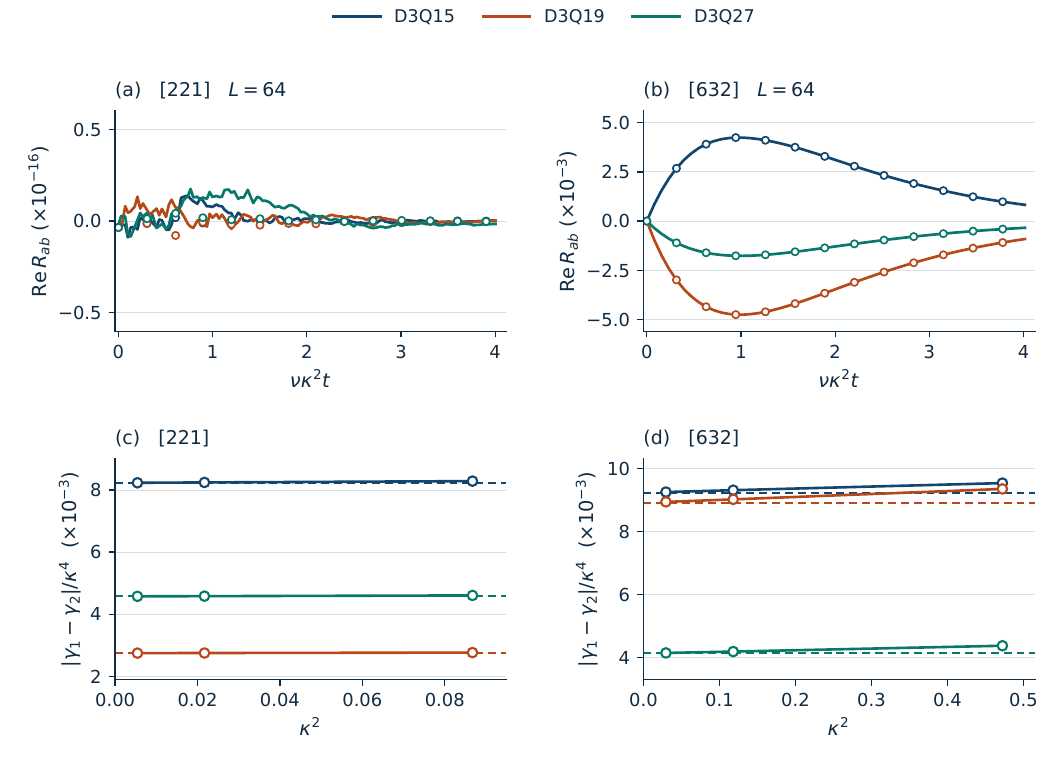}
	\caption{Periodic shear waves at unit relaxation. (\textit{a},\,\textit{b}) Real parts of
		$R_{12}$ (lines) and $R_{21}$ (circles) at $L=64$ for $[221]$ and
		$[632]$, respectively. Panel (\textit{a}) resolves round-off at the scale of $10^{-16}$. (\textit{c},\,\textit{d}) Splitting of the shear decay rates divided by
		$\kappa^4$ for the same two directions at $L=256,128,64$ from left to
		right. Dashed lines give $|B_1-B_2|$ from \eqref{eq:wave-split}.}
	\label{fig:wave-response}
\end{figure}

We sampled at up to 121 instants through the first step at which
$\nu\kappa^2 t\geq4$, with $\nu=1/6$. Halving $\epsilon$ left the
normalized response unchanged, as required by linearity.
Independently, we formed
$T^{\mathsf T}\mathcal A^t T$ from \eqref{eq:wave-full}, with
columns $T_b=(0,\bm e_b^{\mathsf T})^{\mathsf T}$. Taking the power
before projection retains the acoustic contributions to the transient.
The largest absolute discrepancy in any complex
entry over all 36 combinations of lattice, direction and size was
$5.01\times10^{-14}$.

We followed the shear eigenspace of $\mathcal A$ from small
$\kappa$ and obtained the basis-independent rates
$\gamma_j=-\log|\lambda_{s,j}|$. Table~\ref{tab:wave-pairs}
compares the mean $\bar\gamma=(\gamma_1+\gamma_2)/2$, the splitting
$\Delta\gamma=|\gamma_1-\gamma_2|$ and the peak cross response
$R_\times=\max_t\max(|R_{12}|,|R_{21}|)$ over the sampled times.

\begin{table}
	\centering
	\setlength{\tabcolsep}{5pt}
	\renewcommand{\arraystretch}{1.13}
	\begin{tabular}{@{}lrrrrrr@{}}
		& \multicolumn{3}{c}{$[221]$} & \multicolumn{3}{c}{$[632]$}\\
		Lattice & $\bar\gamma$ & $\Delta\gamma$ & $R_\times$
		& $\bar\gamma$ & $\Delta\gamma$ & $R_\times$\\ \midrule
		D3Q15 & 14.48863 & 0.06236 & $<10^{-13}$ & 78.99559 & 2.12665 & 4.24337\\
		D3Q19 & 14.47813 & 0.02078 & $<10^{-13}$ & 79.41681 & 2.08529 & 4.75665\\
		D3Q27 & 14.48163 & 0.03464 & $<10^{-13}$ & 79.27546 & 0.97397 & 1.76716\\
	\end{tabular}
	\caption{Periodic shear response at $L=64$. All entries are multiplied
		by $10^3$. The corresponding axial means on all three lattices are
		$10^3\bar\gamma=14.45723$ for $[300]$ and $78.67875$ for $[700]$,
		where the two polarizations are degenerate. Directions are compared
		within each equal-wavelength pair.}
	\label{tab:wave-pairs}
\end{table}

Along $[221]$, the two rates differ on every lattice, yet both cross
responses stayed below $5.2\times10^{-17}$ at all three resolutions
(figure~\ref{fig:wave-response}). Along $[632]$ at $L=64$,
D3Q15 has the largest splitting, whereas D3Q19 gives the largest
cross response in the basis \eqref{eq:test-632}. The
projection of the eigenvectors onto the measurement axes thus
matters even at a fixed wave vector.

For D3Q19 along $[632]$, the normalized gap $\Delta\gamma/\kappa^4$
decreased from $0.009349$ to $0.009017$ and $0.008937$ as $L$
doubled successively. The absolute error from the predicted limit
$0.008911$ fell approximately fourfold at each refinement, consistent
with the $O(\kappa^6)$ remainder in \eqref{eq:wave-decay}.

\subsection{Learning a collision under symmetry constraints}

Learned collisions offer a useful test of how much prior information the
group alone supplies. For a finite group $G$ and a candidate map $N$,
group averaging gives
\begin{equation}
C_G(\bm f)=\frac{1}{|G|}\sum_{g\in G}
\Pi_g^{-1}N(\Pi_g\bm f).
\label{eq:test-average}
\end{equation}
Reindexing the sum proves equivariance. \citet{Corbetta} studied symmetry
constraints in learning lattice collisions, while \citet{Ortali} built
lattice-equivariant layers that avoid evaluating a network independently
on every transformed input. For a linear layer between two D3Q27
population vectors, \eqref{eq:coll-count} gives an explicit count of
independent weights before additional constraints are imposed. A
different strategy uses invariant inputs to predict scalar rates in an
equivariant collision \citep{InvariantNN}, in which case the scales
included in training help determine how the model distributes
dissipation across wavenumbers.

The two tests in \S\,\ref{sec:polarization-protocol} separate a
symmetry built into the network from behaviour that must be measured.
For a network respecting $O_h$, the reflection check on $[221]$
follows directly from the architecture at a symmetric rest state.
Agreement between $[632]$ and $[700]$ in their mean damping is a
separate test because their cubic orbits differ. Conservation, the
derivative of the equilibrium map and the low-wavenumber viscosity can
all be checked independently of the training loss. Direction-resolved
spectra are especially useful when that loss involves a shell-averaged
energy spectrum, because angular errors of opposite sign can cancel in a
shell average.

\subsection{Open questions}

Three comparisons could narrow the gap between formal symmetry and
measured errors. The first concerns radial coupling. Models with
identical shear viscosity can use different matrices on repeated copies
of the same angular representation. Measuring both sound attenuation
and the relaxation of a prepared higher moment would constrain
combinations that steady shear alone cannot identify. The null direction
following \eqref{eq:coll-4} shows when even a larger collection of
experiments on the same stored variables cannot recover the parent
rates.

The second concerns simultaneous control of several branches. An
optimization of the quartic shear coefficient at rest should be assessed
against the acoustic modes, the advected shear phase and the onset of
kinetic instability at the same parameters. Extending
the decay analysis of \eqref{eq:wave-split} to collisions with memory of
the incoming stress would identify which angular harmonics arise from a
single velocity sum and which originate in successive collisions and
propagation. This distinction would guide the choice between adding
velocities and modifying kinetic couplings.

The third concerns interfaces and boundaries. An interfacial model can
be characterized by two residuals evaluated on a single prescribed
density field: the imbalance of normal traction and the tangential part
of its discrete divergence. Comparing their angular spectra before
allowing the drop to move would separate errors in the nominal force
from those amplified by flow. An analogous separation for wall problems
requires a benchmark with a known wall position and a continuum solution
at continuously variable inclination.

\section{Conclusions}
\label{sec:conclusions}

Rotational symmetry in discrete-velocity kinetic theory is not a
single binary property, but a hierarchy of constraints that tightens
with wavenumber, thermal coupling, and rarefaction. Consequently, an
isotropic shear viscosity in the long-wave limit leaves both
finite-wavelength shear attenuation and thermal transport undetermined.
The underlying reason lies in the structural separation between
collision and streaming identified by Wang Chang and Uhlenbeck:
collisions act through the same radial operator on every component of
an angular multiplet, whereas streaming couples distinct multiplets.
Restricting velocity space to a lattice truncates these multiplets.
Even when a discrete operator respects the full lattice symmetry---as
on D3Q27, where the restricted third-order decrement commutes with all
48 signed permutations---a rotation test applied to a single tensor
can still overlook the commutator defect on the remaining components.

Even within isothermal shear flow, axis-aligned, planar, or
single-polarization diagnostics can mask directional defects. For
isothermal flow linearized about rest at unit relaxation, a single
angular function, $P_6$, governs two distinct artefacts: its angular
gradient controls the fourth-order tangential error on a prescribed
planar interface constructed with the same stencil weights, whereas
its traceless spherical Hessian determines the leading quartic shear
splitting. Along $[110]$, this gradient vanishes on all three standard
lattices, yet the quartic shear splittings are $1/48$, $0$, and
$1/144$ on D3Q15, D3Q19, and D3Q27, respectively, and over the full
sphere D3Q19 exhibits a larger sampled maximum splitting than D3Q27.
Away from unit relaxation, kinetic modes that persist between
collisions modify this direct link between curvature and attenuation.
Periodic shear waves further demonstrate why both transverse
components matter: reflection symmetry forbids mixing between the two
parity sectors of $[221]$ even when their decay rates differ, whereas
along $[632]$ all three lattices exhibit mixing in the chosen basis.
At $L=64$, D3Q15 produces the largest basis-independent splitting,
while D3Q19 yields the largest cross response, underscoring that the
decay rates are basis independent whereas the cross response also
depends on the orientation of the measurement axes.

Higher-order multispeed lattices and compressible heat transport
expose quadrature defects both off the coordinate planes and at lower
orders in wavenumber. Matching every coordinate-plane marginal does
not guarantee three-dimensional equivalence: D3V107A and D3V107C share
identical planar marginals, yet for propagation along $[110]$ with
polarization along $[001]$ they give $H_8=119.863$ and $99.501$,
falling on opposite sides of the Gaussian value $105$. Thermal
transport amplifies this sensitivity. At unit relaxation about rest, a
tenth-moment defect enters this shear decay at order $k^8$, but can
enter thermal decay already at order $k^6$ because the two energy
factors contribute four powers of velocity rather than two. Moreover,
at finite drift and temperature offset, the conductive heat flux
samples a fourth equilibrium moment that a linearization at the static
reference state cannot probe.

Beyond leading hydrodynamics, rotational isotropy and physical
accuracy can decouple: reduced angular variation may coexist with a
substantial systematic bias. Even when a polynomial angular dependence
is uniquely fixed by the three symmetry rays, as for $T_6$, near
isotropy does not imply continuum accuracy: on D3V107B, the
sixth-order thermal coefficients vary by only $3.26\times10^{-5}$
across these rays, yet all three lie about $4.27\times10^{-3}$ below
the continuous-velocity prediction. At finite rarefaction, where no
comparable polynomial restriction holds, angular spread and mean bias
can trade off directly. For the linearized BGK density response at
$z=1$ and $\eta=2$, replacing D3V103 by D3V107B reduces the angular
standard deviation from $0.02061$ to $0.00757$ while increasing the
absolute mean bias from $0.00653$ to $0.01479$; the resulting
root-mean-square error nevertheless falls from $0.02162$ to $0.01662$,
an ordering of the total error that holds across all 171 sampled
values of $\eta$. Near a solid boundary, velocity-space truncation
introduces an independent directional error prior to any geometric
approximation: on D3V121, the error in the incident tangential
momentum flux shifts from $-12.92\%$ along $[100]$ to $+8.89\%$ along
$[111]$. Auditing the incident half-space integral first therefore
cleanly separates velocity-quadrature error from the scattering law
and the spatial reconstruction.

These findings argue against treating isotropy as a single pass--fail
benchmark. A rotation test is physically meaningful only when the
observable, the collision operator, and the reference state are
explicitly specified and matched to the relevant range of wavelengths
and Knudsen numbers. For compressible and finite-wavelength flows, a
rigorous validation protocol requires rotating the mean drift and wave
vector together, resolving both transverse shear polarizations to
distinguish basis-independent splitting from basis-dependent mixing,
and isolating the thermal mode independently. For rarefied and
wall-bounded gases, bulk kinetic responses and incident half-space
wall moments should be benchmarked against continuous kinetic
references before introducing scattering laws or boundary-geometry
reconstruction. Above all, reporting both angular variation and mean
bias against a common physical reference separates genuine gains in
accuracy from improvements in rotational symmetry alone, establishing
a consistent foundation for designing and evaluating discrete-velocity
models from the hydrodynamic to the kinetic regime.

\apptocmd{\bibsection}{\pdfbookmark[1]{References}{jfmrefs}}{}{}
\bibliographystyle{jfm}
\bibliography{review_references}

\begin{thebibliography}{141}
\expandafter\ifx\csname natexlab\endcsname\relax\def\natexlab#1{#1}\fi
\def\au#1{#1} \def\ed#1{#1} \def\yr#1{#1}\def\at#1{#1}\def\jt#1{\textit{#1}}
  \def\bt#1{#1}\def\bvol#1{\textbf{#1}} \def\vol#1{#1} \def\pg#1{#1}
  \def\publ#1{#1}\def\arxiv#1{#1}\def\org#1{#1}\def\st#1{\textit{#1}}

\bibitem[Alim {\em et~al.\/}(2009)Alim, Entezari \& M{\"o}ller]{VelAlim}
{\sc \au{Alim, Usman~R.}, \au{Entezari, Alireza} \& \au{M{\"o}ller, Torsten}}
  \yr{2009}  \at{The lattice-{Boltzmann} method on optimal sampling lattices}.
  \jt{IEEE Trans. Vis. Comput. Graph.}  \bvol{15},  \pg{630--641}.

\bibitem[Ambru{\c{s}} \& Sofonea(2012)]{VelSpherical}
{\sc \au{Ambru{\c{s}}, Victor~Eugen} \& \au{Sofonea, Victor}} \yr{2012}
  \at{High-order thermal lattice {Boltzmann} models derived by means of {Gauss}
  quadrature in the spherical coordinate system}.  \jt{Phys. Rev. E}
  \bvol{86},  \pg{016708}.

\bibitem[Ambru{\c{s}} \& Sofonea(2016)]{VelHalf}
{\sc \au{Ambru{\c{s}}, Victor~E.} \& \au{Sofonea, Victor}} \yr{2016}
  \at{Lattice {Boltzmann} models based on half-range {Gauss--Hermite}
  quadratures}.  \jt{J. Comput. Phys.}  \bvol{316},  \pg{760--788}.

\bibitem[Atif {\em et~al.\/}(2025)Atif, Maruthi, Kolluru, Thantanapally \&
  Ansumali]{VelAtif}
{\sc \au{Atif, Mohammad}, \au{Maruthi, N.~H.}, \au{Kolluru, Praveen~Kumar},
  \au{Thantanapally, Chakradhar} \& \au{Ansumali, Santosh}} \yr{2025}
  \at{Lattice {Boltzmann} model for transonic flows}.  \jt{Phys. Fluids}
  \bvol{37},  \pg{116134}.

\bibitem[Augier {\em et~al.\/}(2013)Augier, Dubois, Gouarin \&
  Graille]{HydAugier2013}
{\sc \au{Augier, Adeline}, \au{Dubois, Fran{\c{c}}ois}, \au{Gouarin, Lo{\"i}c}
  \& \au{Graille, Benjamin}} \yr{2013}  \at{Linear lattice {Boltzmann} schemes
  for acoustic: Parameter choices and isotropy properties}.  \jt{Comput. Math.
  Appl.}  \bvol{65},  \pg{845--863}.

\bibitem[Augier {\em et~al.\/}(2012)Augier, Dubois \& Graille]{HydAugier2012}
{\sc \au{Augier, Adeline}, \au{Dubois, Fran{\c{c}}ois} \& \au{Graille,
  Benjamin}} \yr{2012}  \at{Isotropy conditions for lattice {Boltzmann}
  schemes. application to {D2Q9}}.  \jt{ESAIM Proc.}  \bvol{35},
  \pg{191--196}.

\bibitem[Augier {\em et~al.\/}(2014)Augier, Dubois, Graille \&
  Lallemand]{HydAugier2014}
{\sc \au{Augier, Adeline}, \au{Dubois, Fran{\c{c}}ois}, \au{Graille, Benjamin}
  \& \au{Lallemand, Pierre}} \yr{2014}  \at{On rotational invariance of lattice
  {Boltzmann} schemes}.  \jt{Comput. Math. Appl.}  \bvol{67},  \pg{239--255}.

\bibitem[Bauer \& R{\"u}de(2018)]{HydBauer2018}
{\sc \au{Bauer, Martin} \& \au{R{\"u}de, Ulrich}} \yr{2018} An improved lattice
  {Boltzmann} {D3Q19} method based on an alternative equilibrium
  discretization,  \arxiv{arXiv: 1803.04937}.

\bibitem[Bauer {\em et~al.\/}(2020)Bauer, Silva \& R{\"u}de]{HydBauer2020}
{\sc \au{Bauer, Martin}, \au{Silva, Gon{\c{c}}alo} \& \au{R{\"u}de, Ulrich}}
  \yr{2020}  \at{Truncation errors of the {D3Q19} lattice model for the lattice
  {Boltzmann} method}.  \jt{J. Comput. Phys.}  \bvol{405},  \pg{109111}.

\bibitem[Bedrunka {\em et~al.\/}(2025)Bedrunka, Horstmann, Picard, Reith \&
  Foysi]{InvariantNN}
{\sc \au{Bedrunka, Mario~Christopher}, \au{Horstmann, Tobias}, \au{Picard,
  Ben}, \au{Reith, Dirk} \& \au{Foysi, Holger}} \yr{2025}
  \at{Machine-learning-enhanced collision operator for the lattice {Boltzmann}
  method based on invariant networks}.  \jt{Phys. Rev. E}  \bvol{112},
  \pg{055308}.

\bibitem[Bhatnagar {\em et~al.\/}(1954)Bhatnagar, Gross \& Krook]{BGK1954}
{\sc \au{Bhatnagar, P.~L.}, \au{Gross, E.~P.} \& \au{Krook, M.}} \yr{1954}
  \at{A model for collision processes in gases. {I}. small amplitude processes
  in charged and neutral one-component systems}.  \jt{Phys. Rev.}  \bvol{94},
  \pg{511--525}.

\bibitem[Bouzidi {\em et~al.\/}(2001)Bouzidi, Firdaouss \& Lallemand]{Bouzidi}
{\sc \au{Bouzidi, M'hamed}, \au{Firdaouss, Mouaouia} \& \au{Lallemand, Pierre}}
  \yr{2001}  \at{Momentum transfer of a {Boltzmann}-lattice fluid with
  boundaries}.  \jt{Phys. Fluids}  \bvol{13},  \pg{3452--3459}.

\bibitem[Burnett(1936)]{HistBurnett1936}
{\sc \au{Burnett, D.}} \yr{1936}  \at{The distribution of molecular velocities
  and the mean motion in a non-uniform gas}.  \jt{Proc. London Math. Soc.}
  \bvol{40},  \pg{382--435}.

\bibitem[Cao {\em et~al.\/}(1997)Cao, Chen, Jin \& Mart{\'i}nez]{Cao}
{\sc \au{Cao, Nianzheng}, \au{Chen, Shiyi}, \au{Jin, Shi} \& \au{Mart{\'i}nez,
  Daniel}} \yr{1997}  \at{Physical symmetry and lattice symmetry in the lattice
  {Boltzmann} method}.  \jt{Phys. Rev. E}  \bvol{55},  \pg{R21--R24}.

\bibitem[Chen {\em et~al.\/}(2008)Chen, Goldhirsch \&
  Orszag]{VelChenGoldhirsch}
{\sc \au{Chen, Hudong}, \au{Goldhirsch, Isaac} \& \au{Orszag, Steven~A.}}
  \yr{2008}  \at{Discrete rotational symmetry, moment isotropy, and higher
  order lattice {Boltzmann} models}.  \jt{J. Sci. Comput.}  \bvol{34},
  \pg{87--112}.

\bibitem[Chen {\em et~al.\/}(2014)Chen, Gopalakrishnan \& Zhang]{ThChen}
{\sc \au{Chen, Hudong}, \au{Gopalakrishnan, Pradeep} \& \au{Zhang, Raoyang}}
  \yr{2014}  \at{Recovery of {Galilean} invariance in thermal lattice
  {Boltzmann} models for arbitrary {Prandtl} number}.  \jt{Int. J. Mod. Phys.
  C}  \bvol{25},  \pg{1450046}.

\bibitem[Chen \& Orszag(2011)]{VelChenOrszag}
{\sc \au{Chen, Hudong} \& \au{Orszag, Steven}} \yr{2011}  \at{Moment isotropy
  and discrete rotational symmetry of two-dimensional lattice vectors}.
  \jt{Philos. Trans. R. Soc. A}  \bvol{369},  \pg{2176--2183}.

\bibitem[Chen \& Shan(2008)]{VelChenShan}
{\sc \au{Chen, Hudong} \& \au{Shan, Xiaowen}} \yr{2008}  \at{Fundamental
  conditions for {$N$}-th-order accurate lattice {Boltzmann} models}.
  \jt{Physica D}  \bvol{237},  \pg{2003--2008}.

\bibitem[Chen {\em et~al.\/}(2020)Chen, Zhang \& Gopalakrishnan]{Filtered}
{\sc \au{Chen, Hudong}, \au{Zhang, Raoyang} \& \au{Gopalakrishnan, Pradeep}}
  \yr{2020}  \at{Filtered lattice {Boltzmann} collision formulation enforcing
  isotropy and {Galilean} invariance}.  \jt{Phys. Scr.}  \bvol{95},
  \pg{034003}.

\bibitem[Chen {\em et~al.\/}(2006)Chen, Zhang, Staroselsky \&
  Jhon]{VelChenRotate}
{\sc \au{Chen, H.}, \au{Zhang, R.}, \au{Staroselsky, I.} \& \au{Jhon, M.}}
  \yr{2006}  \at{Recovery of full rotational invariance in lattice {Boltzmann}
  formulations for high {Knudsen} number flows}.  \jt{Physica A}  \bvol{362},
  \pg{125--131}.

\bibitem[Chikatamarla \& Karlin(2006)]{VelEntropy}
{\sc \au{Chikatamarla, S.~S.} \& \au{Karlin, I.~V.}} \yr{2006}  \at{Entropy and
  {Galilean} invariance of lattice {Boltzmann} theories}.  \jt{Phys. Rev.
  Lett.}  \bvol{97},  \pg{190601}.

\bibitem[Chikatamarla \& Karlin(2009)]{VelKarlin}
{\sc \au{Chikatamarla, S.~S.} \& \au{Karlin, I.~V.}} \yr{2009}  \at{Lattices
  for the lattice {Boltzmann} method}.  \jt{Phys. Rev. E}  \bvol{79},
  \pg{046701}.

\bibitem[Colosqui(2010)]{VelColosqui}
{\sc \au{Colosqui, Carlos~E.}} \yr{2010}  \at{High-order hydrodynamics via
  lattice {Boltzmann} methods}.  \jt{Phys. Rev. E}  \bvol{81},  \pg{026702}.

\bibitem[Connington \& Lee(2012)]{SpurReview}
{\sc \au{Connington, Kevin} \& \au{Lee, Taehun}} \yr{2012}  \at{A review of
  spurious currents in the lattice {Boltzmann} method for multiphase flows}.
  \jt{J. Mech. Sci. Technol.}  \bvol{26},  \pg{3857--3863}.

\bibitem[Corbetta {\em et~al.\/}(2023)Corbetta, Gabbana, Gyrya, Livescu, Prins
  \& Toschi]{Corbetta}
{\sc \au{Corbetta, Alessandro}, \au{Gabbana, Alessandro}, \au{Gyrya, Vitaliy},
  \au{Livescu, Daniel}, \au{Prins, Joost} \& \au{Toschi, Federico}} \yr{2023}
  \at{Toward learning lattice {Boltzmann} collision operators}.  \jt{Eur. Phys.
  J. E}  \bvol{46},  \pg{10}.

\bibitem[Coreixas {\em et~al.\/}(2019)Coreixas, Chopard \& Latt]{Coreixas2019}
{\sc \au{Coreixas, Christophe}, \au{Chopard, Bastien} \& \au{Latt, Jonas}}
  \yr{2019}  \at{Comprehensive comparison of collision models in the lattice
  {Boltzmann} framework: Theoretical investigations}.  \jt{Phys. Rev. E}
  \bvol{100},  \pg{033305}.

\bibitem[Coreixas {\em et~al.\/}(2017)Coreixas, Wissocq, Puigt, Boussuge \&
  Sagaut]{Coreixas2017}
{\sc \au{Coreixas, Christophe}, \au{Wissocq, Gauthier}, \au{Puigt, Guillaume},
  \au{Boussuge, Jean-Fran{\c{c}}ois} \& \au{Sagaut, Pierre}} \yr{2017}
  \at{Recursive regularization step for high-order lattice {Boltzmann}
  methods}.  \jt{Phys. Rev. E}  \bvol{96},  \pg{033306}.

\bibitem[{De Rosis} \& Luo(2019)]{DeRosisLuo2019}
{\sc \au{{De Rosis}, Alessandro} \& \au{Luo, Kai~H.}} \yr{2019}  \at{Role of
  higher-order {Hermite} polynomials in the central-moments-based lattice
  {Boltzmann} framework}.  \jt{Phys. Rev. E}  \bvol{99},  \pg{013301}.

\bibitem[Dellar(2014)]{Dellar2014}
{\sc \au{Dellar, Paul~J.}} \yr{2014}  \at{Lattice {Boltzmann} algorithms
  without cubic defects in {Galilean} invariance on standard lattices}.  \jt{J.
  Comput. Phys.}  \bvol{259},  \pg{270--283}.

\bibitem[d'Humi{\`e}res(1994)]{DHumieres}
{\sc \au{d'Humi{\`e}res, Dominique}} \yr{1994}  \at{Generalized
  lattice-{Boltzmann} equations}.  \bt{In {\em Rarefied Gas Dynamics: Theory
  and Simulations\/} (ed. \ed{Bernie~D. Shizgal \& David~P. Weaver})},
  \st{Progress in Astronautics and Aeronautics},  \vol{vol. 159},  \pg{pp.
  450--458}.  \publ{Washington, DC: American Institute of Aeronautics and
  Astronautics}.

\bibitem[d'Humi{\`e}res {\em et~al.\/}(2002)d'Humi{\`e}res, Ginzburg, Krafczyk,
  Lallemand \& Luo]{MRT3D}
{\sc \au{d'Humi{\`e}res, Dominique}, \au{Ginzburg, Irina}, \au{Krafczyk,
  Manfred}, \au{Lallemand, Pierre} \& \au{Luo, Li-Shi}} \yr{2002}
  \at{Multiple-relaxation-time lattice {Boltzmann} models in three dimensions}.
   \jt{Philos. Trans. R. Soc. London A}  \bvol{360},  \pg{437--451}.

\bibitem[Dubois {\em et~al.\/}(2027)Dubois, Kadri-Harouna, Lallemand \&
  Tekitek]{HydDipole}
{\sc \au{Dubois, Fran{\c{c}}ois}, \au{Kadri-Harouna, Souleyman}, \au{Lallemand,
  Pierre} \& \au{Tekitek, Mohamed~Mahdi}} \yr{2027}  \at{Isotropy and
  {Galilean} invariance of lattice {Boltzmann} method: Theoretical and
  numerical analysis using oblique dipole benchmark}.  \jt{Comput. Fluids}
  \bvol{323},  \pg{107347}.

\bibitem[Dubois \& Lallemand(2009)]{HydDubois2009}
{\sc \au{Dubois, Fran{\c{c}}ois} \& \au{Lallemand, Pierre}} \yr{2009}
  \at{Towards higher order lattice {Boltzmann} schemes}.  \jt{J. Stat. Mech.:
  Theory Exp.}  \bvol{2009}~(06),  \pg{P06006}.

\bibitem[Dubois \& Lallemand(2011)]{HydDubois2011}
{\sc \au{Dubois, Fran{\c{c}}ois} \& \au{Lallemand, Pierre}} \yr{2011}
  \at{Quartic parameters for acoustic applications of lattice {Boltzmann}
  scheme}.  \jt{Comput. Math. Appl.}  \bvol{61},  \pg{3404--3416}.

\bibitem[Feuchter \& Schleifenbaum(2016)]{ThFeuchter}
{\sc \au{Feuchter, C.} \& \au{Schleifenbaum, W.}} \yr{2016}  \at{High-order
  lattice {Boltzmann} models for wall-bounded flows at finite {Knudsen}
  numbers}.  \jt{Phys. Rev. E}  \bvol{94},  \pg{013304}.

\bibitem[Frapolli(2017)]{Frapolli2017}
{\sc \au{Frapolli, Nicol{\`o}}} \yr{2017}  \at{Entropic lattice {Boltzmann}
  models for thermal and compressible flows}. PhD thesis, ETH Z{\"u}rich, diss.
  ETH No. 24123.

\bibitem[Frisch {\em et~al.\/}(1987)Frisch, d'Humi{\`e}res, Hasslacher,
  Lallemand, Pomeau \& Rivet]{Frisch1987}
{\sc \au{Frisch, Uriel}, \au{d'Humi{\`e}res, Dominique}, \au{Hasslacher,
  Brosl}, \au{Lallemand, Pierre}, \au{Pomeau, Yves} \& \au{Rivet, Jean-Pierre}}
  \yr{1987}  \at{Lattice gas hydrodynamics in two and three dimensions}.
  \jt{Complex Syst.}  \bvol{1},  \pg{649--707}.

\bibitem[Frisch {\em et~al.\/}(1986)Frisch, Hasslacher \& Pomeau]{VelFHP}
{\sc \au{Frisch, U.}, \au{Hasslacher, B.} \& \au{Pomeau, Y.}} \yr{1986}
  \at{Lattice-gas automata for the {Navier--Stokes} equation}.  \jt{Phys. Rev.
  Lett.}  \bvol{56},  \pg{1505--1508}.

\bibitem[Fruhwirth {\em et~al.\/}(2026)Fruhwirth, Wagner, Eibl, Witz \&
  Khinast]{HydFruhwirth2026}
{\sc \au{Fruhwirth, Martin}, \au{Wagner, Michael~R.}, \au{Eibl, Philipp},
  \au{Witz, Christian} \& \au{Khinast, Johannes~G.}} \yr{2026}  \at{The impact
  of lattice {Boltzmann} method velocity discretization stencils on symmetry
  and accuracy: Applications from pipe flow to stirred tanks}.  \jt{Chem. Eng.
  Sci.}  \bvol{331},  \pg{123801}.

\bibitem[Geier {\em et~al.\/}(2006)Geier, Greiner \& Korvink]{Cascade}
{\sc \au{Geier, Martin}, \au{Greiner, Andreas} \& \au{Korvink, Jan~G.}}
  \yr{2006}  \at{Cascaded digital lattice {Boltzmann} automata for high
  {Reynolds} number flow}.  \jt{Phys. Rev. E}  \bvol{73},  \pg{066705}.

\bibitem[Geier \& Pasquali(2018)]{Geier2018Phase}
{\sc \au{Geier, Martin} \& \au{Pasquali, Andrea}} \yr{2018}  \at{Fourth order
  {Galilean} invariance for the lattice {Boltzmann} method}.  \jt{Comput.
  Fluids}  \bvol{166},  \pg{139--151}.

\bibitem[Geier {\em et~al.\/}(2017)Geier, Pasquali \& Sch{\"o}nherr]{Geier2017}
{\sc \au{Geier, Martin}, \au{Pasquali, Andrea} \& \au{Sch{\"o}nherr, Martin}}
  \yr{2017}  \at{Parametrization of the cumulant lattice {Boltzmann} method for
  fourth order accurate diffusion part {I}: Derivation and validation}.  \jt{J.
  Comput. Phys.}  \bvol{348},  \pg{862--888}.

\bibitem[Geier {\em et~al.\/}(2015)Geier, Sch{\"o}nherr, Pasquali \&
  Krafczyk]{Geier2015}
{\sc \au{Geier, Martin}, \au{Sch{\"o}nherr, Martin}, \au{Pasquali, Andrea} \&
  \au{Krafczyk, Manfred}} \yr{2015}  \at{The cumulant lattice {Boltzmann}
  equation in three dimensions: Theory and validation}.  \jt{Comput. Math.
  Appl.}  \bvol{70},  \pg{507--547}.

\bibitem[Ginzburg(2013)]{GinzburgAD}
{\sc \au{Ginzburg, Irina}} \yr{2013}  \at{Multiple anisotropic collisions for
  advection--diffusion lattice {Boltzmann} schemes}.  \jt{Adv. Water Resour.}
  \bvol{51},  \pg{381--404}.

\bibitem[Ginzburg \& d'Humi{\`e}res(2003)]{Ginzburg}
{\sc \au{Ginzburg, Irina} \& \au{d'Humi{\`e}res, Dominique}} \yr{2003}
  \at{Multireflection boundary conditions for lattice {Boltzmann} models}.
  \jt{Phys. Rev. E}  \bvol{68},  \pg{066614}.

\bibitem[Grad(1949{\natexlab{{\em a\/}}})]{HistGrad1949Hermite}
{\sc \au{Grad, Harold}} \yr{1949{\natexlab{{\em a\/}}}}  \at{Note on
  {$N$}-dimensional {Hermite} polynomials}.  \jt{Commun. Pure Appl. Math.}
  \bvol{2},  \pg{325--330}.

\bibitem[Grad(1949{\natexlab{{\em b\/}}})]{HistGrad1949Kinetic}
{\sc \au{Grad, Harold}} \yr{1949{\natexlab{{\em b\/}}}}  \at{On the kinetic
  theory of rarefied gases}.  \jt{Commun. Pure Appl. Math.}  \bvol{2},
  \pg{331--407}.

\bibitem[Grad(1952{\natexlab{{\em a\/}}})]{HistGrad1952Shock}
{\sc \au{Grad, Harold}} \yr{1952{\natexlab{{\em a\/}}}}  \at{The profile of a
  steady plane shock wave}.  \jt{Commun. Pure Appl. Math.}  \bvol{5},
  \pg{257--300}.

\bibitem[Grad(1952{\natexlab{{\em b\/}}})]{HistGrad1952Integrals}
{\sc \au{Grad, Harold}} \yr{1952{\natexlab{{\em b\/}}}}  \at{Statistical
  mechanics, thermodynamics, and fluid dynamics of systems with an arbitrary
  number of integrals}.  \jt{Commun. Pure Appl. Math.}  \bvol{5},
  \pg{455--494}.

\bibitem[Grad(1958)]{HistGrad1958}
{\sc \au{Grad, Harold}} \yr{1958}  \at{Principles of the kinetic theory of
  gases}.  \bt{In {\em Thermodynamics of Gases\/} (ed. \ed{S.~Fl{\"u}gge})},
  \st{Handbuch der Physik},  \vol{vol. XII},  \pg{pp. 205--294}.  \publ{Berlin:
  Springer}.

\bibitem[Grad(1963)]{HistGrad1963}
{\sc \au{Grad, Harold}} \yr{1963}  \at{Asymptotic theory of the {Boltzmann}
  equation}.  \jt{Phys. Fluids}  \bvol{6},  \pg{147--181}.

\bibitem[Gross \& Jackson(1959)]{GrossJackson}
{\sc \au{Gross, Eugene~P.} \& \au{Jackson, E.~Atlee}} \yr{1959}  \at{Kinetic
  models and the linearized {Boltzmann} equation}.  \jt{Phys. Fluids}
  \bvol{2},  \pg{432--441}.

\bibitem[Guo(2021)]{GuoWB}
{\sc \au{Guo, Zhaoli}} \yr{2021}  \at{Well-balanced lattice {Boltzmann} model
  for two-phase systems}.  \jt{Phys. Fluids}  \bvol{33},  \pg{031709}.

\bibitem[Guo {\em et~al.\/}(2002)Guo, Zheng \& Shi]{Guo2002}
{\sc \au{Guo, Zhaoli}, \au{Zheng, Chuguang} \& \au{Shi, Baochang}} \yr{2002}
  \at{Discrete lattice effects on the forcing term in the lattice {Boltzmann}
  method}.  \jt{Phys. Rev. E}  \bvol{65},  \pg{046308}.

\bibitem[Hajabdollahi \& Premnath(2018)]{Cubic}
{\sc \au{Hajabdollahi, Farzaneh} \& \au{Premnath, Kannan~N.}} \yr{2018}
  \at{{Galilean}-invariant preconditioned central-moment lattice {Boltzmann}
  method without cubic velocity errors for efficient steady flow simulations}.
  \jt{Phys. Rev. E}  \bvol{97},  \pg{053303}.

\bibitem[Hardy {\em et~al.\/}(1976)Hardy, de~Pazzis \& Pomeau]{HPP}
{\sc \au{Hardy, J.}, \au{de~Pazzis, O.} \& \au{Pomeau, Y.}} \yr{1976}
  \at{Molecular dynamics of a classical lattice gas: Transport properties and
  time correlation functions}.  \jt{Phys. Rev. A}  \bvol{13},  \pg{1949--1961}.

\bibitem[H{\'a}zi \& K{\'a}vr{\'a}n(2006)]{Hazi}
{\sc \au{H{\'a}zi, G{\'a}bor} \& \au{K{\'a}vr{\'a}n, P{\'e}ter}} \yr{2006}
  \at{On the cubic velocity deviations in lattice {Boltzmann} methods}.  \jt{J.
  Phys. A}  \bvol{39},  \pg{3127--3136}.

\bibitem[He \& Luo(1997)]{HeLuo}
{\sc \au{He, Xiaoyi} \& \au{Luo, Li-Shi}} \yr{1997}  \at{Theory of the lattice
  {Boltzmann} method: From the {Boltzmann} equation to the lattice {Boltzmann}
  equation}.  \jt{Phys. Rev. E}  \bvol{56},  \pg{6811--6817}.

\bibitem[Holdych {\em et~al.\/}(2004)Holdych, Noble, Georgiadis \&
  Buckius]{HydHoldych2004}
{\sc \au{Holdych, David~J.}, \au{Noble, David~R.}, \au{Georgiadis, John~G.} \&
  \au{Buckius, Richard~O.}} \yr{2004}  \at{Truncation error analysis of lattice
  {Boltzmann} methods}.  \jt{J. Comput. Phys.}  \bvol{193},  \pg{595--619}.

\bibitem[Huang \& Wu(2016)]{HuangWu}
{\sc \au{Huang, Rongzong} \& \au{Wu, Huiying}} \yr{2016}  \at{Third-order
  analysis of pseudopotential lattice {Boltzmann} model for multiphase flow}.
  \jt{J. Comput. Phys.}  \bvol{327},  \pg{121--139}.

\bibitem[Huang {\em et~al.\/}(2024)Huang, Liu, Chai \& Wen]{FDopt2}
{\sc \au{Huang, Yuhao}, \au{Liu, Qilin}, \au{Chai, Zhenhua} \& \au{Wen,
  Binghai}} \yr{2024}  \at{Isotropic optimizations of finite difference
  discretization}.  \jt{Comput. Math. Appl.}  \bvol{168},  \pg{190--206}.

\bibitem[Ikenberry(1961)]{HistIkenberry1961}
{\sc \au{Ikenberry, Ernest}} \yr{1961}  \at{A system of homogeneous spherical
  harmonics}.  \jt{J. Math. Anal. Appl.}  \bvol{3},  \pg{355--357}.

\bibitem[Ikenberry(1962)]{HistIkenberry1962}
{\sc \au{Ikenberry, Ernest}} \yr{1962}  \at{Representation of {Grad's Hermite}
  polynomials as sums of products of {Sonine} polynomials and solid spherical
  harmonics}.  \jt{Arch. Ration. Mech. Anal.}  \bvol{9},  \pg{255--259}.

\bibitem[Ilyin(2026)]{VelIlyin}
{\sc \au{Ilyin, Oleg}} \yr{2026}  \at{Lattice {Boltzmann} schemes on
  {Cartesian} lattices for slow microflows}.  \jt{Comput. Fluids}  \bvol{311},
  \pg{107017}.

\bibitem[Jacob {\em et~al.\/}(2018)Jacob, Malaspinas \& Sagaut]{Jacob}
{\sc \au{Jacob, J{\'e}r{\^o}me}, \au{Malaspinas, Orestis} \& \au{Sagaut,
  Pierre}} \yr{2018}  \at{A new hybrid recursive regularised
  {Bhatnagar}--{Gross}--{Krook} collision model for lattice {Boltzmann}
  method-based large eddy simulation}.  \jt{J. Turbul.}  \bvol{19},
  \pg{1051--1076}.

\bibitem[Jerphagnon {\em et~al.\/}(1978)Jerphagnon, Chemla \&
  Bonneville]{Jerphagnon1978}
{\sc \au{Jerphagnon, J.}, \au{Chemla, D.} \& \au{Bonneville, R.}} \yr{1978}
  \at{The description of the physical properties of condensed matter using
  irreducible tensors}.  \jt{Adv. Phys.}  \bvol{27},  \pg{609--650}.

\bibitem[Kang \& Hassan(2013)]{HydKang2013}
{\sc \au{Kang, Shin~K.} \& \au{Hassan, Yassin~A.}} \yr{2013}  \at{The effect of
  lattice models within the lattice {Boltzmann} method in the simulation of
  wall-bounded turbulent flows}.  \jt{J. Comput. Phys.}  \bvol{232},
  \pg{100--117}.

\bibitem[Karlin \& Asinari(2010)]{VelFactor}
{\sc \au{Karlin, Ilya} \& \au{Asinari, Pietro}} \yr{2010}  \at{Factorization
  symmetry in the lattice {Boltzmann} method}.  \jt{Physica A}  \bvol{389},
  \pg{1530--1548}.

\bibitem[Kellers {\em et~al.\/}(2026)Kellers, Weinmiller, Latz \&
  Danner]{Kellers}
{\sc \au{Kellers, Benjamin}, \au{Weinmiller, Julius}, \au{Latz, Arnulf} \&
  \au{Danner, Timo}} \yr{2026}  \at{Lattice {Boltzmann} methods with
  anisotropic equilibrium distributions}.  \jt{Phys. Rev. E}  \bvol{114},
  \pg{035307}.

\bibitem[Kuwata \& Suga(2015)]{HydKuwata2015}
{\sc \au{Kuwata, Y.} \& \au{Suga, K.}} \yr{2015}  \at{Anomaly of the lattice
  {Boltzmann} methods in three-dimensional cylindrical flows}.  \jt{J. Comput.
  Phys.}  \bvol{280},  \pg{563--569}.

\bibitem[Lallemand {\em et~al.\/}(2024)Lallemand, Dubois \&
  Luo]{HydAdvection2024}
{\sc \au{Lallemand, Pierre}, \au{Dubois, Fran{\c{c}}ois} \& \au{Luo, Li-Shi}}
  \yr{2024} Theory of the lattice {Boltzmann} method: Discrete effects due to
  advection,  \arxiv{arXiv: 2411.09314}.

\bibitem[Lallemand \& Luo(2000)]{HydLuo2000}
{\sc \au{Lallemand, Pierre} \& \au{Luo, Li-Shi}} \yr{2000}  \at{Theory of the
  lattice {Boltzmann} method: Dispersion, dissipation, isotropy, {Galilean}
  invariance, and stability}.  \jt{Phys. Rev. E}  \bvol{61},  \pg{6546--6562}.

\bibitem[Latt \& Chopard(2006)]{Latt2006a}
{\sc \au{Latt, Jonas} \& \au{Chopard, Bastien}} \yr{2006}  \at{Lattice
  {Boltzmann} method with regularized pre-collision distribution functions}.
  \jt{Math. Comput. Simul.}  \bvol{72},  \pg{165--168}.

\bibitem[Latt {\em et~al.\/}(2020)Latt, Coreixas, Beny \& Parmigiani]{ThLatt}
{\sc \au{Latt, Jonas}, \au{Coreixas, Christophe}, \au{Beny, Jo{\"e}l} \&
  \au{Parmigiani, Andrea}} \yr{2020}  \at{Efficient supersonic flow simulations
  using lattice {Boltzmann} methods based on numerical equilibria}.
  \jt{Philos. Trans. R. Soc. A}  \bvol{378},  \pg{20190559}.

\bibitem[Leclaire {\em et~al.\/}(2011)Leclaire, Reggio \&
  Tr{\'e}panier]{CG2011}
{\sc \au{Leclaire, S{\'e}bastien}, \au{Reggio, Marcelo} \& \au{Tr{\'e}panier,
  Jean-Yves}} \yr{2011}  \at{Isotropic color gradient for simulating very
  high-density ratios with a two-phase flow lattice {Boltzmann} model}.
  \jt{Comput. Fluids}  \bvol{48},  \pg{98--112}.

\bibitem[Lerner {\em et~al.\/}(2013)Lerner, Morimoto, Pravda-Starov \&
  Xu]{HistLerner2013}
{\sc \au{Lerner, Nicolas}, \au{Morimoto, Yoshinori}, \au{Pravda-Starov, Karel}
  \& \au{Xu, Chao-Jiang}} \yr{2013}  \at{Phase space analysis and functional
  calculus for the linearized {Landau} and {Boltzmann} operators}.  \jt{Kinet.
  Relat. Models}  \bvol{6},  \pg{625--648}.

\bibitem[Li {\em et~al.\/}(2024)Li, Li, Duan \& Shan]{Li2024}
{\sc \au{Li, Xuhui}, \au{Li, Zuoxu}, \au{Duan, Wenyang} \& \au{Shan, Xiaowen}}
  \yr{2024}  \at{Self-consistent force scheme in the spectral
  multiple-relaxation-time lattice {Boltzmann} model}.  \jt{Phys. Rev. E}
  \bvol{109},  \pg{015301}.

\bibitem[Li \& Shan(2021)]{Li2021}
{\sc \au{Li, Xuhui} \& \au{Shan, Xiaowen}} \yr{2021}  \at{Rotational symmetry
  of the multiple-relaxation-time collision model}.  \jt{Phys. Rev. E}
  \bvol{103},  \pg{043309}.

\bibitem[Li \& Shan(2026)]{LiShanShear}
{\sc \au{Li, Xuhui} \& \au{Shan, Xiaowen}} \yr{2026} Rotational symmetry and
  optimal shear dispersion in multiple-relaxation-time regularized lattice
  {Boltzmann} models on {D3Q27},  \arxiv{arXiv: 2612.37147}.

\bibitem[Li {\em et~al.\/}(2026{\natexlab{{\em a\/}}})Li, Shan \&
  Duan]{Li2026RLB_REVIEW}
{\sc \au{Li, Xuhui}, \au{Shan, Xiaowen} \& \au{Duan, Wenyang}}
  \yr{2026{\natexlab{{\em a\/}}}} Theoretical progress on regularized lattice
  {Boltzmann} collision models on weakly incompressible and compressible
  thermal flows,  \arxiv{arXiv: 2610.35134}.

\bibitem[Li {\em et~al.\/}(2019)Li, Shi \& Shan]{Temperature}
{\sc \au{Li, Xuhui}, \au{Shi, Yangyang} \& \au{Shan, Xiaowen}} \yr{2019}
  \at{Temperature-scaled collision process for the high-order lattice
  {Boltzmann} model}.  \jt{Phys. Rev. E}  \bvol{100},  \pg{013301}.

\bibitem[Li {\em et~al.\/}(2026{\natexlab{{\em b\/}}})Li, Liu, Huang \&
  Wen]{OptFD}
{\sc \au{Li, Yong}, \au{Liu, Yunye}, \au{Huang, Yuhao} \& \au{Wen, Binghai}}
  \yr{2026{\natexlab{{\em b\/}}}}  \at{Isotropic optimizations of discrete
  gradient and {Laplacian} operators}.  \jt{Comput. Fluids}  \bvol{317},
  \pg{107156}.

\bibitem[Li \& Shan(2011)]{ThLiShan}
{\sc \au{Li, Yanbing} \& \au{Shan, Xiaowen}} \yr{2011}  \at{Lattice {Boltzmann}
  method for adiabatic acoustics}.  \jt{Philos. Trans. R. Soc. A}  \bvol{369},
  \pg{2371--2380}.

\bibitem[Li \& Shan(2023)]{LiShan2023Force}
{\sc \au{Li, Zuoxu} \& \au{Shan, Xiaowen}} \yr{2023}  \at{Body-force modelling
  in thermal compressible flows with the lattice {Boltzmann} method}.  \jt{J.
  Fluid Mech.}  \bvol{964},  \pg{A14}.

\bibitem[Loffredo~Senesi {\em et~al.\/}(2025)Loffredo~Senesi, Coclite \&
  Dassisti]{Loffredo}
{\sc \au{Loffredo~Senesi, Marco~Desiderio}, \au{Coclite, Alessandro} \&
  \au{Dassisti, Michele}} \yr{2025}  \at{On the effect of force isotropy in a
  multiphase cascaded lattice {Boltzmann} scheme with entropic stabilization}.
  \jt{Comput. Math. Appl.}  \bvol{194},  \pg{214--230}.

\bibitem[Lulli {\em et~al.\/}(2021)Lulli, Biferale, Falcucci, Sbragaglia \&
  Shan]{Lulli}
{\sc \au{Lulli, Matteo}, \au{Biferale, Luca}, \au{Falcucci, Giacomo},
  \au{Sbragaglia, Mauro} \& \au{Shan, Xiaowen}} \yr{2021}  \at{Structure and
  isotropy of lattice pressure tensors for multirange potentials}.  \jt{Phys.
  Rev. E}  \bvol{103},  \pg{063309}.

\bibitem[Malaspinas(2015)]{Malaspinas2015}
{\sc \au{Malaspinas, Orestis}} \yr{2015} Increasing stability and accuracy of
  the lattice {Boltzmann} scheme: recursivity and regularization,
  \arxiv{arXiv: 1505.06900}.

\bibitem[Mari{\'e} {\em et~al.\/}(2009)Mari{\'e}, Ricot \&
  Sagaut]{HydMarie2009}
{\sc \au{Mari{\'e}, Simon}, \au{Ricot, Denis} \& \au{Sagaut, Pierre}} \yr{2009}
   \at{Comparison between lattice {Boltzmann} method and {Navier--Stokes} high
  order schemes for computational aeroacoustics}.  \jt{J. Comput. Phys.}
  \bvol{228},  \pg{1056--1070}.

\bibitem[Mattila {\em et~al.\/}(2014)Mattila, Hegele \& Philippi]{MattilaFD}
{\sc \au{Mattila, Keijo~Kalervo}, \au{Hegele, Jr., Luiz~Adolfo} \&
  \au{Philippi, Paulo~Cesar}} \yr{2014}  \at{High-accuracy approximation of
  high-rank derivatives: Isotropic finite differences based on
  lattice-{Boltzmann} stencils}.  \jt{Sci. World J.}  \bvol{2014},
  \pg{142907}.

\bibitem[Mattila {\em et~al.\/}(2017)Mattila, Philippi \& Hegele]{Mattila2017}
{\sc \au{Mattila, Keijo~K.}, \au{Philippi, Paulo~C.} \& \au{Hegele, Jr.,
  Luiz~A.}} \yr{2017}  \at{High-order regularization in lattice-{Boltzmann}
  equations}.  \jt{Phys. Fluids}  \bvol{29},  \pg{046103}.

\bibitem[Maxwell(1867)]{HistMaxwell1867}
{\sc \au{Maxwell, J.~Clerk}} \yr{1867}  \at{On the dynamical theory of gases}.
  \jt{Philos. Trans. R. Soc. London}  \bvol{157},  \pg{49--88}.

\bibitem[Mayer \& H{\'a}zi(2006)]{HydMayer2006}
{\sc \au{Mayer, Guszt{\'a}v} \& \au{H{\'a}zi, G{\'a}bor}} \yr{2006}  \at{Direct
  numerical and large eddy simulation of longitudinal flow along triangular
  array of rods using the lattice {Boltzmann} method}.  \jt{Math. Comput.
  Simul.}  \bvol{72},  \pg{173--178}.

\bibitem[McNamara \& Zanetti(1988)]{Mcnamara}
{\sc \au{McNamara, Guy~R.} \& \au{Zanetti, Gianluigi}} \yr{1988}  \at{Use of
  the {Boltzmann} equation to simulate lattice-gas automata}.  \jt{Phys. Rev.
  Lett.}  \bvol{61},  \pg{2332--2335}.

\bibitem[Mei {\em et~al.\/}(2006)Mei, Luo, Lallemand \&
  d'Humi{\`e}res]{Mei2006Init}
{\sc \au{Mei, Renwei}, \au{Luo, Li-Shi}, \au{Lallemand, Pierre} \&
  \au{d'Humi{\`e}res, Dominique}} \yr{2006}  \at{Consistent initial conditions
  for lattice {Boltzmann} simulations}.  \jt{Comput. Fluids}  \bvol{35}~(8--9),
   \pg{855--862}.

\bibitem[Meng \& Zhang(2011{\natexlab{{\em a\/}}})]{VelMengAnalysis}
{\sc \au{Meng, Jianping} \& \au{Zhang, Yonghao}} \yr{2011{\natexlab{{\em
  a\/}}}}  \at{Accuracy analysis of high-order lattice {Boltzmann} models for
  rarefied gas flows}.  \jt{J. Comput. Phys.}  \bvol{230},  \pg{835--849}.

\bibitem[Meng \& Zhang(2011{\natexlab{{\em b\/}}})]{VelMengWall}
{\sc \au{Meng, Jianping} \& \au{Zhang, Yonghao}} \yr{2011{\natexlab{{\em
  b\/}}}}  \at{{Gauss--Hermite} quadratures and accuracy of lattice {Boltzmann}
  models for nonequilibrium gas flows}.  \jt{Phys. Rev. E}  \bvol{83},
  \pg{036704}.

\bibitem[Mora {\em et~al.\/}(2021)Mora, Morra \& Yuen]{Mora}
{\sc \au{Mora, Peter}, \au{Morra, Gabriele} \& \au{Yuen, David~A.}} \yr{2021}
  \at{Optimal surface-tension isotropy in the {Rothman--Keller} color-gradient
  lattice {Boltzmann} method for multiphase flow}.  \jt{Phys. Rev. E}
  \bvol{103},  \pg{033302}.

\bibitem[Namburi {\em et~al.\/}(2016)Namburi, Krithivasan \&
  Ansumali]{VelNamburi}
{\sc \au{Namburi, Manjusha}, \au{Krithivasan, Siddharth} \& \au{Ansumali,
  Santosh}} \yr{2016}  \at{Crystallographic lattice {Boltzmann} method}.
  \jt{Sci. Rep.}  \bvol{6},  \pg{27172}.

\bibitem[Nie {\em et~al.\/}(2008{\natexlab{{\em a\/}}})Nie, Shan \&
  Chen]{ThNie}
{\sc \au{Nie, Xiaobo}, \au{Shan, Xiaowen} \& \au{Chen, Hudong}}
  \yr{2008{\natexlab{{\em a\/}}}}  \at{Thermal lattice {Boltzmann} model for
  gases with internal degrees of freedom}.  \jt{Phys. Rev. E}  \bvol{77},
  \pg{035701}.

\bibitem[Nie {\em et~al.\/}(2008{\natexlab{{\em b\/}}})Nie, Shan \&
  Chen]{Nie2008Galilean}
{\sc \au{Nie, X.~B.}, \au{Shan, Xiaowen} \& \au{Chen, Hudong}}
  \yr{2008{\natexlab{{\em b\/}}}}  \at{{Galilean} invariance of lattice
  {Boltzmann} models}.  \jt{EPL}  \bvol{81}~(3),  \pg{34005}.

\bibitem[Ortali {\em et~al.\/}(2025)Ortali, Gabbana, Atmodimedjo \&
  Corbetta]{Ortali}
{\sc \au{Ortali, Giulio}, \au{Gabbana, Alessandro}, \au{Atmodimedjo, Imre} \&
  \au{Corbetta, Alessandro}} \yr{2025}  \at{Enhancing lattice kinetic schemes
  for fluid dynamics with lattice-equivariant neural networks}.  \jt{AIAA J.}
  \bvol{63},  \pg{716--731}.

\bibitem[Peng {\em et~al.\/}(2019)Peng, Ayala, Ayala \& Wang]{Peng}
{\sc \au{Peng, Cheng}, \au{Ayala, Luis~F.}, \au{Ayala, Orlando~M.} \& \au{Wang,
  Lian-Ping}} \yr{2019}  \at{Isotropy and spurious currents in pseudo-potential
  multiphase lattice {Boltzmann} models}.  \jt{Comput. Fluids}  \bvol{191},
  \pg{104257}.

\bibitem[Philippi {\em et~al.\/}(2006)Philippi, Hegele, dos Santos \&
  Surmas]{VelPhilippi}
{\sc \au{Philippi, Paulo~C.}, \au{Hegele, Jr., Luiz~A.}, \au{dos Santos,
  Lu{\'i}s O.~E.} \& \au{Surmas, Rodrigo}} \yr{2006}  \at{From the continuous
  to the lattice {Boltzmann} equation: The discretization problem and thermal
  models}.  \jt{Phys. Rev. E}  \bvol{73},  \pg{056702}.

\bibitem[Pooley \& Furtado(2008)]{Pooley}
{\sc \au{Pooley, C.~M.} \& \au{Furtado, K.}} \yr{2008}  \at{Eliminating
  spurious velocities in the free-energy lattice {Boltzmann} method}.
  \jt{Phys. Rev. E}  \bvol{77},  \pg{046702}.

\bibitem[Prasianakis {\em et~al.\/}(2009)Prasianakis, Karlin, Mantzaras \&
  Boulouchos]{Prasianakis2009}
{\sc \au{Prasianakis, N.~I.}, \au{Karlin, I.~V.}, \au{Mantzaras, J.} \&
  \au{Boulouchos, K.~B.}} \yr{2009}  \at{Lattice {Boltzmann} method with
  restored {Galilean} invariance}.  \jt{Phys. Rev. E}  \bvol{79},  \pg{066702}.

\bibitem[Qian {\em et~al.\/}(1992)Qian, d'Humi{\`e}res \& Lallemand]{Qian}
{\sc \au{Qian, Y.~H.}, \au{d'Humi{\`e}res, D.} \& \au{Lallemand, P.}} \yr{1992}
   \at{Lattice {BGK} models for {Navier--Stokes} equation}.  \jt{Europhys.
  Lett.}  \bvol{17},  \pg{479--484}.

\bibitem[Qin {\em et~al.\/}(2023)Qin, Chen, Qin, Xu \& Wen]{SpuriousFD}
{\sc \au{Qin, Zhangrong}, \au{Chen, Wenbo}, \au{Qin, Chunyan}, \au{Xu, Xin} \&
  \au{Wen, Binghai}} \yr{2023}  \at{Spurious currents suppression by accurate
  difference schemes in multiphase lattice {Boltzmann} method}.  \jt{Comput.
  Fluids}  \bvol{261},  \pg{105917}.

\bibitem[Restrepo~Cano {\em et~al.\/}(2022)Restrepo~Cano, Hernandez~Perez \&
  Im]{Restrepo}
{\sc \au{Restrepo~Cano, Juan~G.}, \au{Hernandez~Perez, Francisco~E.} \& \au{Im,
  Hong~G.}} \yr{2022} Assessment of the high-order isotropic tensor in
  interaction force of pseudo-potential lattice {Boltzmann} model for
  multiphase flows.  \bt{In {\em {AIAA} {SCITECH} 2022 Forum\/}}.
  \publ{Reston, VA: American Institute of Aeronautics and Astronautics}, paper
  2022-0583.

\bibitem[Rubinstein \& Luo(2008)]{Rubinstein}
{\sc \au{Rubinstein, Robert} \& \au{Luo, Li-Shi}} \yr{2008}  \at{Theory of the
  lattice {Boltzmann} equation: Symmetry properties of discrete velocity sets}.
   \jt{Phys. Rev. E}  \bvol{77},  \pg{036709}.

\bibitem[Saadat {\em et~al.\/}(2021)Saadat, Dorschner \& Karlin]{Saadat2021}
{\sc \au{Saadat, Mohammad~Hossein}, \au{Dorschner, Benedikt} \& \au{Karlin,
  Ilya}} \yr{2021}  \at{Extended lattice {Boltzmann} model}.  \jt{Entropy}
  \bvol{23},  \pg{475}.

\bibitem[dos Santos \& Siebert(2026)]{HydSantos2026}
{\sc \au{dos Santos, Lu{\'i}s Orlando~Emerich} \& \au{Siebert, Diogo~Nardelli}}
  \yr{2026} Extended-regularized lattice {Boltzmann} method,  \arxiv{arXiv:
  2610.31072}.

\bibitem[Sbragaglia {\em et~al.\/}(2007)Sbragaglia, Benzi, Biferale, Succi,
  Sugiyama \& Toschi]{Sbragaglia}
{\sc \au{Sbragaglia, M.}, \au{Benzi, R.}, \au{Biferale, L.}, \au{Succi, S.},
  \au{Sugiyama, K.} \& \au{Toschi, F.}} \yr{2007}  \at{Generalized lattice
  {Boltzmann} method with multirange pseudopotential}.  \jt{Phys. Rev. E}
  \bvol{75},  \pg{026702}.

\bibitem[Shan(2006)]{ShanSpur}
{\sc \au{Shan, Xiaowen}} \yr{2006}  \at{Analysis and reduction of the spurious
  current in a class of multiphase lattice {Boltzmann} models}.  \jt{Phys. Rev.
  E}  \bvol{73},  \pg{047701}.

\bibitem[Shan(2008)]{ShanPressure}
{\sc \au{Shan, Xiaowen}} \yr{2008}  \at{Pressure tensor calculation in a class
  of nonideal gas lattice {Boltzmann} models}.  \jt{Phys. Rev. E}  \bvol{77},
  \pg{066702}.

\bibitem[Shan(2010)]{VelShanCartesian}
{\sc \au{Shan, Xiaowen}} \yr{2010}  \at{General solution of lattices for
  {Cartesian} lattice {Bhatnagar--Gross--Krook} models}.  \jt{Phys. Rev. E}
  \bvol{81},  \pg{036702}.

\bibitem[Shan(2016)]{Shan2016Lattices}
{\sc \au{Shan, Xiaowen}} \yr{2016}  \at{The mathematical structure of the
  lattices of the lattice {Boltzmann} method}.  \jt{J. Comput. Sci.}
  \bvol{17},  \pg{475--481}.

\bibitem[Shan(2019)]{Shan2019}
{\sc \au{Shan, Xiaowen}} \yr{2019}  \at{Central-moment-based
  {Galilean}-invariant multiple-relaxation-time collision model}.  \jt{Phys.
  Rev. E}  \bvol{100},  \pg{043308}.

\bibitem[Shan \& Chen(1993)]{ShanChen}
{\sc \au{Shan, Xiaowen} \& \au{Chen, Hudong}} \yr{1993}  \at{Lattice
  {Boltzmann} model for simulating flows with multiple phases and components}.
  \jt{Phys. Rev. E}  \bvol{47},  \pg{1815--1819}.

\bibitem[Shan \& Chen(2007)]{ShanChenMRT}
{\sc \au{Shan, Xiaowen} \& \au{Chen, Hudong}} \yr{2007}  \at{A general
  multiple-relaxation-time {Boltzmann} collision model}.  \jt{Int. J. Mod.
  Phys. C}  \bvol{18},  \pg{635--643}.

\bibitem[Shan \& He(1998)]{VelShanHe}
{\sc \au{Shan, Xiaowen} \& \au{He, Xiaoyi}} \yr{1998}  \at{Discretization of
  the velocity space in the solution of the {Boltzmann} equation}.  \jt{Phys.
  Rev. Lett.}  \bvol{80},  \pg{65--68}.

\bibitem[Shan {\em et~al.\/}(2021)Shan, Li \& Shi]{Shan2021}
{\sc \au{Shan, Xiaowen}, \au{Li, Xuhui} \& \au{Shi, Yangyang}} \yr{2021}  \at{A
  multiple-relaxation-time collision model by {Hermite} expansion}.
  \jt{Philos. Trans. R. Soc. A}  \bvol{379},  \pg{20200406}.

\bibitem[Shan {\em et~al.\/}(2006)Shan, Yuan \& Chen]{VelShanYuan}
{\sc \au{Shan, Xiaowen}, \au{Yuan, Xue-Feng} \& \au{Chen, Hudong}} \yr{2006}
  \at{Kinetic theory representation of hydrodynamics: A way beyond the
  {Navier--Stokes} equation}.  \jt{J. Fluid Mech.}  \bvol{550},  \pg{413--441}.

\bibitem[Shi {\em et~al.\/}(2026)Shi, Li \& Shan]{Shi2026Overset}
{\sc \au{Shi, Haodong}, \au{Li, Xuhui} \& \au{Shan, Xiaowen}} \yr{2026}
  \at{The overset-grid implementation in the multiple-relaxation-time
  regularized lattice {Boltzmann} model}.  \jt{Phys. Fluids}  \bvol{38},
  \pg{107423}.

\bibitem[Shi \& Shan(2021)]{ShiShan2021}
{\sc \au{Shi, Yangyang} \& \au{Shan, Xiaowen}} \yr{2021}  \at{A
  multiple-relaxation-time collision model for nonequilibrium flows}.
  \jt{Phys. Fluids}  \bvol{33},  \pg{037134}.

\bibitem[Shi {\em et~al.\/}(2021)Shi, Wu \& Shan]{VelShi}
{\sc \au{Shi, Yangyang}, \au{Wu, Lei} \& \au{Shan, Xiaowen}} \yr{2021}
  \at{Accuracy of high-order lattice {Boltzmann} method for non-equilibrium gas
  flow}.  \jt{J. Fluid Mech.}  \bvol{907},  \pg{A25}.

\bibitem[Silva \& Semi{\~a}o(2014)]{HydSilva2014}
{\sc \au{Silva, Gon{\c{c}}alo} \& \au{Semi{\~a}o, Viriato}} \yr{2014}
  \at{Truncation errors and the rotational invariance of three-dimensional
  lattice models in the lattice {Boltzmann} method}.  \jt{J. Comput. Phys.}
  \bvol{269},  \pg{259--279}.

\bibitem[Spencer(1970)]{Spencer1970}
{\sc \au{Spencer, A. J.~M.}} \yr{1970}  \at{A note on the decomposition of
  tensors into traceless symmetric tensors}.  \jt{Int. J. Eng. Sci.}  \bvol{8},
   \pg{475--481}.

\bibitem[Spiller \& D{\"u}nweg(2020)]{VelSpiller}
{\sc \au{Spiller, Dominic} \& \au{D{\"u}nweg, Burkhard}} \yr{2020}
  \at{Semiautomatic construction of lattice {Boltzmann} models}.  \jt{Phys.
  Rev. E}  \bvol{101},  \pg{043310}.

\bibitem[Surmas {\em et~al.\/}(2009)Surmas, {Pico Ortiz} \& Philippi]{ThSurmas}
{\sc \au{Surmas, R.}, \au{{Pico Ortiz}, C.~E.} \& \au{Philippi, P.~C.}}
  \yr{2009}  \at{Simulating thermohydrodynamics by finite difference solutions
  of the {Boltzmann} equation}.  \jt{Eur. Phys. J. Spec. Top.}  \bvol{171},
  \pg{81--90}.

\bibitem[Thampi {\em et~al.\/}(2013)Thampi, Ansumali, Adhikari \&
  Succi]{Thampi}
{\sc \au{Thampi, Sumesh~P.}, \au{Ansumali, Santosh}, \au{Adhikari, R.} \&
  \au{Succi, Sauro}} \yr{2013}  \at{Isotropic discrete {Laplacian} operators
  from lattice hydrodynamics}.  \jt{J. Comput. Phys.}  \bvol{234},  \pg{1--7}.

\bibitem[Wang~Chang \& Uhlenbeck(1952)]{HistWang1952}
{\sc \au{Wang~Chang, C.~S.} \& \au{Uhlenbeck, G.~E.}} \yr{1952}  \bt{On the
  propagation of sound in monatomic gases}. Project M999.  \org{Engineering
  Research Institute, University of Michigan}, Ann Arbor, MI.

\bibitem[Watari \& Tsutahara(2003)]{VelWatari}
{\sc \au{Watari, Minoru} \& \au{Tsutahara, Michihisa}} \yr{2003}
  \at{Two-dimensional thermal model of the finite-difference lattice
  {Boltzmann} method with high spatial isotropy}.  \jt{Phys. Rev. E}
  \bvol{67},  \pg{036306}.

\bibitem[White \& Chong(2011)]{HydWhite2011}
{\sc \au{White, Alexander~Thomas} \& \au{Chong, Chuh~Khiun}} \yr{2011}
  \at{Rotational invariance in the three-dimensional lattice {Boltzmann} method
  is dependent on the choice of lattice}.  \jt{J. Comput. Phys.}  \bvol{230},
  \pg{6367--6378}.

\bibitem[Wilde {\em et~al.\/}(2021)Wilde, Kr{\"a}mer, Bedrunka, Reith \&
  Foysi]{VelWilde}
{\sc \au{Wilde, Dominik}, \au{Kr{\"a}mer, Andreas}, \au{Bedrunka, Mario},
  \au{Reith, Dirk} \& \au{Foysi, Holger}} \yr{2021}  \at{Cubature rules for
  weakly and fully compressible off-lattice {Boltzmann} methods}.  \jt{J.
  Comput. Sci.}  \bvol{51},  \pg{101355}.

\bibitem[Wissocq {\em et~al.\/}(2020)Wissocq, Coreixas \&
  Boussuge]{HydWissocq2020}
{\sc \au{Wissocq, Gauthier}, \au{Coreixas, Christophe} \& \au{Boussuge,
  Jean-Fran{\c{c}}ois}} \yr{2020}  \at{Linear stability and isotropy properties
  of athermal regularized lattice {Boltzmann} methods}.  \jt{Phys. Rev. E}
  \bvol{102},  \pg{053305}.

\bibitem[Yahia {\em et~al.\/}(2021)Yahia, Schupbach \& Premnath]{Yahia2021}
{\sc \au{Yahia, Eman}, \au{Schupbach, William} \& \au{Premnath, Kannan~N.}}
  \yr{2021}  \at{Three-dimensional central moment lattice {Boltzmann} method on
  a cuboid lattice for anisotropic and inhomogeneous flows}.  \jt{Fluids}
  \bvol{6},  \pg{326}.

\bibitem[Yan \& Shan(2024)]{Yan2024SMRT}
{\sc \au{Yan, Su} \& \au{Shan, Xiaowen}} \yr{2024}  \at{Lattice {Boltzmann}
  simulation of nonequilibrium flows using spectral multiple-relaxation-time
  collision model}.  \jt{AIAA J.}  \bvol{62},  \pg{4518--4532}.

\bibitem[Younsi \& Cartalade(2016)]{Crystal}
{\sc \au{Younsi, Amina} \& \au{Cartalade, Alain}} \yr{2016}  \at{On anisotropy
  function in crystal growth simulations using lattice {Boltzmann} equation}.
  \jt{J. Comput. Phys.}  \bvol{325},  \pg{1--21}.

\bibitem[Zhang {\em et~al.\/}(2026)Zhang, Liu, Wen \& Wu]{ZhangForce}
{\sc \au{Zhang, Jiaxing}, \au{Liu, Liangzhen}, \au{Wen, Dongsheng} \& \au{Wu,
  Huiying}} \yr{2026}  \at{Pseudopotential lattice {Boltzmann} models with
  high-order isotropic interaction forces for multiphase flows}.  \jt{Comput.
  Fluids}  \bvol{317},  \pg{107206}.

\bibitem[Zhang {\em et~al.\/}(2006)Zhang, Shan \& Chen]{ThZhang}
{\sc \au{Zhang, Raoyang}, \au{Shan, Xiaowen} \& \au{Chen, Hudong}} \yr{2006}
  \at{Efficient kinetic method for fluid simulation beyond the {Navier--Stokes}
  equation}.  \jt{Phys. Rev. E}  \bvol{74},  \pg{046703}.

\bibitem[Zhang {\em et~al.\/}(2007)Zhang, Staroselsky \& Chen]{VelZhangRotate}
{\sc \au{Zhang, Raoyang}, \au{Staroselsky, Ilya} \& \au{Chen, Hudong}}
  \yr{2007}  \at{Realization of isotropy of the lattice {Boltzmann} method via
  rotation of lattice velocity bases}.  \jt{J. Comput. Phys.}  \bvol{225},
  \pg{1262--1270}.

\end{thebibliography}
\end{document}